\documentclass[12pt]{article}
\usepackage[utf8]{inputenc}   % if you’re not already on XeLaTeX/LuaLaTeX
\usepackage[
letterpaper,
margin=1in,
includehead,
includefoot
]{geometry}
\usepackage{setspace}
\usepackage{amsmath}
\usepackage{amssymb}
\usepackage{mathtools}
\usepackage[title]{appendix}
\usepackage{graphicx,psfrag,epsf}
\usepackage{enumerate}
\usepackage{csquotes}
\usepackage{natbib}
\usepackage{bm}
\usepackage{amsthm}
\usepackage{xcolor}
\usepackage{multirow}
\usepackage{graphicx} % \resizebox
\usepackage{float}
\usepackage{booktabs} % \toprule, \midrule, \bottomrule, \cmidrule, \addlinespace

\usepackage{url} % not crucial - just used below for the URL
\usepackage[pdfencoding=auto]{hyperref}

\newcommand{\blind}{1}

\newcommand{\tr}{\mathrm{tr}}

\DeclareMathOperator*{\vech}{vech}

\allowdisplaybreaks[2]

\newcommand{\E}{\mathbb E}
\newtheorem{theorem}{Theorem}
\newtheorem{corollary}{Corollary}
\newtheorem{proposition}{Proposition}
\newtheorem{lemma}{Lemma}
\newtheorem{remark}{Remark}
\newtheorem*{theorem*}{Theorem}
\newtheorem{case*}{Case}
\newtheorem{case**}{Case}
\newtheorem{assumption}{Assumption}

\begin{document}
	
	\def\spacingset#1{\renewcommand{\baselinestretch}%
		{#1}\small\normalsize} \spacingset{1}

	\if1\blind
	{
		\title{\bf Likelihood and Order Selection for ARMA Dynamics in Panel Models with Interactive Effects}
		\author{Jushan Bai and Pablo Mones\thanks{
				Bai: Department of Economics,
				Columbia University, jb3064@columbia.edu;\\
				\hspace{0.3em}Mones: Department of Economics,
				Columbia University, pm3257@columbia.edu.\\
				We are grateful to David Drukker, Kirill Evdokimov, Pedro Sant'Anna, Amilcar Velez and conference participants at the North American Summer Meeting of the Econometric Society (Emory University), the International Panel Data Conference (University of Exeter), the Annual Conference of the IAAE (Nova SBE), the RCEA International Conference on Economics, Econometrics and Finance (Universidad Pontificia Comillas), and the European Summer Meeting of the Econometric Society (University College Dublin) for their insightful comments and suggestions. Yiqun Chen provided excellent research assistance. All remaining errors are our own. The accompanying R package \texttt{arma.panel.ife} implements the methods developed in this paper and is available at \url{https://github.com/pablomones/arma.panel.ife}.}
		}
		\maketitle
	} \fi
	
	\if0\blind
	{
		\bigskip
		\medskip
	} \fi

	\begin{abstract}
		
	We study dynamic panel data models with short time dimension $T$ and large cross-sectional dimension $N$ in which outcomes follow an ARMA$(p_0,q_0)$ process with $r_0$ interactive effects, extending the workhorse AR$(1)$ dynamic specification. The model implies a parametric structure for the $T\times T$ covariance matrix of the outcome that captures dynamic dependence through an ARMA process, cross-sectional dependence via the interactive effects, and time-series heteroskedasticity in the innovations. Exploiting these covariance restrictions, we develop estimation and inference based on Gaussian quasi-maximum likelihood and a second-moment GMM approach. Both procedures operate in levels without the incidental-parameter (Nickell) bias associated with within estimation when $T$ is fixed. We establish generic consistency and asymptotic normality as $N\to\infty$ with fixed $T$, and provide feasible variance estimation. Additionally, we propose an information criterion that consistently selects the true unknown orders $(p_0,q_0,r_0)$ in this setting. 
		
	\end{abstract}
	
	\noindent%
	{\textbf{Keywords}: Dynamic panel, Interactive effects, Model selection, Nickell bias, Heteroskedasticity, Covariance structure, Arellano-Bond estimator.}
	
	\vfill
	
	\newpage
	
	\onehalfspacing
	\section{Introduction}\label{sec1}
	
	Dynamic panel data models are widely used to study persistence, adjustment, and propagation in both microeconomic (e.g., \cite{bloom2007uncertainty}, \cite{carlsson2021firm}) and macroeconomic settings (e.g., \cite{acemoglu2008income}, \cite{acemoglu2019democracy}). When the time dimension is short and the cross-sectional dimension is large, conventional fixed-effects (within) estimation of models with lagged dependent variables is biased. This is the well-known Nickell bias \citep{nickell1981biases}. A leading response has been to use generalized method of moments (GMM) estimators based on internal instruments, with the estimator of \citet{arellano1991some} being the most popular approach.
	
	A practical limitation of standard dynamic panel GMM implementations is that they are often tied to relatively restrictive dynamic and error specifications. In particular, empirical work frequently focuses on AR(1) dynamics with serially uncorrelated innovations. On the one hand, allowing for richer forms of time-series dependence structures can be costly because accommodating higher-order persistence or moving-average components may require additional instruments, increase sensitivity to weak-instrument problems, or aggravate instrument proliferation. On the other hand, many panels exhibit patterns of time-series dependence that are better captured by ARMA processes than by an AR(1) model. Incorrect specification of the dynamic behavior of the panel can lead to unreliable estimation and inference of the parameters of interest.
	
	Additionally, a complementary strand of the literature addresses cross-sectional dependence by introducing interactive effects. This approach has become increasingly prevalent in applied work (see \cite{gobillon2016regional}, \cite{jardim2024local}, \cite{gobillon2025life}, and \cite{besley2026growth} to name a few examples). Recent likelihood and quasi-likelihood methods exploit the restrictions that interactive effects impose on the mean and covariance matrix
	\citep{bai2013fixed,bai2024likelihood}. These restrictions permit estimation in levels, avoiding the within transformation and its associated Nickell bias when $T$ is fixed.
	
 Existing work on short-$T$ panels with interactive effects often focuses on AR$(1)$ dynamics (e.g. \cite{hayakawa2023short}, \cite{bai2024likelihood}), which can be restrictive in empirical settings. We derive the covariance restrictions implied by the ARMA specification and use them to construct estimators that operate in levels.
	
	The model implies a structured $T\times T$ covariance that simultaneously
	accommodates (i) flexible dynamic dependence through an ARMA$(p_0,q_0)$ process, (ii) cross-sectional dependence through interactive effects, and (iii) time-series heteroskedasticity in the idiosyncratic innovations. Estimating such a covariance structure is of independent interest in many applications and, indeed, follows a long tradition in the earnings-dynamics literature that treats intertemporal second moments as objects of direct economic interest (see, e.g., \citet{Card1989} and \citet{moffitt2011trends}). In our setting, these covariance restrictions	are also the key vehicle for identification and estimation.
	
	We develop two complementary estimation strategies. First, we propose a
	Gaussian quasi-maximum likelihood estimator (QMLE) based on the implied
	covariance matrix. Second, we develop a second-moment GMM estimator that matches the sample covariance matrix to its parametric counterpart. Under regularity conditions, we establish generic consistency and asymptotic normality for both approaches and provide feasible variance estimation. Because our estimation relies on covariance restrictions rather than within transformation or differencing, the resulting estimators do not suffer from Nickell bias when $T$ is fixed.
	
We also study model selection, since the ARMA order and the number of factors are usually unknown in empirical applications. Compared to the problem of estimating $r_0$ given the dynamic order $(p_0,q_0)$, the problem of jointly estimating the triple $(p_0,q_0,r_0)$ is more demanding for three main reasons. First, unlike the unknown factor case \citep{bai2002determining, ahn2013eig}, here candidate models are typically non-nested, which makes the comparison between models less straightforward.\footnote{For example, an ARMA$(2,2)$ panel with two common factors does not nest and is not nested by an ARMA$(1,3)$ panel with two common factors. Moreover, both models have the same number of covariance parameters, so model dimension alone is not sufficient to tell them apart.} Second, existing approaches to choosing the ARMA order do not cover this setting. In time series, consistent order selection typically relies on large-$T$ asymptotics (e.g. \cite{tsay1985}). In short dynamic panels, consistent selection procedures have been developed for the autoregressive lag length \citep{andrews2001consistent, han2017}, but to the best of our knowledge, consistent joint selection of the ARMA orders in short dynamic panels has not been established. Third, the factor structure interacts with dynamics in a non-trivial way. We show that exploiting the rank structure of the covariance matrix one can generically identify the sums $p_0+r_0$ and $q_0+r_0$ (Lemma \ref{lemma:a2}). Additionally, we show that distinct feasible specifications with the same parameter dimension must differ in at least one of these two quantities. Combining this result with a dimension argument for smaller models, we establish that any alternative specification reproducing the true covariance matrix must generically have more parameters. This allows us to distinguish models through their covariance fit and parameter dimension. We use this to show that a BIC-type information criterion is generically consistent for $(p_0,q_0,r_0)$ as $N\to\infty$ with $T$ fixed.

This paper contributes to the literature on dynamic panel data models and panel models with interactive effects. On the dynamic panel side, our work relates to the large body of research on estimation with fixed $T$ and lagged dependent variables, including the classic result of \cite{nickell1981biases} and the GMM framework developed by \cite{arellano1991some}, \cite{arellano1995another}, and \cite{blundell1998initial}. Moreover, we also contribute to the literature on ARMA panel models, where some relevant references include \cite{baltagi1994estimating}, \cite{arellano2012identifying}, \cite{norkute2019factor}, \cite{robinson2020estimation}, and \cite{alvarez2022robust}.
	
Regarding cross-sectional dependence, our framework builds on the interactive-effects and factor-augmented panel literature, including \cite{pesaran2006estimation}, \cite{bai2009panel}, \cite{ahn2013panel}, \cite{moon2015linear}, and \cite{hong2023profile}. It is mostly related to recent work combining dynamic specifications with latent factor structures in short panels, such as \cite{hayakawa2023short} and \cite{bai2024likelihood}. 
	
Relative to previous work, our contribution has three main elements. First, we incorporate ARMA dynamics into a short-$T$ panel model with interactive-effects. Second, we extend the likelihood-based approach of \citet{bai2013fixed,bai2024likelihood} to this setting and develop a second-moment GMM estimator, establishing the asymptotic properties of both procedures under fixed-$T$. Third, we develop an information criterion that consistently selects both the number of factors and the ARMA orders when $T$ is fixed. Together, these results provide a unified framework for estimation and model selection in short dynamic panels with interactive effects. The estimation, inference, and model selection procedures developed in this paper are implemented in the accompanying R package \href{https://github.com/pablomones/arma.panel.ife}{\texttt{arma.panel.ife}}.
	
	\paragraph{Organization.}
	Section~\ref{sec2} introduces the ARMA interactive-effects model and derives the implied covariance structure. Section~\ref{sec3} discusses estimation of model parameters. Subsection~\ref{sec3.1} presents QMLE and its asymptotic theory. Subsection~\ref{sec3.2} develops the second-moment GMM estimator. Section~\ref{sec4} proposes a BIC-type information criteria for estimating $(p_0,q_0,r_0)$. Section \ref{sec5} discusses how to incorporate regressors. Section \ref{sec6} shows the performance of the model in simulations. Section \ref{sec7} concludes. 
	
	\section{Framework}\label{sec2}
	
	\subsection{The model and assumptions}\label{sec2.1}
	
 To illustrate the main insights of the paper, we focus our analysis on a panel without regressors. The results can be extended to accommodate regressors, as discussed in Section \ref{sec5}. We consider an autoregressive moving-average (ARMA) panel data model with interactive effects under fixed-$T$, large-$N$ asymptotics. For $i=1,\dots,N$ and $t=1,\dots,T$, the underlying dynamic specification is
\begin{equation}\label{eq1}
	y_{it}
	=
	\sum_{s=1}^{p_0}\phi_s^0 y_{i,t-s}
	+\delta_t^0
	+\lambda_i'f_t^0
	+\varepsilon_{it}
	+\sum_{s=1}^{q_0}\theta_s^0\varepsilon_{i,t-s}.
\end{equation}
Here, $\delta_t^0$ is a time fixed effect, $f_t^0$ is an $r_0\times 1$ vector of common factors, and $\lambda_i$ is the associated $r_0\times 1$ vector of factor loadings. The factors are treated as fixed parameters, or equivalently all probability statements are conditional on their realized values. The outcomes $y_{i1},\dots,y_{iT}$ are the only variables observed by the econometrician. Whenever $p_0>0$ or $q_0>0$, equation \eqref{eq1} is understood to be defined relative to an unobserved presample history containing the required values of $y_{it}$ and $\varepsilon_{it}$. We refer to the triple $(p_0,q_0,r_0)$ as the model order, which is typically unknown to the econometrician. The autoregressive and moving average polynomials are:
\[
\Phi_0(L)=1-\sum_{s=1}^{p_0}\phi_s^0L^s,
\qquad
\Theta_0(L)=1+\sum_{s=1}^{q_0}\theta_s^0L^s.
\]
Thus, \eqref{eq1} can be written as $
\Phi_0(L)y_{it}
=
\delta_t^0+\lambda_i'f_t^0+\Theta_0(L)\varepsilon_{it}$. Define the idiosyncratic error
\begin{equation}\label{eq2}
	u_{it}=\Theta_0(L)\varepsilon_{it}
	=\varepsilon_{it}+\sum_{s=1}^{q_0}\theta_s^0\varepsilon_{i,t-s}.
\end{equation} 
 The ARMA representation is subject to the following standard restrictions.
\begin{assumption}\label{as:1}
	The true AR and MA polynomials satisfy the following restrictions.
	\begin{enumerate}
		\item The roots of $\Theta_0(L)$ lie outside the unit circle.
		\item The polynomials $\Phi_0(L)$ and $\Theta_0(L)$ have no common root.
		\item The true dynamic order is minimal: $
		\phi_{p_0}^0\neq0
		\;\text{if }p_0\geq1,
		\;
		\theta_{q_0}^0\neq0
		\;\text{if }q_0\geq1$.\footnote{The orders $p_0$ and $q_0$ are defined as the degrees of the true autoregressive and moving-average polynomials, respectively. The treatment of the initial observations and the assumptions below are specified according to these orders.}
	\end{enumerate}
\end{assumption}

The model presented here is observationally equivalent (up to a reparameterization of the time fixed effects and factors) to an interactive-effects model with no lagged outcomes in the outcome
equation and an ARMA$(p_0,q_0)$ idiosyncratic disturbance (see Supplementary Appendix~\ref{Ap:E1}). Throughout the paper we work with \eqref{eq1}, but all results on estimation, inference, and model selection carry over to the equivalent representation under the same treatment of the initial observations.

This model allows for persistence in the outcome through the autoregressive terms and for short-run dependence in the idiosyncratic error through the moving-average terms. Moreover, the interactive effects structure permits common unobserved shocks $f_t^0$ to have a heterogeneous impact on the outcomes weighted by $\lambda_i$. This type of structure nests the classical two-way fixed effects (TWFE) model, which corresponds to the case where $r_0=1$ and $f_t^0=1$, yielding $\lambda_i'f_t^0=\lambda_i$.\footnote{If interactive effects are present but one fits a TWFE model the estimator might be biased. The method proposed in the paper nests the TWFE model, but might be less efficient when individual fixed effects are indeed present because we estimate the factors, as we do not impose $f_{t}^{0}=1$ and instead estimate the factor path.}

As this is a short panel, if $p_0\geq1$, the initial observations require
special treatment. We proceed as in the fixed-$T$ analyses of
\cite{bai2024likelihood} and \cite{bai2025global}. In particular, for
$s=1,\dots,p_0$, we project the initial observations onto $(1,\lambda_{i})$ and write:\footnote{For each observation $2\leq s\leq p_0$, we could alternatively project $y_{is}$ onto $[1,\lambda_i',y_{i1},\dots,y_{i,s-1}]$ through an AR$(s-1)$ projection. This yields the same reduced-form representation as the projection onto $[1,\lambda_i']$. See Supplementary Appendix \ref{ap:C2} for a proof.}
\begin{equation}\label{eq:initial_projection}
	y_{is}
	=
	\delta_s^{*0}+\lambda_i'f_s^{*0}+\eta_{is}.
\end{equation}
Here, $(\delta_s^{*0},f_s^{*0})$ are the coefficients
of the population linear projection of $y_{is}$ on $(1,\lambda_i')'$. Thus,
the reduced-form projection error $\eta_{is}$ satisfies
$
\E(\eta_{is})=0$, and $\
\E(\lambda_i\eta_{is})=0$ for $s=1,\dots,p_0$. It captures the component of $y_{is}$ not explained by the time effect and the factor-loading component, and is not required to follow the same distribution as the idiosyncratic error $u_{it}$ defined in \eqref{eq2}. Now, stack the disturbances over time and define the vector of errors after projecting the first $p_0$ observations by:
\begin{equation}\label{eq:complete_disturbance}
	\xi_i^0
	=
	\bigl(
	\eta_{i1},\dots,\eta_{ip_0},
	u_{i,p_0+1},\dots,u_{iT}
	\bigr)'.
\end{equation}
Thus, $\xi_i^0$ is the complete $T\times1$ disturbance vector, comprising
the reduced-form initial-observation disturbances and the
structural ARMA disturbances for the remaining observations. For a candidate dynamic order $(p,q)$, let $
\mathcal J_{p,q}
=
\{p+1-q,\dots,T\}$ denote the innovation dates entering $(u_{i,p+1},\dots,u_{iT})'$. Moreover, define
\[
F_{(r_0)}^0
=
(f_1^{*0},\dots,f_{p_0}^{*0},
f_{p_0+1}^{0},\dots,f_T^{0})'
\]
as the $T\times r_0$ matrix whose $s$-th row is $f_s^{*0\prime}$ for $s\leq p_0$ and $f_s^{0\prime}$ for $s>p_0$. It collects the factor vectors appearing in the initial-observation
representations and the dynamic equations. For $t=\min\{1,p_0+1-q_0\}-1,\dots,T$, define the filtration
\[
\mathcal F_{i,t}
=
\sigma\!\left(
\lambda_i,F_{(r_0)}^0,
\{y_{i\ell}:1-p_0\leq\ell\leq\min\{t,p_0\}\},
\{\varepsilon_{i\ell}:p_0+1-q_0\leq\ell\leq t\}
\right),
\]
where a collection is omitted whenever its index set is empty. In this
setting, the sequence
$\{\varepsilon_{it}\}_{t=p_0+1-q_0}^{T}$ is adapted to
$\{\mathcal F_{i,t}\}$ and $\eta_{is}$ is
$\mathcal F_{i,s}$-measurable for each $s=1,\dots,p_0$. We impose the following assumption on the structural innovations $\varepsilon_{it}$ and
initial-observation disturbances $\eta_{is}$.
\begin{assumption}\label{as:2}
	There exists $\epsilon>0$ such that the following conditions hold.
	\begin{enumerate}
		\item The complete disturbance vectors $\xi_i^0$ defined in
		\eqref{eq:complete_disturbance} are i.i.d. across $i$.
		
		\item For each $i$ and
		$t=p_0+1-q_0,\dots,T$, the structural innovations satisfy $
			\E(\varepsilon_{it}\mid\mathcal F_{i,t-1})=0$, $\E(\varepsilon_{it}^2)=\sigma_t^{2,0}>0$ and $\sup_{i,t}
			\E|\varepsilon_{it}|^{4+\epsilon}<\infty$.
		
		\item The projected errors satisfy $
		\sup_{i,s}\E|\eta_{i,s}|^{4+\epsilon}<\infty$.
	\end{enumerate}
\end{assumption}

Because $\lambda_i\in\mathcal F_{i,t-1}$ for every relevant $t$,
Assumption \ref{as:2} combined with the definition of $\eta_{is}$ in \eqref{eq:initial_projection} implies $\E(\lambda_i\eta_{is})=0$ for $s=1,\dots,p_0$ and $\E(\lambda_i\varepsilon_{it})=0$ for
$t=p_0+1-q_0,\dots,T$. Because $
\eta_{is}\in\mathcal F_{i,s}
\subseteq\mathcal F_{i,t-1}$ whenever $t>s$,
Assumption \ref{as:2} further implies that the projected errors are orthogonal to future innovations $
\E(\eta_{is}\varepsilon_{it})=0$, for any $s=1,\dots,p_0$, and $t\in\mathcal J_{p_0,q_0}$ with $t>s$.
Moreover, for any two relevant innovation dates $t>v$, $
\E(\varepsilon_{it}\varepsilon_{iv})
=0$.

Thus, the idiosyncratic innovations $\varepsilon_{it}$ are uncorrelated with the loadings $\lambda_i$, past and future innovations $\varepsilon_{iv}$ ($v\neq t$), and with past projection errors $\eta_{is}$ ($s<t$). Instead, $\eta_{is}$ is uncorrelated with the loadings $\lambda_i$, but no restriction is imposed regarding the covariance between different projected errors $(\eta_{is},\eta_{iv}$) and the covariance between $(\eta_{is}, \varepsilon_{it})$ when $t\leq s$. This implies that $\eta_{is}$ can be correlated with $u_{it}$ whenever $s\geq t-q_0$, but not when $s<t-q_0$.

Furthermore, note that Assumption \ref{as:2} allows the variance of the idiosyncratic innovations $\varepsilon_{it}$ to vary over time $\mathbb{V}(\varepsilon_{it})=\sigma_t^{2,0}$, accommodating a wide class of models with
time-varying heteroskedasticity in the innovation variance, including models with individual-specific conditional heteroskedasticity.\footnote{The assumptions permit individual-specific conditional heteroskedasticity of the form
\[
\mathbb{V}(\varepsilon_{it}\mid\mathcal{F}_{i,t-1})
=
h\!\left(
\lambda_i,F_{(r_0)}^0,
\{y_{i\ell}\}_{1-p_0\leq\ell\leq t-1},
\{\varepsilon_{i\ell}\}_{p_0+1-q_0\leq\ell\leq t-1};
\nu^0
\right)
\]
 for some function $h$ parameterized by $\nu^0$, provided that the resulting disturbances satisfy
 the remaining conditions in Assumption \ref{as:2} and
 $\mathbb{V}(\varepsilon_{it})=\E\left(\mathbb{V}(\varepsilon_{it}\mid\mathcal{F}_{i,t-1})\right)=\sigma_t^{2,0}$ at the unconditional level. Identification and estimation of the parameters $\nu^{0}$ driving the patterns of conditional heteroskedasticity are beyond the scope of this paper, although it remains an interesting open question.} The classical
homoskedastic ARMA specification, in which $\sigma_t^{2,0}=\sigma^{2,0}$ for all $t$, is nested as a special case. Since $T$ is fixed, allowing the innovation variance to vary over time introduces only a fixed number of additional parameters as $N\to\infty$. 

The restrictions imposed so far, nevertheless, allow the initial-observation disturbances
$\eta_{is}$ to be arbitrarily correlated with innovations dated $t\leq s$
and with one another. Therefore, the covariance matrix of $\xi_i^0$ has the block form
\begin{equation}\label{Sigma_xi}
\Sigma_{\xi,(p_0,q_0)}^0
=
\Sigma_{\xi,(p_0,q_0)}
\bigl(
\boldsymbol\theta_0,
\boldsymbol\sigma_0^2,
\Pi_{(p_0,q_0)}^0
\bigr)=
\begin{pmatrix}
	\Sigma_{\eta,(p_0)}^0
	&
	\Sigma_{\eta,u,(p_0,q_0)}^0\\
	\Sigma_{\eta,u,(p_0,q_0)}^{0\prime}
	&
	\Sigma_{u,(p_0,q_0)}^0
\end{pmatrix}
,
\end{equation}
where $\boldsymbol\theta_0=(\theta_1^0,\dots,\theta_{q_0}^0)'$ and $
\boldsymbol\sigma_0^2
=
(\sigma_t^{2,0}:t\in\mathcal J_{p_0,q_0})'$ collects the innovation variances entering the dynamic block of \eqref{eq:stacked_representation}. $\Pi_{(p_0,q_0)}^0$ is a vector of nuisance parameters that collects the free second moments associated with the initial residuals, corresponding to the free elements of $\Sigma_{\eta,(p_0)}^0$ and the covariances between $\eta_{is}$ and those innovations $\varepsilon_{it}$ dated no later than $s$ that enter $u_{i,p_0+1},\dots,u_{iT}$. The precise functional form for $\Sigma_{\xi,(p_0,q_0)}^0$ and the definition of $\Pi_{(p_0,q_0)}^0$ are derived in Subsection \ref{sec2.3}.

Now, let $y_i=(y_{i1},\dots,y_{iT})'$. For an arbitrary autoregressive order $p$, define the $T\times T$ matrix $B_{(p)}(\boldsymbol\phi)$ by
\[
\bigl[B_{(p)}(\boldsymbol\phi)\bigr]_{t\ell}
=
\begin{cases}
	1, & \ell=t,\\
	-\phi_{t-\ell},
	& t>p\ \text{and}\ 1\leq t-\ell\leq p,\\
	0, & \text{otherwise}.
\end{cases}
\]
Since $B_{(p)}(\boldsymbol\phi)$ is unit lower triangular, it is nonsingular for every $\boldsymbol\phi$. Write
\[
\Gamma_{(p)}(\boldsymbol\phi)
=
B_{(p)}(\boldsymbol\phi)^{-1}
\]
Let $\boldsymbol\delta_{(p_0)}^0$ be the $T\times1$ vector whose first $p_0$ entries are $\delta_s^{*0}$ and whose remaining entries are $\delta_t^0$. We then have
\begin{equation}\label{eq:stacked_representation}
	B_{(p_0)}(\boldsymbol\phi_0)y_i
	=
	\boldsymbol\delta_{(p_0)}^0
	+F_{(r_0)}^0\lambda_i
	+\xi_i^0,
	\qquad
	y_i
	=
	\Gamma_{(p_0)}(\boldsymbol\phi_0)
	\bigl(
	\boldsymbol\delta_{(p_0)}^0
	+F_{(r_0)}^0\lambda_i
	+\xi_i^0
	\bigr),
\end{equation}
where $\boldsymbol\phi_0=(\phi_1^0,\dots,\phi_{p_0}^0)'$. Under Assumption \ref{as:2} the factor-loading component is orthogonal to $\xi_i^0$. We next impose regularity conditions on the structure of the loadings and disturbances. Define
\[
\bar\lambda_N
=
\frac{1}{N}\sum_{i=1}^N\lambda_i,
\qquad
\Psi_N
=
\frac{1}{N}\sum_{i=1}^N
(\lambda_i-\bar\lambda_N)
(\lambda_i-\bar\lambda_N)'.
\]

\begin{assumption}\label{as:3}
The vectors
		$(\lambda_i',\xi_i^{0\prime})'$ are independent and identically
		distributed across $i$, satisfying
		$\E(\lambda_i)=0,
		\ 
		\E\|\lambda_i\|^{4+\epsilon}<\infty$ and,
		$
		\Psi_N\xrightarrow{p}\Psi_{(r_0)}^{0}
		=\E(\lambda_i\lambda_i')$
\end{assumption}

Centering at $\E(\lambda_i)=0$ is without loss of generality because any nonzero mean can be absorbed into the time effects by relabeling $\delta_t^\star=\delta_t+\E(\lambda_i)'f_t$ and $\lambda_i^\star=\lambda_i-\E(\lambda_i)$, so in that case the analysis should be carried out using $(\delta_t^\star,\lambda_i^\star)$. 

Because the factor representation is invariant to nonsingular rotations (see \cite{anderson1956statistical}), rank
conditions and $r_0^2$ normalization restrictions are required for identification. We impose them
as follows.

\begin{assumption}\label{as:4}
	The loading covariance matrix $\Psi_{(r_0)}^{0}$ is symmetric and positive definite. The $T\times r_0$ factor matrix has rank $r_0$ and is normalized as $
	F_{(r_0)}^0
	=
	(I_{r_0},F_2^{0\prime})'$,
	where $F_2^0$ is an unrestricted $(T-r_0)\times r_0$ matrix.
\end{assumption}

As in Assumption \ref{as:1}, assuming that the covariance matrix of the loadings is positive definite is a convention to specify the meaning of a model being of order $(p_0,q_0,r_0)$. If $\Psi_{(r_0)}^{0}$ had one or more eigenvalues equal to zero, then we could just represent the factor structure by a model of lower order. Now, define the sample average and sample covariance matrix of $y_i$ as follows:
\begin{equation}\label{eqS_N}
	\bar y
	=
	\frac{1}{N}\sum_{i=1}^N y_i,\qquad
	S_N
	=
	\frac{1}{N}\sum_{i=1}^N
	(y_i-\bar y)(y_i-\bar y)'.
\end{equation}
Under Assumptions \ref{as:2}-\ref{as:3}, $\E(\xi_i^0)=0$, the factor loadings are orthogonal to $\xi_i^0$, and $\Psi_N\xrightarrow{p}\Psi_{(r_0)}^{0}$. Consequently, $
\bar y
\xrightarrow{p}
\Gamma_{(p_0)}(\boldsymbol\phi_0)
\boldsymbol\delta_{(p_0)}^0$. Likewise, for a model of order $(p_0,q_0,r_0)$ we have $
S_N\xrightarrow{p}\Sigma_{(p_0,q_0,r_0)}(\vartheta^0)$. The model implied limiting covariance matrix is parameterized by
\begin{equation}\label{eq5}
	\Sigma(\vartheta^{0}) \equiv \Sigma_{(p_0,q_0,r_0)}(\vartheta^0)
	=
	\Gamma_{(p_0)}(\boldsymbol\phi_0)
	\left[
	F_{(r_0)}^{0}\Psi_{(r_0)}^{0} F_{(r_0)}^{0'}
	+
	\Sigma_{\xi,(p_0,q_0)}
	\bigl(
	\boldsymbol\theta_0,
	\boldsymbol\sigma^2_0,
	\Pi_{(p_0,q_0)}^{0}
	\bigr)
	\right]
	\Gamma_{(p_0)}(\boldsymbol\phi_0)'.
\end{equation}
\[
\vartheta^{0}
=
\bigl(
\boldsymbol\phi_0',
\boldsymbol\theta_0',
\boldsymbol\sigma^{2\prime}_{0},
\vech(\Psi_{(r_0)}^{0})',
\operatorname{vec}(F_2^0)',
\Pi_{(p_0,q_0)}^{0'}
\bigr)',
\]
where $F_{(r)}=(I_r,F_2')'$ under the factor normalization introduced
above and $\vartheta^{0}$ is a vector of dimension $d(p_0,q_0,r_0)$, increasing in the model order. This covariance matrix is the central object of the paper, as identification and estimation of $\vartheta^{0}$ are based on $\Sigma_{(p_0,q_0,r_0)}(\vartheta^0)$. Because the true order $(p_0,q_0,r_0)$ is unknown to the econometrician, so is the true
parameter dimension $d(p_0,q_0,r_0)$. The exact expression for
$d(p_0,q_0,r_0)$ is derived in Subsection \ref{sec2.3}, after deriving
$\Sigma_{\xi,(p_0,q_0)}$. 

The following regularity conditions on the parameter space are additionally imposed:

\begin{assumption}\label{as:5}
	The true-order parameter space
	$\Theta_{(p_0,q_0,r_0)}$ satisfies:
	\begin{enumerate}
		\item $\Theta_{(p_0,q_0,r_0)}$ is a nonempty compact subset of
		$\mathbb R^{d(p_0,q_0,r_0)}$.	
		
		\item The true parameter $\vartheta^0$ lies in the
		interior of $\Theta_{(p_0,q_0,r_0)}$.
		
		\item The roots of $\Theta(L)$ lie outside the unit circle.
		
		\item All covariance parameters collected in $\Pi_{(p_0,q_0)}$ are jointly feasible as covariances of the disturbances $(\eta_i',\varepsilon_i')'$, uniformly over
		$\Theta_{(p_0,q_0,r_0)}$. Moreover
		\[
		\inf_{\vartheta\in\Theta_{(p_0,q_0,r_0)}}
		\lambda_{\min}\!\left[
		\Sigma_{\xi,(p_0,q_0)}
		\bigl(
		\boldsymbol\theta,
		\boldsymbol\sigma^2,
		\Pi_{(p_0,q_0)}
		\bigr)
		\right]
		\geq 0,\quad
		\inf_{\vartheta\in\Theta_{(p_0,q_0,r_0)}}
		\min_t\sigma_t^2
		\geq0,
		\quad
		\inf_{\vartheta\in\Theta_{(p_0,q_0,r_0)}}
		\lambda_{\min}(\Psi_{(r_0)})
		\geq 0
		\]
		
		\item There exists a constant $\underline c>0$ such that $
		\inf_{\vartheta\in\Theta_{(p_0,q_0,r_0)}}
		\lambda_{\min}\!\left[
		\Sigma_{(p_0,q_0,r_0)}(\vartheta)
		\right]
		\geq\underline c$.
	\end{enumerate}
\end{assumption}

Here, $\lambda_{\min}$ denotes the smallest eigenvalue. Moreover, while this is a short-$T$ panel, it must be the case that $T$ is not \enquote*{too short} relative to the true dimension of the model. The following condition is sufficient to derive the main results of the paper:
\begin{assumption}\label{as:6}
	The time dimension satisfies $
	T\geq 2(r_0+p_0+q_0+1)-\min\{p_0,q_0\}$.
\end{assumption}

While throughout this paper we maintain the assumption that loadings are i.i.d. over $i$ to simplify notation, the model can be adapted to accommodate deterministic loadings as in \cite{bai2024likelihood} and \cite{bai2025global}. The following Remark explains this.

\begin{remark}\label{rem:1}
	The results derived in the paper can be adapted to accommodate deterministic loadings under appropriate regularity conditions. In those settings, $\Psi_{(r_0)}^{0}$ no longer corresponds to $\E(\lambda_{i}\lambda_{i}^{'})$ but the limiting cross-sectional covariance matrix of the loadings $\Psi_{(r_0)}^{0} = \lim_{N\to\infty} \Psi_{N}$ (see \cite{bai2025global}).\footnote{For deterministic loadings, we should replace the random-loading requirements in Assumption \ref{as:3} by $\Psi_N\to\Psi_{(r_0)}^{0}$ (deterministic convergence), $\sup_{N\geq1}\max_{1\leq i\leq N}\|\lambda_i\|<\infty$, and $\sqrt N\|\Psi_N-\Psi_{(r_0)}^{0}\|=O(1)$.} In those cases, we define the
	finite-$N$ parameter and covariance as follows:
	\[
	\vartheta_N^0
	=
	\bigl(
	\boldsymbol\phi_0',
	\boldsymbol\theta_0',
	\boldsymbol\sigma_0^{2\prime},
	\vech(\Psi_N)',
	\operatorname{vec}(F_2^0)',
	\Pi_{(p_0,q_0)}^{0\prime}
	\bigr)',
	\qquad
	\Sigma_N^0
	=
	\Sigma_{(p_0,q_0,r_0)}(\vartheta_N^0).
	\]
	The corresponding finite-$N$ and limiting covariance relations are $
	S_N-\Sigma_N^0\xrightarrow{p}0,
	\
	\Sigma_N^0\to\Sigma\left(\vartheta^{0}\right)$, so $S_N\xrightarrow{p}\Sigma\left(\vartheta^{0}\right)$ also here. Following \cite{bai2024likelihood}, use $\vartheta_N^0$
	as the finite-$N$ centering parameter in the asymptotic
	distributions, with asymptotic variances calculated under
	the fixed-loading specification. 
\end{remark}

\subsection{Deriving the covariance of the errors after projection $\Sigma_{\xi,(p_0,q_0)}^{0}$}\label{sec2.3}

In this subsection we show how to derive \eqref{Sigma_xi}, which is a necessary step for estimation of $\vartheta^0$ and the model order $(p_0,q_0,r_0)$. Recall that the vector of errors after projecting the initial $p_0$ observations is given by $\xi_i^0=\bigl(\eta_{i1},\dots,\eta_{ip_0},u_{i,p_0+1},\dots,u_{iT}\bigr)'$. This error has a covariance matrix characterized by a block structure defined in \eqref{Sigma_xi}.

Note that the structure of this matrix will in general depend both on the autoregressive and moving average orders $(p_0,q_0)$. Here, $\Sigma_{\eta,(p_0)}^0$ is a $p_0\times p_0$ matrix of the covariances among the $p_0$ initial-observation disturbances:
\begin{equation}\label{eq14}
	\bigl[\Sigma_{\eta,(p_0)}^0\bigr]_{st}
	=
	\begin{cases}
		\sigma_{\eta_s}^{2,0}, & s=t,\\
		\sigma_{\eta_s,\eta_t}^0, & s\neq t,
	\end{cases}
	\qquad s,t=1,\dots,p_0.
\end{equation}
All the $p_0(p_0+1)/2$ unique coefficients that characterize this matrix are nuisance parameters introduced by the reduced-form treatment of the initial $p_0$ observations, as no restrictions are imposed regarding the covariance between projected errors.

Furthermore, $\Sigma_{u,(p_0,q_0)}^0$ is a $(T-p_0)\times(T-p_0)$ matrix containing the covariance between the $T-p_0$ idiosyncratic errors, each following the representation in \eqref{eq2}. To write this block explicitly, define
\[
\varepsilon_{i,(p_0,q_0)}
=
(\varepsilon_{i,p_0+1-q_0},
\varepsilon_{i,p_0+2-q_0},
\dots,
\varepsilon_{iT})',
\qquad
u_{i,(p_0)}
=
(u_{i,p_0+1},\dots,u_{iT})',
\]
and let $\mathcal{T}_{(p_0,q_0)}(\boldsymbol\theta_0)$ be the $(T-p_0)\times(T-p_0+q_0)$ banded Toeplitz matrix generated by $\{\theta_\ell^0\}_{\ell=0}^{q_0}$, with $\theta_0^0=1$, such that $
u_{i,(p_0)}
=
\mathcal{T}_{(p_0,q_0)}(\boldsymbol\theta_0)
\varepsilon_{i,(p_0,q_0)}$. Under heteroskedasticity, define
\[
\boldsymbol\sigma_0^2
=
(\sigma_t^{2,0}:t\in\mathcal J_{p_0,q_0})',
\qquad
D_{(p_0,q_0)}(\boldsymbol\sigma_0^2)
=
\operatorname{diag}
(\sigma_{p_0+1-q_0}^{2,0},
\sigma_{p_0+2-q_0}^{2,0},
\dots,
\sigma_T^{2,0}),
\]
so that $
\operatorname{Cov}(\varepsilon_{i,(p_0,q_0)})
=
D_{(p_0,q_0)}(\boldsymbol\sigma_0^2)$. It follows that
\begin{equation}\label{eq18}
	\Sigma_{u,(p_0,q_0)}^0
	=
	\mathcal{T}_{(p_0,q_0)}(\boldsymbol\theta_0)
	D_{(p_0,q_0)}(\boldsymbol\sigma_0^2)
	\mathcal{T}_{(p_0,q_0)}(\boldsymbol\theta_0)'.
\end{equation}
This matrix is $q_0$-banded, in the sense that $
\operatorname{Cov}(u_{it},u_{is})=0$
whenever $|t-s|>q_0$. Under time-series homoskedasticity, $
D_{(p_0,q_0)}(\boldsymbol\sigma_0^2)
=
\sigma^{2,0}I_{T-p_0+q_0},$ so \eqref{eq18} simplifies to $
\Sigma_{u,(p_0,q_0)}^0
=
\sigma^{2,0}
\mathcal{T}_{(p_0,q_0)}(\boldsymbol\theta_0)\mathcal{T}_{(p_0,q_0)}(\boldsymbol\theta_0)'$, which is the well-known banded covariance matrix of a homoskedastic MA$(q_0)$ model with $T-p_0$ observations. If $q_0=0$, \eqref{eq18} is diagonal. In general, the block
\(
\Sigma_{u,(p_0,q_0)}^0
\)
depends only on $\boldsymbol\theta_0$ and $\{\sigma_t^{2,0}\}_{t=p_0+1-q_0}^T$. Innovation variances dated prior to $p_0+1-q_0$ would affect only the first $p_0$ structural equations, which are not included in the model because the initial observations are treated in reduced form, and therefore do not appear in $\Sigma_{u,(p_0,q_0)}^0$ and cannot be separately identified.

Finally, $\Sigma_{\eta,u,(p_0,q_0)}^0$ is a $p_0\times(T-p_0)$ matrix containing the cross-covariances between the first $p_0$ initial-observation disturbances $\eta_{i1},\dots,\eta_{i,p_0}$ and the $T-p_0$ non-initial idiosyncratic errors $u_{i,p_0+1},\dots,u_{iT}$. By Assumption \ref{as:2}, the initial-observation disturbances are orthogonal to future innovations, so that $\operatorname{Cov}(\eta_{is},\varepsilon_{it})=0$ when $t>s$. Since each $u_{it}$ depends only on the current and past $q_0$ innovations, it follows that $
\operatorname{Cov}(\eta_{is},u_{it})=0$
 when $t>s+q_0$.
 
As a result, $\Sigma_{\eta,u,(p_0,q_0)}^0$ is sparse: for each row $s\leq p_0$, only columns $t-p_0$ corresponding to dates $p_0<t\leq s+q_0$ may be nonzero. In particular, all entries in row $s$ are zero whenever $s+q_0\leq p_0$. In particular, if $q_0=0$ (pure AR model), then $\Sigma_{\eta,u,(p_0,0)}^0$ is the zero matrix. If $p_0=0$ (pure MA model), then this matrix is empty. More explicitly, let $\eta_i=(\eta_{i1},\dots,\eta_{i,p_0})'$ and define the $p_0\times(T-p_0+q_0)$ primitive cross-covariance matrix
\[
\mathcal A_{(p_0,q_0)}(\Pi_{(p_0,q_0)}^0)
\equiv
\operatorname{Cov}(\eta_i,\varepsilon_{i,(p_0,q_0)})
=
\left[
\operatorname{Cov}(\eta_{is},\varepsilon_{ik})
\right]_{\substack{s=1,\dots,p_0\\
		k=p_0+1-q_0,\dots,T}},
\]
where $\operatorname{Cov}(\eta_{is},\varepsilon_{ik})=0$ whenever $k>s$. It follows that
\[
\Sigma_{\eta,u,(p_0,q_0)}^0
=
\operatorname{Cov}(\eta_i,u_{i,(p_0)})
=
\mathcal A_{(p_0,q_0)}(\Pi_{(p_0,q_0)}^0)
\mathcal{T}_{(p_0,q_0)}(\boldsymbol\theta_0)'.
\]
The total number of new parameters introduced by the cross-covariance block is
\begin{equation}\label{eq16}
	K(p_0,q_0)
	=
	\begin{cases}
		\dfrac{q_0(q_0+1)}{2},
		&
		q_0\leq p_0,
		\\[10pt]
		p_0(q_0-p_0)+\dfrac{p_0(p_0+1)}{2},
		&
		q_0>p_0.
	\end{cases}
\end{equation}
Therefore, $\Sigma_{\xi,(p_0,q_0)}(\boldsymbol\theta_0,\boldsymbol\sigma_0^2,\Pi_{(p_0,q_0)}^0)$ has $
\frac{p_0(p_0+1)}{2}
+
K(p_0,q_0)
+
q_0
+
(T-p_0+q_0)$ parameters under heteroskedasticity: the first $p_0(p_0+1)/2$ come from the covariance matrix of the initial-observation disturbances $\Sigma_{\eta,(p_0)}^0$, the next $K(p_0,q_0)$ come from the cross-covariance block $\Sigma_{\eta,u,(p_0,q_0)}^0$, and the remaining parameters are the $q_0$ moving-average coefficients $\{\theta_s^0\}_{s=1}^{q_0}$ and the $T-p_0+q_0$ innovation variances $\{\sigma_t^{2,0}\}_{t=p_0+1-q_0}^T$. Under homoskedasticity, the variance vector is replaced by the scalar $\sigma^{2,0}$, so the total number reduces to $
\frac{p_0(p_0+1)}{2}
+
K(p_0,q_0)
+
q_0
+
1$.
We stack the nuisance parameters into
\begin{equation}\label{eq17}
	\Pi_{(p_0,q_0)}^0=\Big(\{\sigma_{\eta_s}^{2,0}\}_{s=1}^{p_0},\;\{\sigma_{\eta_s,\eta_t}^0\}_{1\leq s<t\leq p_0},\;\{\sigma_{\eta_s,\varepsilon_k}^0\}_{\,p_0+1-q_0\leq k\leq s,\;\max\{1,p_0+1-q_0\}\leq s\leq p_0}\Big)'.
\end{equation}
Overall, the number of covariance parameters in $\vartheta$ for a model of order $(p_0,q_0,r_0)$ is
\begin{equation}\label{eqD}
d(p_0,q_0,r_0)
=
p_0+q_0+(T-p_0+q_0)
+\frac{r_0(r_0+1)}{2}
+(T-r_0)r_0
+\frac{p_0(p_0+1)}{2}
+K(p_0,q_0).
\end{equation}
\section{Estimation and inference for $\vartheta^0$}\label{sec3}

The dimension of the unknown parameters $\vartheta^0$ depends on the true ARMA order and number of factors $(p_0,q_0,r_0)$. In settings where the researcher does not know the true order $(p_0,q_0,r_0)$, the dimension of the structural parameters $\vartheta^0$ is also unknown. Thus, it is convenient to separate the problem of estimating $\vartheta^0$ conditional on the true orders $(p_0,q_0,r_0)$ from the problem of estimating the orders $(p_0,q_0,r_0)$.

In this section, we consider the problem of estimating $\vartheta^0$ using either Gaussian quasi-maximum likelihood (QMLE) or the generalized method of moments (GMM), conditional on the model order being known and equal to $(p_0,q_0,r_0)$. In Section \ref{sec4} we discuss how to consistently estimate the order $(p_0,q_0,r_0)$.\footnote{When the model order is consistently estimated and inference is then conducted using the estimator produced by the selected model, inference has the same pointwise asymptotic validity as if the order were known, provided the corresponding inference conditions hold. However, this does not imply uniform validity over the parameter space. A consequence of this is that in finite samples the coverage of confidence intervals and the size of tests may differ from their nominal levels when competing model orders are difficult to distinguish (for example, if $\lambda_{\min}(\Psi_{(r_0)}^{0})$ is very close to zero). See \citet{leeb2005model} for a detailed explanation.}

Throughout this section, because $(p_0,q_0,r_0)$ are assumed known, we use $\Sigma(\vartheta)$ as shorthand for $\Sigma_{(p_0,q_0,r_0)}(\vartheta)$ and $\Sigma(\vartheta^0)$ for the covariance matrix evaluated at the true parameters. Moreover, we write $d_0=d(p_0,q_0,r_0)$. 

\subsection{QMLE}\label{sec3.1}

 Define $\boldsymbol\delta^\dag
\equiv
\Gamma_{(p_0)}(\boldsymbol\phi)\boldsymbol\delta_{(p_0)}$. The Gaussian quasi-log-likelihood function is given by
\[
\ell_N(\vartheta,\boldsymbol\delta^\dag)
=
-\frac{N}{2}\ln\lvert\Sigma(\vartheta)\rvert
-\frac{1}{2}\sum_{i=1}^N
(y_i-\boldsymbol\delta^\dag)'
\Sigma(\vartheta)^{-1}
(y_i-\boldsymbol\delta^\dag).
\]
Concentrating out $\boldsymbol\delta^\dag$, which is estimated by $\bar y$, and dividing by $N/2$ yields\footnote{The divisor $1/N$ in \eqref{eqS_N} is the one implied by the concentrated Gaussian likelihood. Using $1/(N-1)$ instead is asymptotically equivalent.}
\[
\frac{2}{N}\ell_N^{\mathrm{conc}}(\vartheta)
=
-\ln\lvert\Sigma(\vartheta)\rvert
-\tr\left[S_N\Sigma(\vartheta)^{-1}\right].
\]
Then, the QMLE of $\vartheta$ is defined as
\begin{equation}\label{eq20}
	\widehat\vartheta_{\mathrm{QMLE}}
	=
	\arg\max_{\vartheta\in\Theta_{(p_0,q_0,r_0)}}
	-\ln\lvert\Sigma(\vartheta)\rvert
	-\tr\left[S_N\Sigma(\vartheta)^{-1}\right].
\end{equation}
The population objective function is $
Q^{\mathrm{QMLE}}(\vartheta)
=
-\ln\lvert\Sigma(\vartheta)\rvert
-\tr\left[
\Sigma(\vartheta^0)\Sigma(\vartheta)^{-1}
\right]$. We maintain the assumption that the parameters of the model are generically identified for the bound on $T$ in Assumption~\ref{as:6}.
\begin{assumption}\label{as:7}
	Under Assumptions~\ref{as:1}--\ref{as:6}, for Lebesgue-almost every parameter configuration
	$\vartheta^0\in\Theta_{(p_0,q_0,r_0)}$,
	and every $\widetilde\vartheta\in\Theta_{(p_0,q_0,r_0)}$, $
	\Sigma(\widetilde\vartheta)=\Sigma(\vartheta^0)\
	\Longrightarrow\
	\widetilde\vartheta=\vartheta^0$.
\end{assumption}
A formal proof of the general result can be derived by extending the identification argument of \citet{bai2025global} to the ARMA specification, but it can be quite lengthy.\footnote{The identification result for this more general class of models is, in general, slightly weaker than those established in \cite{bai2025global} for the AR$(1)$ case. In that paper, the authors establish global identification for almost all configurations of the unrestricted factors $F_{2}^{0}$ for every fixed value of the remaining parameters. Thus, the genericity argument was only employed with respect to the unrestricted factors. Here, the covariance structure of $\xi_i$ (which does not depend on $F_{2}^{0}$) takes a more complicated form and identification typically needs to rule out additional null subsets of the parameter space. Thus, requiring genericity with respect to the whole parameter space is the adequate restriction in this more sophisticated setting.} To illustrate how the extension would proceed, we provide a proof of this result for an ARMA$(1,q)$ panel with $r$ interactive effects in the Supplementary Appendix \ref{Ap:G}. We omit the general proof to maintain focus on estimation, inference and model selection. Since the population QMLE objective is maximized precisely when $\Sigma(\vartheta)=\Sigma(\vartheta^0)$, Assumption~\ref{as:7} implies that $\vartheta^0$ is generically its unique maximizer.

Therefore, under Assumptions \ref{as:1}--\ref{as:7} and correct specification of the model order $(p_0,q_0,r_0)$, standard QMLE theory \citep{white1982maximum} implies that the QMLE is consistent and asymptotically normal:
\begin{theorem}\label{theo:1}
	Under Assumptions \ref{as:1}--\ref{as:7} and correct specification of the model order $(p_0,q_0,r_0)$, the QMLE is generically consistent and asymptotically normal:
	\[
	\widehat\vartheta_{\mathrm{QMLE}}
	\xrightarrow{p}
	\vartheta^0,
	\qquad
	\sqrt N
	\left(
	\widehat\vartheta_{\mathrm{QMLE}}-\vartheta^0
	\right)
	\xrightarrow{d}
	\mathcal N(0,V_{\mathrm{QMLE}}).
	\]
\end{theorem}
A proof of this result is provided in the Supplementary Appendix \ref{ap:theo1}. The asymptotic variance of the QMLE is given by $
V_{\mathrm{QMLE}}
=
H_{\mathrm{QMLE}}^{-1}
J_{\mathrm{QMLE}}
H_{\mathrm{QMLE}}^{-1}$,
where
\[
H_{\mathrm{QMLE}}
=
-\E\!\left[
\frac{\partial^2\ell_i(\vartheta^0,\boldsymbol\delta^{\dag 0})}
{\partial\vartheta\,\partial\vartheta'}
\right],
\qquad
J_{\mathrm{QMLE}}
=
\E\!\left[
\frac{\partial\ell_i(\vartheta^0,\boldsymbol\delta^{\dag 0})}
{\partial\vartheta}
\frac{\partial\ell_i(\vartheta^0,\boldsymbol\delta^{\dag 0})}
{\partial\vartheta'}
\right],
\]
and $\ell_i(\vartheta,\boldsymbol\delta^\dag)$ denotes the per-individual quasi-log-likelihood contribution $
\ell_i(\vartheta,\boldsymbol\delta^\dag)
=
-\frac{1}{2}\ln\lvert\Sigma(\vartheta)\rvert
-\frac{1}{2}
(y_i-\boldsymbol\delta^\dag)'
\Sigma(\vartheta)^{-1}
(y_i-\boldsymbol\delta^\dag)$, where $
\boldsymbol\delta^{\dag 0}
=
\Gamma_{(p_0)}(\boldsymbol\phi_0)
\boldsymbol\delta_{(p_0)}^0$
is the true unrestricted mean, consistently estimated by $\bar y$. Thus, a consistent estimator of $V_{\mathrm{QMLE}}$ is $
\widehat V_{\mathrm{QMLE}}
=
\widehat H_{\mathrm{QMLE}}^{-1}
\widehat J_{\mathrm{QMLE}}
\widehat H_{\mathrm{QMLE}}^{-1}$, where
\[
\widehat H_{\mathrm{QMLE}}
=
-\frac{1}{N}\sum_{i=1}^N
\frac{\partial^2\ell_i(\widehat\vartheta_{\mathrm{QMLE}},\bar y)}
{\partial\vartheta\,\partial\vartheta'},
\qquad
\widehat J_{\mathrm{QMLE}}
=
\frac{1}{N}\sum_{i=1}^N
\left(
\frac{\partial\ell_i(\widehat\vartheta_{\mathrm{QMLE}},\bar y)}
{\partial\vartheta}
\right)
\left(
\frac{\partial\ell_i(\widehat\vartheta_{\mathrm{QMLE}},\bar y)}
{\partial\vartheta}
\right)'.
\]
Alternatively, we can consistently estimate $H_{\mathrm{QMLE}}$ using the Gaussian information matrix:
\[
[\widehat H_{\mathrm{QMLE}}]_{ab}^{I}
=
\frac{1}{2}\tr\left[
\Sigma(\widehat\vartheta_{\mathrm{QMLE}})^{-1}
\widehat\Sigma_a
\Sigma(\widehat\vartheta_{\mathrm{QMLE}})^{-1}
\widehat\Sigma_b
\right],
\]
where, for $a=1,\dots,d_0$, $\widehat\Sigma_a$ denotes the
derivative of $\Sigma(\vartheta)$ with respect to the $a$-th
component of $\vartheta$, evaluated at
$\widehat\vartheta_{\mathrm{QMLE}}$.
\subsection{GMM}\label{sec3.2}

An alternative consists in estimating $\vartheta$ through GMM using the information contained in $\Sigma(\vartheta)$. The unrestricted mean is estimated by $\bar y$ and concentrated out, so that GMM focuses only on the parameters entering the covariance matrix. Let $c_N=\frac{N-1}{N}$. Under Assumptions \ref{as:1}--\ref{as:5}, $\E[S_N]
=
c_N\Sigma(\vartheta^0)
$. Define
$
m(\vartheta)
=
\vech(\Sigma(\vartheta))$, and let
$\dot T
=
\frac{T(T+1)}{2}$ be the number of unique second-moment conditions implied by the symmetry of $\Sigma(\vartheta)$. Accordingly, $m(\vartheta)$ is a $\dot T\times1$ vector collecting the distinct elements of $\Sigma(\vartheta)$. Define the population individual moment function
$$
g_i^0(\vartheta)
=
m_i^0-m(\vartheta),
\qquad
m_i^0
=
\vech\!\left[
(y_i-\boldsymbol\delta^{\dag 0})
(y_i-\boldsymbol\delta^{\dag 0})'
\right].
$$
Then $\E[g_i^0(\vartheta^0)]=0$. For feasible estimation, define
\[
\widehat m_i
=
\vech\!\left[
(y_i-\bar y)(y_i-\bar y)'
\right],
\qquad
m_N
=
\frac{1}{N}\sum_{i=1}^N\widehat m_i
=
\vech(S_N).
\]
The feasible sample moment vector is
$\bar g_N(\vartheta)=c_N^{-1}m_N-m(\vartheta)$ and satisfies $\E[\bar g_N(\vartheta^0)]=0$. Moreover,
$\bar g_N(\vartheta^0)$ differs from the sample average of
$g_i^0(\vartheta^0)$ by $o_p(N^{-1/2})$. Thus, concentrating out the
unrestricted mean has no first-order effect on the sample moment vector. Let $W_N\in\mathbb R^{\dot T\times\dot T}$ be a positive definite weighting matrix such that $W_N\xrightarrow{p}W\succ 0$. The GMM objective function is
\begin{equation}\label{eq24}
	Q_N(\vartheta)
	=
	\bar g_N(\vartheta)'W_N\bar g_N(\vartheta).
\end{equation}
Since $T$ is fixed, the number of moment conditions $\dot T$ does not grow with $N$, and standard GMM asymptotics apply. Therefore, the GMM estimator is defined as
\begin{equation}\label{eq25}
	\widehat\vartheta_{\mathrm{GMM}}
	=
	\arg\min_{\vartheta\in\Theta_{(p_0,q_0,r_0)}}
	Q_N(\vartheta).
\end{equation}
The theorem below characterizes the asymptotic behavior of the GMM estimator:
\begin{theorem}\label{theo:2}
	Under Assumptions \ref{as:1}--\ref{as:7}, correct specification of the model order $(p_0,q_0,r_0)$, and $W_N\xrightarrow{p}W\succ0$, the GMM estimator is generically consistent and asymptotically normal:
	\[
	\widehat\vartheta_{\mathrm{GMM}}
	\xrightarrow{p}
	\vartheta^0,
	\qquad
	\sqrt N
	\left(
	\widehat\vartheta_{\mathrm{GMM}}-\vartheta^0
	\right)
	\xrightarrow{d}
	\mathcal N(0,V_{\mathrm{GMM}}).
	\]
\end{theorem}
A proof of Theorem \ref{theo:2} is provided in the Supplementary Appendix \ref{ap:theo2}. The variance is
\begin{equation}\label{eq26}
	V_{\mathrm{GMM}}
	=
	\left(G^{0\prime}WG^0\right)^{-1}
	G^{0\prime}W\Upsilon WG^0
	\left(G^{0\prime}WG^0\right)^{-1},
\end{equation}
where
$$
G(\vartheta)
=
\frac{\partial m(\vartheta)}{\partial\vartheta'},
\qquad
G^0
=
G(\vartheta^0),
\qquad
\Upsilon
=
\E\!\left[
g_i^0(\vartheta^0)g_i^0(\vartheta^0)'
\right].
$$
Conditional on $\Upsilon$ being positive definite, an optimal GMM estimator can be obtained using $W=\Upsilon^{-1}$, which implies that $V_{\mathrm{Eff}}= \left(G^{0\prime}\Upsilon^{-1}G^0\right)^{-1}.$ In Lemma \ref{lemma:a1}, we show that $G(\vartheta^0)$ is generically full rank, implying that $V_{\mathrm{Eff}}$ is generically positive definite. While $\Upsilon$ is unobserved, it can be consistently estimated by
\[
\widehat\Upsilon
=
\frac{1}{Nc_N^2}
\sum_{i=1}^N
(\widehat m_i-m_N)(\widehat m_i-m_N)'.
\]
In this case, a consistent estimator of the efficient GMM variance is $
\widehat V_{\mathrm{Eff}}
=
\left(
\widehat G'\widehat\Upsilon^{-1}\widehat G
\right)^{-1}$, where $
\widehat G
=
G(\widehat\vartheta_{\mathrm{GMM}})$.\footnote{A necessary condition for $\widehat\Upsilon$
to be invertible is $N>\dot T$. Otherwise, the proposed efficient GMM estimator is not well-defined. When $N$ is only slightly larger than $\dot T$, $\widehat\Upsilon$ 	may be poorly conditioned, potentially leading to poor finite-sample performance, as illustrated by the simulation results in Section~\ref{sec6}.} Additionally, under Assumptions~\ref{as:1}--\ref{as:7}, if $\Upsilon$ is positive definite and $\dot T>d_0$, the overidentification test of \citet{hansen1982large}, based on $W_N=\widehat\Upsilon^{-1}$, is asymptotically valid for Lebesgue-almost every parameter value.

	\section{Model selection}\label{sec4}
		
In this section we construct a generically consistent estimator of the model order $(p_0,q_0,r_0)$. Previous literature in short dynamic panels with interactive effects has discussed approaches for determining the number of factors. For the AR$(1)$ case, \cite{hayakawa2023short} develop a sequential likelihood-ratio procedure and establish local consistency of the resulting estimator of the number of factors. \cite{bai2024likelihood} suggests a likelihood-based information criterion motivated by \cite{bai2002determining}. Jointly estimating $(p_0,q_0,r_0)$ requires comparing candidate models that may not be nested, including distinct specifications with the same parameter dimension. 
	
For every feasible candidate order $(p,q,r)$ we impose the following regularity conditions over the candidate parameter spaces:
	
	\begin{assumption}\label{as:8}
		For every candidate order $(p,q,r)$ the parameter space $\Theta_{(p,q,r)}$ satisfies the following conditions 1--4:
		\begin{enumerate}
			\item $\Theta_{(p,q,r)}$ is a compact subset of $\mathbb R^{d(p,q,r)}$ with nonempty interior.
			
			\item The roots of the MA polynomial lie outside the unit circle.
			
			\item All covariance parameters collected in $\Pi_{(p,q)}$ are jointly feasible as covariances of the disturbances $(\eta_i',\varepsilon_i')'$, uniformly over
			$\Theta_{(p,q,r)}$. Moreover
				\[
			\inf_{\vartheta\in\Theta_{(p,q,r)}}
			\lambda_{\min}\!\left[
			\Sigma_{\xi,(p,q)}
			\bigl(
			\boldsymbol\theta,
			\boldsymbol\sigma^2,
			\Pi_{(p,q)}
			\bigr)
			\right]
			\geq 0,\quad
			\inf_{\vartheta\in\Theta_{(p,q,r)}}
			\min_t\sigma_t^2
			\geq0,
			\quad
			\inf_{\vartheta\in\Theta_{(p,q,r)}}
			\lambda_{\min}(\Psi_{(r)})
			\geq 0
			\]
			\item There exists a constant $\underline c>0$ such that $
			\inf_{\vartheta\in\Theta_{(p,q,r)}}
			\lambda_{\min}\!\left[
			\Sigma_{(p,q,r)}(\vartheta)
			\right]
			\geq\underline c$.
		\end{enumerate}
		Additionally, for every pair of feasible triples
		$(p,q,r)$ and $(p',q',r')$ satisfying $p \leq p'$, $q \leq q'$ and $r\leq r'$, for every
		$\vartheta\in\Theta_{(p,q,r)}$ there exists
		$\vartheta'\in\Theta_{(p',q',r')}$ such that $
		\Sigma_{(p',q',r')}(\vartheta')
		=
		\Sigma_{(p,q,r)}(\vartheta)$.
	\end{assumption}
	
Assumptions \ref{as:5} and \ref{as:8} impose analogous compactness, covariance-feasibility, and uniform positive-definiteness conditions on the corresponding parameter spaces. One difference is that Assumption \ref{as:5} requires the actual true parameter $\vartheta^0$ to be an interior point of the true-order parameter space, whereas no analogous requirement is imposed on parameter representations belonging to alternative candidate spaces beyond that the interior is nonempty.\footnote{This implies that $\Theta_{(p,q,r)}$ has strictly positive Lebesgue measure in $\mathbb{R}^{d(p,q,r)}$.} Indeed, when an overparameterized candidate specification reproduces the true covariance matrix $\Sigma\left(\vartheta^{0}\right)$, the corresponding parameter vector may lie on the boundary of the candidate parameter space.
	
\subsection{Joint estimation of $(p_0,q_0,r_0)$}\label{sec4.2}

In this subsection we discuss how to jointly estimate the model order
$(p_0,q_0,r_0)$. The set of feasible model orders (those satisfying
Assumption~\ref{as:6}) is
\[
\mathcal{G}
=
\big\{
(p,q,r)\in\mathbb N^{3}_{0}:\;
2(p+q+r+1)-\min\{p,q\}\le T
\big\}.
\]
For any triple $(p,q,r)$, we have
\begin{gather*}
	\Sigma_{(p,q,r)}(\vartheta_{(p,q,r)})
	=
	\Gamma_{(p)}(\boldsymbol\phi)
	\big(
	F_{(r)}\Psi_{(r)} F_{(r)}'
	+
	\Sigma_{\xi,(p,q)}
	\bigl(
	\boldsymbol\theta,
	\boldsymbol\sigma^2,
	\Pi_{(p,q)}
	\bigr)
	\big)
	\Gamma_{(p)}(\boldsymbol\phi)'\\
	\vartheta_{(p,q,r)}
	=
	\bigl(
	\boldsymbol\phi',
	\boldsymbol\theta',
	\boldsymbol\sigma^{2\prime},
	\vech(\Psi_{(r)})',
	\operatorname{vec}(F_2)',
	\Pi_{(p,q)}'
	\bigr)'
\end{gather*}
Moreover, for each feasible order $(p,q,r)$ denote by $\mathcal{M}_{(p,q,r)}$ the class of $T\times T$ covariance matrices that admit such a representation,
\[
\mathcal{M}_{(p,q,r)}
=
\big\{
\Sigma_{(p,q,r)}(\vartheta):
\vartheta\in\Theta_{(p,q,r)}
\big\},
\]
where we drop the $(p,q,r)$ subscript in $\vartheta$ to simplify notation.

Note that the sequence $\{\mathcal{M}_{(p,q,r)}\}_{(p,q,r)\in\mathcal{G}}$ is nested with respect to monotone index comparisons
so that $\mathcal M_{(p,q,r)}
\subseteq
\mathcal M_{(p',q',r')}$ when
$
(p,q,r)<(p',q',r')$ (i.e. each component is weakly smaller
and at least one is strictly smaller). This automatically implies that $\Sigma\left(\vartheta^{0}\right) \in \mathcal{M}_{(p,q,r)}$ for every feasible triple such that $(p_0,q_0,r_0)<(p,q,r)$. Intuitively, it should also be the case that $\Sigma\left(\vartheta^{0}\right) \notin \mathcal{M}_{(p,q,r)}$ generically when $(p,q,r)<(p_0,q_0,r_0)$.

This nesting property, however, does not allow for comparison across
all models. When the only unknown order was $r_0$, a model with $r_0$
factors trivially nests any model with $r<r_0$ factors. In the present setting, an analogous argument applies only when $(p,q,r)$ and $(p_0,q_0,r_0)$ are ordered componentwise. Instead, models with nonmonotonic order differences (for example $p>p_0$ but $q<q_0$ and $r<r_0$) need not be nested, so direct comparison is no longer straightforward. Consequently, a different approach is required.

We proceed by comparing different models by their parameter dimension $d(p,q,r)$, defined in \eqref{eqD}. Consequently, for a model of order $(p_0,q_0,r_0)$ we can classify all alternative candidates $(p,q,r) \in \mathcal{G}$ different from $(p_0,q_0,r_0)$ into those having strictly smaller dimension:
\[
\mathcal G_0^{-}
=
\left\{
(p,q,r)\in\mathcal G:
d(p,q,r)<d(p_0,q_0,r_0)
\right\},
\]
equal dimension\footnote{For example, when $T=6$, the models of order
	$(0,2,0)$ and $(1,1,0)$ both have dimension $10$. This set might be
	empty depending on the particular values of $T$ and $(p_0,q_0,r_0)$,
	in which case the comparison of different models simplifies.}:
\[
\mathcal G_0^{=}
=
\left\{
(p,q,r)\in\mathcal G\setminus\{(p_0,q_0,r_0)\}:
d(p,q,r)=d(p_0,q_0,r_0)
\right\},
\]
and strictly larger dimension:
\[
\mathcal G_0^{+}
=
\left\{
(p,q,r)\in\mathcal G:
d(p,q,r)>d(p_0,q_0,r_0)
\right\}.
\]
These three cases play different roles in model selection. We
first establish that candidate models with strictly smaller effective
dimension cannot, generically, reproduce the true covariance matrix

\begin{proposition}\label{prop:1}
	Under Assumptions
	\ref{as:1}--\ref{as:8}, the set
	\[
	\mathcal E_{<d_0}
	=
	\left\{
	\vartheta\in\Theta_{(p_0,q_0,r_0)}^\circ:
	\Sigma_{(p_0,q_0,r_0)}(\vartheta)
	\in
	\bigcup_{\substack{(p,q,r)\in\mathcal G^{-}_{0}}}
	\mathcal M_{(p,q,r)}
	\right\}
	\]
	has $d_0$-dimensional Lebesgue measure zero. Consequently, for
	Lebesgue-almost every parameter configuration $\vartheta^0\in\Theta_{(p_0,q_0,r_0)}^\circ$, $
	\Sigma\left(\vartheta^{0}\right)\notin\mathcal M_{(p,q,r)}$
	for every $(p,q,r)\in\mathcal G^{-}_{0}$.
\end{proposition}
Here, $\Theta^\circ_{(p_0,q_0,r_0)}$ denotes the
interior of the parameter space.\footnote{Because by Assumption \ref{as:5} $\vartheta^{0}$ is interior, focusing on the interior of the parameter space is sufficient.} A proof of this result is available in Appendix \ref{ap:prop1}. Proposition \ref{prop:1} applies to every candidate model with strictly fewer parameters than the true model, regardless of whether the models are nested or not. Indeed, the argument underlying the proposition is not specific to the short-$T$ ARMA--factor covariance structure and applies to a broader class of models. We briefly discuss this in subsection \ref{sec4.3} 

We next move on to the case of models of equal dimension but different order. If $\mathcal G_0^{=}$ is nonempty, consider the following Proposition
\begin{proposition}\label{prop:2}
	Under Assumptions \ref{as:1}--\ref{as:8}, the set
	\[
	\mathcal E_{=d_0}
	=
	\left\{
	\vartheta\in\Theta_{(p_0,q_0,r_0)}^\circ:
	\Sigma_{(p_0,q_0,r_0)}(\vartheta)
	\in
	\bigcup_{(p,q,r)\in\mathcal G_0^{=}}
	\mathcal M_{(p,q,r)}
	\right\}
	\]
		has $d_0$-dimensional Lebesgue measure zero. Consequently, for
		Lebesgue-almost every parameter configuration $\vartheta^0\in\Theta_{(p_0,q_0,r_0)}^\circ$, $
	\Sigma\left(\vartheta^{0}\right)\notin\mathcal M_{(p,q,r)}$
	for every $(p,q,r)\in\mathcal G^{=}_{0}$.
\end{proposition}
A proof of this result is available in Appendix \ref{ap:prop2}. While the results for $\mathcal G_0^{-}$ and $\mathcal G_0^{=}$ are very similar, the proofs of Propositions \ref{prop:1} and \ref{prop:2} are substantially different. The latter exploits rank restrictions specific to the short-$T$ ARMA panel models with interactive effects. In particular, Lemma \ref{lemma:a2} in Appendix \ref{Ap:B} establishes that the sums $p_0+r_0$ and $q_0+r_0$ are generically identified from the covariance structure of the model. Combining Propositions \ref{prop:1} and \ref{prop:2}, it follows that any model of order $(p,q,r)$ with $d(p,q,r) \leq d(p_0,q_0,r_0)$ that can represent $\Sigma\left(\vartheta^{0}\right)$ must indeed be $(p_0,q_0,r_0)$ except for a subset of $\Theta_{(p_0,q_0,r_0)}^{\circ}$ of Lebesgue measure zero. Thus, a BIC-type information criterion will be able to generically distinguish the true order $(p_0,q_0,r_0)$ from any alternative $(p,q,r)$ with $d(p,q,r) \leq d(p_0,q_0,r_0)$ because the population negative quasi-log-likelihood will exceed its value at the true covariance matrix by a strictly positive amount for any such $(p,q,r)$.

This means that, generically, a necessary condition for any candidate model $(p,q,r) \neq (p_0,q_0,r_0)$ satisfying $\Sigma\left(\vartheta^{0}\right) \in \mathcal{M}_{(p,q,r)}$ is that $d(p,q,r)>d(p_0,q_0,r_0)$. In this case, a BIC-type information criterion will also be able to distinguish the true order $(p_0,q_0,r_0)$ from any alternative $(p,q,r)$. Here, the discussion of whether such a model can indeed satisfy $\Sigma\left(\vartheta^{0}\right) \in \mathcal{M}_{(p,q,r)}$ is immaterial. If such a model cannot generate $\Sigma\left(\vartheta^{0}\right)$, its population negative quasi-log-likelihood exceeds its value at the true covariance matrix by a strictly positive amount so the information criterion will consistently select the true triple $(p_0,q_0,r_0)$. Instead, if it can generate $\Sigma\left(\vartheta^{0}\right)$, it attains the same population fit as the true model but receives a strictly larger penalty, so the BIC-type criterion will also select the true triple $(p_0,q_0,r_0)$. Hence, the information criterion can asymptotically distinguish the true model from all higher-dimensional candidates in either case.

We formalize this argument below. For each candidate triple $(p,q,r)\in\mathcal G$, define the QMLE estimator and associated minimized objective value by
\[
\widehat\vartheta_{(p,q,r)}
\in
\arg\min_{\vartheta\in\Theta_{(p,q,r)}}
L_N(\vartheta_{(p,q,r)}),
\qquad
\widehat L_{N(p,q,r)}
=
L_N(\widehat\vartheta_{(p,q,r)}),
\]
where, for each candidate order,
\[
L_N(\vartheta_{(p,q,r)})
=\ln\lvert\Sigma_{(p,q,r)}(\vartheta_{(p,q,r)})\rvert
+\tr\!\left[S_N\Sigma_{(p,q,r)}(\vartheta_{(p,q,r)})^{-1}\right]
\]
is the negative normalized concentrated quasi-log-likelihood in
Section~\ref{sec3.1}. We define the information
criterion
\begin{equation}\label{eq32}
	IC_N(p,q,r)
	=
	\widehat L_{N(p,q,r)}
	+
	\kappa\,\frac{d(p,q,r)\log N}{N},
\end{equation}
where $\kappa>0$ is a fixed constant.\footnote{For $\kappa=1$, minimizing the proposed criterion is equivalent
to minimizing the BIC based on the Gaussian quasi-likelihood.} The selected model order is
\begin{equation}\label{eq33}
	(\widehat p,\widehat q,\widehat r)
	=
	\arg\min_{(p,q,r)\in\mathcal G}
	IC_N(p,q,r).
\end{equation}

This information criterion permits to consistently estimate the true model order $(p_0,q_0,r_0)$:

\begin{theorem}\label{theo:3}
	Under Assumptions \ref{as:1}--\ref{as:8}, for
	Lebesgue-almost every
	$\vartheta^0\in\Theta_{(p_0,q_0,r_0)}^\circ$ configuration, $
	\lim_{N\to\infty}
	\mathbb P\!\left(
	(\widehat p,\widehat q,\widehat r)
	=
	(p_0,q_0,r_0)
	\right)
	=
	1$.
\end{theorem}

The proof of Theorem \ref{theo:3} is provided in Appendix \ref{ap:theo3}. An immediate corollary of this result is that if the model order is partially known then the unknown orders can also be consistently estimated. For example, if a researcher is certain about the dynamic order of the model $(p_0,q_0)$ but is unsure about the number of factors $r_0$, they can still estimate $r_0$ via the information criterion proposed here. In this example, the search should be conducted over the feasible values of $r_0$ given $(T,p_0,q_0)$. 

\subsection{Dimension-based model-selection principle for possibly non-nested models}\label{sec4.3}

The argument underlying Proposition \ref{prop:1} is not specific to the
ARMA--factor covariance structure. More generally, it applies to
finite-dimensional models whose observable implications can be represented
by smooth maps into a common Euclidean space. The geometric principle of the
argument is summarized by the following corollary.

\begin{corollary}\label{coro:1}
	Consider two models whose observable implications are characterized by
	maps
	\[
	m_j:\Theta_j\subset\mathbb R^{d_j}\longrightarrow\mathbb R^K,
	\qquad j\in\{0,1\}.
	\]
	Suppose that $m_0$ is continuously differentiable on
	$\Theta_0^\circ$, that $m_1$ admits a continuously differentiable
	extension to an open neighborhood of $\Theta_1$, and that
	$\operatorname{rank}Dm_0(\vartheta)=d_0$ for Lebesgue-almost every
	$\vartheta\in\Theta_0^\circ$. If $d_1<d_0$, then the set $
	\left\{
	\vartheta\in\Theta_0^\circ:
	m_0(\vartheta)\in m_1(\Theta_1)
	\right\}$ has $d_0$-dimensional Lebesgue measure zero.
\end{corollary}

The proof of Proposition \ref{prop:1} in Appendix \ref{ap:prop1}
also yields Corollary \ref{coro:1}, with only minor changes in
notation. Related dimension arguments are used in algebraic statistics
to study generic identifiability and model distinguishability \citep{sullivant2023algebraic}. In the present setting, if the observable map of model $0$ has
full-column-rank Jacobian almost everywhere and $d_1<d_0$, then model
$1$ can reproduce the observable implications of model $0$ only for a
Lebesgue-null subset of $\Theta_0^\circ$. This conclusion does not
require the models to be nested.

The corollary connects this geometric separation result to model selection for possibly non-nested models. Take model $0$ in Corollary~\ref{coro:1} to be the correctly specified true model, with parameter dimension $d_0$ and true parameter $\vartheta^0\in\Theta_0^\circ$, and consider a fixed finite collection of candidate models satisfying the stated regularity conditions underlying \eqref{eq32}--\eqref{eq33}. For each candidate model $1$ with $d_1<d_0$, Corollary~\ref{coro:1} implies that the set of true-model parameters $\vartheta\in\Theta_0^\circ$ for which $m_0(\vartheta)\in m_1(\Theta_1)$ is Lebesgue null. Outside the finite union (over alternative candidate models) of these exceptional sets, every candidate having fewer parameters than the true model has a strictly positive population criterion gap. A candidate having more than $d_0$ parameters either has such a gap or reproduces $m_0(\vartheta^0)$, in which case the difference between the minimized sample criteria is $O_p(N^{-1})$ and is dominated by the penalty of order $\log N/N$. Hence, generically, the criterion distinguishes the true model from every candidate having a different parameter dimension.

This result complements the more general information-criterion theory in \citet{sin1996information} and \citet{andrews2001consistent}. \citet{sin1996information} establish selection of the model with the lower optimized population KLIC and, when the optimized KLICs coincide, of the more parsimonious model. \citet{andrews2001consistent} establish GMM model-and-moment selection consistency under an identification condition requiring a unique valid specification that maximizes the number of overidentifying restrictions. These results characterize selection once it has been established which candidates minimize population KLIC or, in the GMM setting, that the correct model and moment specification is unique. Corollary~\ref{coro:1} establishes, under the regularity conditions imposed, that a lower-dimensional candidate can reproduce the observable implications of the true model only on a Lebesgue-null subset of the true model's parameter space. Equal-dimensional candidates are not covered by this argument and require a model-specific separation, like the one provided here in Proposition~\ref{prop:2}. 

\section{Extensions with covariates}\label{sec5}

Consider the model in \eqref{eq1} with strictly exogenous covariates
\begin{equation}\label{eq34}
	y_{it}=\sum_{s=1}^{p_0}\phi_s^0y_{i,t-s}
	+\delta_t^0+\lambda_i'f_t^0+x_{it}'\beta^0+u_{it},
\end{equation}
where $x_{it}\in\mathbb R^k$ and $u_{it}$ is defined in \eqref{eq2}.
Let $w_i=(x_{i1}',\dots,x_{iT}')'\in\mathbb R^{kT}$ with $\mathbb{V}(w_i)\succ 0$,  $\E(\varepsilon_{it}\mid w_i,\lambda_i)=0$ for every
$t\in\mathcal J_{p_0,q_0}$, and assume analogous moment and orthogonality conditions on the innovations and projected initial residuals. We allow $x_{is}$ to be correlated with factors $f_t$ and loadings $\lambda_i$. The projection of the initial $p_0$ observations is now given by:
\[
y_{is}=\delta_s^{*0}+c_s^{0\prime}w_i+\lambda_i'f_s^{*0}+\eta_{is},
\qquad s=1,\dots,p_0.
\]
Then, we proceed as in Section 2.2 of \cite{bai2024likelihood} and deal with the dependence between $x_{it}$ and $\lambda_i$ via a Mundlak–Chamberlain (\cite{mundlak1978pooling}, \cite{chamberlain1982multivariate}) projection. We can then write $\lambda_i$ as 
$$ \lambda_i=a^0+A^0w_i+v_i.$$ 
Substituting, the model can be written as:
\begin{gather*}
	y_{is}=\delta_s^{*0}+c_s^{0\prime}w_i
	+f_s^{*0\prime}a^0+f_s^{*0\prime}A^0w_i+v_i'f_s^{*0}+\eta_{is},
	\qquad s\leq p_0,\\
	y_{it}=\sum_{s=1}^{p_0}\phi_s^0y_{i,t-s}
	+\delta_t^0+x_{it}'\beta^0
	+f_t^{0\prime}a^0+f_t^{0\prime}A^0w_i+v_i'f_t^0+u_{it},
	\qquad t>p_0.
\end{gather*}
By construction, $v_i$ is orthogonal to $w_i$,
and $\eta_{is}$ is orthogonal to both $w_i$ and $v_i$. Similarly, $u_{it}$ is orthogonal to $w_i$ and $v_i$ as well.
Absorbing $f_s^{*0\prime}a^0$ and $f_t^{0\prime}a^0$ into the time effects and relabeling gives
\[
B_{(p_0)}(\boldsymbol\phi_0)y_i
=\boldsymbol\delta_{(p_0)}^0+C^0w_i+F_{(r_0)}^0v_i+\xi_i^0,
\]
\[
y_i
=\Gamma_{(p_0)}(\boldsymbol\phi_0)\left[\boldsymbol\delta_{(p_0)}^0+C^0w_i+F_{(r_0)}^0v_i+\xi_i^0\right],
\]
where  the rest of the parameters (after the appropriate normalizations) are defined as before, and $
	C^0=C(\vartheta^{0},\varXi^{0})=
	\begin{pmatrix}
		(c_1^0,\dots,c_{p_0}^0)'\\
		[0_{(T-p_0)\times p_0}\; I_{T-p_0}]\otimes\beta^{0\prime}
	\end{pmatrix}+F_{(r_0)}^0A^0
	$, where $\varXi^0= \bigl(
	\beta^{0'}, c_1^{0'},\dots,c_{p_0}^{0'}, \operatorname{vec}(A^0)' \bigr)'$ stacks the new parameters. Let
$z_i(\vartheta,\varXi,\boldsymbol\delta_{(p_0)})
=
y_i-\Gamma_{(p_0)}(\boldsymbol\phi)
\bigl[
\boldsymbol\delta_{(p_0)}
+C(\vartheta,\varXi)w_i
\bigr]$.
The covariance of $z_i(\vartheta^0,\varXi^0,\boldsymbol\delta_{(p_0)}^0)$ is given by $\Sigma(\vartheta^0)$ defined in
\eqref{eq5}, with $\Psi_{(r_0)}^{0}=\E(v_iv_i')\succ0$ and the initial
nuisance parameters redefined accordingly. The Gaussian
quasi-log-likelihood is given by:
\[
\ell_N=-\frac N2\log|\Sigma(\vartheta)|
-\frac12\sum_{i=1}^N z_i(\vartheta,\varXi,\boldsymbol{\delta}_{(p_0)})'\Sigma(\vartheta)^{-1}z_i(\vartheta,\varXi,\boldsymbol{\delta}_{(p_0)}).
\]
Estimation proceeds jointly over $\vartheta$, $\boldsymbol\delta_{(p_0)}$,
$\beta$, $A$, and $c_1,\dots,c_{p_0}$. 

Moreover, model selection can be carried out as in Section \ref{sec4} using the corresponding likelihood function and adjusting the penalty term to account for the additional parameters introduced by the covariates. In particular, $\beta$ contains $k$ parameters, each $c_s$ contains $kT$ parameters for $s=1,\dots,p_0$, and $A$ contains $rkT$ parameters. Hence, excluding the unrestricted time effects, the number of parameters is
\[
d(p,q,r,k)=d(p,q,r)+k\bigl[1+T(p+r)\bigr],
\]
where $d(p,q,r)$ is given by \eqref{eqD}. Let $\widehat{\ell}_{N(p,q,r)}$ denote the maximized Gaussian quasi-log-likelihood for a candidate model of order $(p,q,r)$. Analogously to \eqref{eq32}, we define the information criterion
\[
IC_N(p,q,r)
=-\frac{2}{N}\widehat{\ell}_{N(p,q,r)}
+\kappa\frac{d(p,q,r,k)\log N}{N},
\]
where $\kappa>0$ is a fixed constant. The selected model order is then
\[
(\widehat p,\widehat q,\widehat r)
=\arg\min_{(p,q,r)\in\mathcal G}IC_N(p,q,r).
\]

\begin{remark}
	As discussed in Section~\ref{sec2}, in the absence of regressors,
	introducing the AR$(p_0)$ component in the outcome $y_{it}$ or the idiosyncratic
	disturbance $u_{it}$ gives observationally equivalent models after
	reparameterizing the time effects and factors. When regressors enter contemporaneously, this equivalence generally breaks, and deciding
	which representation is adequate depends on the economic context.
	Here we have discussed estimation in the case where $y_{it}$ depends
	on its lagged values and $u_{it}$ is an MA$(q_0)$. However, the
	estimation procedure can accommodate AR dynamics in the
	idiosyncratic disturbance,
	\[
		y_{it}
		=\widetilde\delta_t^0+\lambda_i'\widetilde f_t^0
		+x_{it}'\beta^0+\widetilde u_{it},\qquad
		\widetilde u_{it}=\sum_{s=1}^{p_0}\phi_s^0\widetilde u_{i,t-s}
		+\varepsilon_{it}
		+\sum_{s=1}^{q_0}\theta_s^0\varepsilon_{i,t-s}.
	\]
	This latter specification is common in the earnings dynamics
	literature, where covariance analysis is typically carried out on
	residualized earnings \citep{moffitt2011trends}. In our setting, an OLS
	regression of $y_{it}$ on contemporaneous covariates $x_{it}$ may fail to
	consistently estimate $\beta^0$ when covariates are correlated with the
	loadings or factors, and the resulting residual covariance may not have the
	adequate model-implied form. The formulation above accounts for this dependence
	by modeling the mean and covariance jointly. We develop the extension
	with ARMA disturbances in Supplementary Appendix \ref{ap:regressors_arma}.\footnote{The R package \href{https://github.com/pablomones/arma.panel.ife}{\texttt{arma.panel.ife}} allows the user to specify whether the autoregressive dynamics enter $y_{it}$ or $u_{it}$.}
\end{remark}

\section{Simulations}\label{sec6}

We study the finite-sample performance of the results derived in the paper using Monte Carlo simulations. We evaluate point estimation and inference (Section \ref{sec3}), joint estimation of the model order (Section \ref{sec4}), and estimation with covariates (Section \ref{sec5}). 

In our simulations, QMLE generally delivers coverage rates closer to the nominal level than efficient GMM, especially for small $N$. Moreover, the efficient GMM estimator is not well-defined when $N\leq T(T+1)/2$, since $\widehat\Upsilon$ has rank at most $N-1$ (implying that it is singular), whereas the QMLE remains well-defined. We therefore recommend QMLE as the default procedure for estimation, inference and model selection.

A further advantage of QMLE is that, under standard regularity conditions, a sandwich covariance estimator based on the quasi-likelihood Hessian and score covariance yields asymptotically valid inference for the pseudo-true parameter even when the model is misspecified \cite{white1982maximum}. By contrast, the conventional GMM standard errors used here generally fail to provide valid inference under misspecification for the respective pseudo-true parameter \citep{hall2003,hansen2021inference}. For model selection, we evaluate the QMLE BIC-type information criterion developed in Section~\ref{sec4}. 

\subsection{Section \ref{sec3}: Point estimation and inference}\label{sec:sim_inference}

We assess the finite-sample performance of QMLE and efficient GMM in two designs: an ARMA(1,1) panel with one factor and an ARMA(2,2) panel with two factors.

\subsubsection{ARMA(1,1) with one factor}\label{sec:sim_arma11}

The baseline DGP is
\begin{equation}\label{eq:sim_baseline}
	y_{it}=0.5y_{i,t-1}+\delta_t+\lambda_i f_t
	+\varepsilon_{it}-0.75\varepsilon_{i,t-1},
\end{equation}
where $\lambda_i\sim\mathcal N(0,1)$,
$f_t\sim\mathcal N(1,1)$ and $\delta_t\sim\mathcal N(0,1)$.
Innovations satisfy
\begin{equation}\label{eq:sim_innovations}
	\varepsilon_{it}=\sigma_t\sqrt{\frac{\nu-2}{\nu}}\,z_{it},
	\qquad z_{it}\sim t_\nu,\qquad \sigma_t^2\sim U[0.5,1.5],
\end{equation}
with $\nu=10$. Common factor, time-effect, and innovation-variance paths are redrawn in each replication. All draws of $\varepsilon_{it}$ are independent over $i$ and $t$ (conditional on $\sigma_{t}^{2}$).  We initialize the recursion at zero, simulate the data, and discard the first 100 periods to alleviate dependence on this initial condition. We use $T\in\{7,14\}$, $N\in\{125,250,500,1000,5000\}$ and
$B=1000$ replications.\footnote{Here $T=7$ corresponds to the minimum time dimension permitted by Assumption \ref{as:6} for a model of order $(1,1,1)$.} Efficient GMM uses
$W_N=\widehat\Upsilon^{-1}$. Table~\ref{tab:01_inference_arma11} reports bias,
empirical SD and coverage of nominal 95\% confidence intervals for $\phi$ and $\theta$.\footnote{Confidence intervals are constructed using the variance estimators described in Section~\ref{sec3} and the critical value 1.96. For QMLE, we estimate $H_{\mathrm{QMLE}}$ using the Gaussian information matrix because the first two moments of the model are correctly specified.}

\begin{table}[H]
	\centering
	\caption{Inference for ARMA(1,1) with one factor.}
	\label{tab:01_inference_arma11}
	\begin{singlespace}
		\footnotesize
		\setlength{\tabcolsep}{3pt}
		\renewcommand{\arraystretch}{0.95}
		\begin{tabular*}{\linewidth}{@{\extracolsep{\fill}}ccrrrrrr@{\hspace{1.8em}}rrrrrr@{}}
			\toprule
			&  & \multicolumn{6}{c}{\textbf{QMLE}} & \multicolumn{6}{c}{\textbf{Efficient GMM}} \\
			\cmidrule(lr){3-8}\cmidrule(lr){9-14}
			&  & \multicolumn{3}{c}{$\hat{\phi}_{1}$} & \multicolumn{3}{c}{$\hat{\theta}_{1}$} & \multicolumn{3}{c}{$\hat{\phi}_{1}$} & \multicolumn{3}{c}{$\hat{\theta}_{1}$} \\
			\cmidrule(lr){3-5}\cmidrule(lr){6-8}\cmidrule(lr){9-11}\cmidrule(lr){12-14}
			$T$ & $N$ & Bias & SD & CR & Bias & SD & CR & Bias & SD & CR & Bias & SD & CR \\
			\midrule
			$7$ & 125 & -0.123 & 0.338 & 85 & 0.086 & 0.425 & 89 & -0.134 & 0.369 & 79 & 0.112 & 0.455 & 85 \\
			& 250 & -0.072 & 0.215 & 90 & 0.038 & 0.288 & 90 & -0.075 & 0.227 & 88 & 0.044 & 0.300 & 89 \\
			& 500 & -0.027 & 0.138 & 92 & -0.007 & 0.195 & 94 & -0.030 & 0.151 & 91 & -0.003 & 0.210 & 92 \\
			& 1000 & -0.012 & 0.088 & 93 & -0.013 & 0.136 & 94 & -0.010 & 0.089 & 92 & -0.014 & 0.138 & 93 \\
			& 5000 & -0.002 & 0.042 & 92 & -0.005 & 0.070 & 93 & -0.002 & 0.042 & 92 & -0.005 & 0.070 & 94 \\
			\addlinespace
			$14$ & 125 & -0.002 & 0.094 & 85 & -0.023 & 0.120 & 87 & -0.041 & 0.199 & 44 & -0.001 & 0.235 & 41 \\
			& 250 & -0.001 & 0.066 & 90 & -0.010 & 0.084 & 92 & -0.002 & 0.087 & 74 & -0.013 & 0.111 & 76 \\
			& 500 & -0.001 & 0.048 & 93 & -0.006 & 0.060 & 94 & -0.000 & 0.056 & 84 & -0.007 & 0.070 & 86 \\
			& 1000 & 0.001 & 0.033 & 94 & -0.004 & 0.040 & 95 & 0.002 & 0.036 & 90 & -0.004 & 0.044 & 92 \\
			& 5000 & 0.000 & 0.015 & 94 & -0.000 & 0.019 & 94 & 0.000 & 0.016 & 93 & -0.000 & 0.019 & 93 \\
			\bottomrule
		\end{tabular*}
		\par\smallskip
		\parbox{\linewidth}{\raggedright\textit{Note.} $B=1000$. SD is the empirical standard deviation and CR is the 95\% coverage rate (percent). True values are $\phi_1=0.5$ and $\theta_1=-0.75$.}
	\end{singlespace}
\end{table}

As expected, QMLE generally outperforms efficient GMM in terms of bias and coverage when $N$ is small. In particular, efficient GMM performs poorly when $N$ is close to $T(T+1)/2$, since it requires estimating and inverting a covariance matrix of dimension $T(T+1)/2$. When $N$ is small relative to this dimension, the estimated weighting matrix can be poorly conditioned, and its inversion amplifies sampling error. As $N$ increases, the estimation of the optimal weighting matrix improves, and the performance of both estimators becomes increasingly similar.

\subsubsection{ARMA(2,2) with two factors}\label{sec:sim_arma22}

The second design has $(p_0,q_0,r_0)=(2,2,2)$. The data generating process is given by:
\begin{equation}\label{eq:sim_baseline_2}
	y_{it}=0.5 y_{i,t-1}+ 0.25 y_{i,t-2} + \delta_t+\lambda_{i}^{'} f_t 
	+\varepsilon_{it}-0.75\varepsilon_{i,t-1}+0.125 \varepsilon_{i,t-2},
\end{equation}
and draws $
f_t\sim\mathcal N(\mathbf 1_2,I_2),\
\lambda_i\sim\mathcal N\!\left(0,
\begin{pmatrix}1&0.5\\0.5&1.2\end{pmatrix}\right)$.
Innovations follow \eqref{eq:sim_innovations} with $\nu=6$, the remaining
specifications are unchanged. We use $T\in\{12,20\}$ and
$N\in\{250,500,1000,5000\}$. Table~\ref{tab:02_inference_arma22} reports the same
statistics for QMLE and efficient GMM, based on $B=1000$ replications.

\begin{table}[H]
	\centering
	\caption{Inference for ARMA(2,2) with two factors.}
	\label{tab:02_inference_arma22}
	\begin{singlespace}
		\footnotesize
		\setlength{\tabcolsep}{3pt}
		\renewcommand{\arraystretch}{0.95}
		\textit{Panel A: AR coefficients}\par\smallskip
		\begin{tabular*}{\linewidth}{@{\extracolsep{\fill}}ccrrrrrr@{\hspace{1.8em}}rrrrrr@{}}
			\toprule
			&  & \multicolumn{6}{c}{\textbf{QMLE}} & \multicolumn{6}{c}{\textbf{Efficient GMM}} \\
			\cmidrule(lr){3-8}\cmidrule(lr){9-14}
			&  & \multicolumn{3}{c}{$\hat{\phi}_{1}$} & \multicolumn{3}{c}{$\hat{\phi}_{2}$} & \multicolumn{3}{c}{$\hat{\phi}_{1}$} & \multicolumn{3}{c}{$\hat{\phi}_{2}$} \\
			\cmidrule(lr){3-5}\cmidrule(lr){6-8}\cmidrule(lr){9-11}\cmidrule(lr){12-14}
			$T$ & $N$ & Bias & SD & CR & Bias & SD & CR & Bias & SD & CR & Bias & SD & CR \\
			\midrule
			$12$ & 250 & -0.148 & 0.369 & 70 & -0.073 & 0.169 & 75 & -0.169 & 0.397 & 60 & -0.083 & 0.187 & 64 \\
			& 500 & -0.051 & 0.221 & 78 & -0.027 & 0.111 & 81 & -0.070 & 0.260 & 72 & -0.036 & 0.124 & 76 \\
			& 1000 & -0.022 & 0.141 & 84 & -0.009 & 0.071 & 87 & -0.021 & 0.147 & 82 & -0.009 & 0.075 & 84 \\
			& 5000 & -0.001 & 0.037 & 95 & -0.001 & 0.023 & 96 & 0.000 & 0.037 & 95 & -0.001 & 0.023 & 96 \\
			\addlinespace
			$20$ & 250 & -0.005 & 0.070 & 91 & -0.007 & 0.058 & 90 & -0.041 & 0.206 & 41 & -0.030 & 0.128 & 43 \\
			& 500 & 0.000 & 0.046 & 94 & -0.003 & 0.040 & 93 & -0.001 & 0.060 & 80 & -0.004 & 0.050 & 77 \\
			& 1000 & -0.001 & 0.033 & 94 & 0.000 & 0.026 & 95 & -0.001 & 0.039 & 88 & 0.000 & 0.030 & 88 \\
			& 5000 & 0.000 & 0.014 & 95 & 0.000 & 0.012 & 96 & 0.000 & 0.015 & 94 & 0.000 & 0.012 & 94 \\
			\bottomrule
		\end{tabular*}
		\medskip
		\textit{Panel B: MA coefficients}\par\smallskip
		\begin{tabular*}{\linewidth}{@{\extracolsep{\fill}}ccrrrrrr@{\hspace{1.8em}}rrrrrr@{}}
			\toprule
			&  & \multicolumn{6}{c}{\textbf{QMLE}} & \multicolumn{6}{c}{\textbf{Efficient GMM}} \\
			\cmidrule(lr){3-8}\cmidrule(lr){9-14}
			&  & \multicolumn{3}{c}{$\hat{\theta}_{1}$} & \multicolumn{3}{c}{$\hat{\theta}_{2}$} & \multicolumn{3}{c}{$\hat{\theta}_{1}$} & \multicolumn{3}{c}{$\hat{\theta}_{2}$} \\
			\cmidrule(lr){3-5}\cmidrule(lr){6-8}\cmidrule(lr){9-11}\cmidrule(lr){12-14}
			$T$ & $N$ & Bias & SD & CR & Bias & SD & CR & Bias & SD & CR & Bias & SD & CR \\
			\midrule
			$12$ & 250 & 0.126 & 0.343 & 74 & 0.029 & 0.094 & 85 & 0.147 & 0.369 & 65 & 0.032 & 0.108 & 78 \\
			& 500 & 0.040 & 0.199 & 82 & 0.011 & 0.066 & 89 & 0.058 & 0.234 & 77 & 0.012 & 0.072 & 85 \\
			& 1000 & 0.015 & 0.121 & 86 & 0.003 & 0.044 & 92 & 0.016 & 0.127 & 84 & 0.003 & 0.046 & 90 \\
			& 5000 & -0.001 & 0.029 & 95 & 0.002 & 0.018 & 95 & -0.001 & 0.029 & 94 & 0.001 & 0.018 & 95 \\
			\addlinespace
			$20$ & 250 & 0.002 & 0.061 & 92 & 0.007 & 0.052 & 91 & 0.034 & 0.190 & 44 & 0.020 & 0.099 & 46 \\
			& 500 & -0.002 & 0.040 & 94 & 0.004 & 0.036 & 93 & 0.000 & 0.053 & 79 & 0.005 & 0.045 & 78 \\
			& 1000 & 0.000 & 0.029 & 94 & 0.001 & 0.024 & 94 & 0.000 & 0.033 & 87 & 0.001 & 0.027 & 89 \\
			& 5000 & -0.001 & 0.012 & 96 & 0.001 & 0.010 & 95 & -0.001 & 0.013 & 94 & 0.001 & 0.011 & 94 \\
			\bottomrule
		\end{tabular*}
		\par\smallskip
		\parbox{\linewidth}{\raggedright\textit{Note.} $B=1000$. SD is the empirical standard deviation and CR is the 95\% coverage rate (percent). True values are $(\phi_1,\phi_2)=(0.5,0.25)$ and $(\theta_1,\theta_2)=(-0.75,0.125)$.}
	\end{singlespace}
\end{table}

As in the ARMA(1,1) model, QMLE outperforms efficient GMM, particularly for small $N$. The coverage rates of efficient GMM are especially poor when $N$ is close to $T(T+1)/2$, as illustrated by the case $T=20$ and $N=250$. As $N$ increases, the differences between the two estimators become negligible. Nevertheless, QMLE also exhibits  undercoverage when $T=12$ and $N=250$, suggesting that accurate asymptotic inference may require relatively large $N$ samples in more heavily parameterized specifications when $T$ is close to the bound in Assumption \ref{as:6}.

\subsection{Section \ref{sec4}: Model selection}\label{sec:sim_selection}

We apply the QMLE information criterion of Section~\ref{sec4}. Simulated data follow the baseline ARMA(1,1) design in \eqref{eq:sim_baseline}, with $N\in\{125,250,500,1000,5000\}$, $T\in\{10,20\}$, and $B=1000$ replications. For $T=10$,
we consider all 38 nonnegative triples satisfying Assumption \ref{as:6}. For $T=20$, we consider the 36 triples with $p,q\in\{0,1,2\}$ and
$r\in\{0,1,2,3\}$.\footnote{At $T=20$, there are 259 candidate triples $(p,q,r)$ satisfying Assumption~\ref{as:6}. To keep the computational cost manageable over 1000 replications per design, we restrict the search to the 36 candidates described above.}  Selection frequencies distinguish the true
triple $(1,1,1)$ from incorrect triples with fewer ($\mathcal G_0^{-}$), more ($\mathcal G_0^{+}$), or the same ($\mathcal G_0^{=}$) number of parameters.

 Table~\ref{tab:selection_categories_combined} reports selection frequencies at $\kappa=1$. We report results with $\kappa\in\{0.5,0.75,1,1.25,1.5\}$ and frequencies of individual selected triples in Supplementary Appendix \ref{Ap:D}.
\begin{table}[H]
\centering
\caption{QMLE model selection.}
\label{tab:selection_categories_combined}
\begin{singlespace}
\footnotesize
\setlength{\tabcolsep}{3pt}
\renewcommand{\arraystretch}{0.95}
\begin{tabular*}{\linewidth}{@{\extracolsep{\fill}}lrrrr@{\hspace{1.8em}}rrrr@{}}
\toprule
 & \multicolumn{4}{c}{\textbf{$T=10$}} & \multicolumn{4}{c}{\textbf{$T=20$}} \\
\cmidrule(lr){2-5}\cmidrule(lr){6-9}
$N$ & Correct & Lower $d$ & Higher $d$ & Equal $d$ & Correct & Lower $d$ & Higher $d$ & Equal $d$ \\
\midrule
125 & 32.9 & 63.7 & 1.3 & 2.1 & 94.5 & 1.0 & 0.7 & 3.8 \\
250 & 60.4 & 36.0 & 0.5 & 3.1 & 98.2 & 0.0 & 0.9 & 0.9 \\
500 & 86.0 & 10.4 & 0.1 & 3.5 & 99.6 & 0.0 & 0.4 & 0.0 \\
1000 & 96.8 & 0.9 & 0.2 & 2.1 & 99.9 & 0.0 & 0.1 & 0.0 \\
5000 & 100.0 & 0.0 & 0.0 & 0.0 & 100.0 & 0.0 & 0.0 & 0.0 \\
\bottomrule
\end{tabular*}
\par\smallskip
\parbox{\linewidth}{\raggedright\textit{Note.} $B=1000$ replications per design. We report percentages. The dimension columns classify incorrect selections relative to the true model.}
\end{singlespace}
\end{table}

\subsection{Section \ref{sec5}: Estimation with covariates}\label{sec:sim_covariates}

We now consider the same model as in \eqref{eq:sim_baseline} with two regressors
\begin{equation}\label{eq:regs}
	y_{it}=0.5y_{i,t-1}+\delta_t+\lambda_i f_t
	+\beta_1 x_{1it} + \beta_2 x_{2it} + \varepsilon_{it}-0.75\varepsilon_{i,t-1},
\end{equation}
with $\beta_1=\beta_2=1$ and regressors generated by
\begin{equation}\label{eq:sim_covariate_dgp}
	x_{1it}=e_{1it},\qquad x_{2it}=\lambda_i+f_t+e_{2it},\qquad
	(e_{1it},e_{2it})'\sim\mathcal N(0,I_2).
\end{equation}
The regressor shocks are independent across individuals and dates and
independent of $\varepsilon_{it}$. Thus, $x_{2it}$ is correlated with
latent heterogeneity, while both regressors are strictly exogenous
with respect to the idiosyncratic innovations. All other DGP
specifications and sample sizes follow the baseline design.
Table~\ref{tab:05_inference_regressors} reports QMLE bias, SD and 95\% coverage
for $\phi$, $\theta$, $\beta_1$ and $\beta_2$, using 1000 replications
and the true model orders.

\begin{table}[H]
	\centering
	\caption{QMLE inference for ARMA(1,1) with two regressors.}
	\label{tab:05_inference_regressors}
	\begin{singlespace}
		\footnotesize
		\setlength{\tabcolsep}{3pt}
		\renewcommand{\arraystretch}{0.95}
		\begin{tabular*}{\linewidth}{@{\extracolsep{\fill}}ccrrrrrr@{\hspace{1.8em}}rrrrrr@{}}
			\toprule
			&  & \multicolumn{6}{c}{\textbf{ARMA coefficients}} & \multicolumn{6}{c}{\textbf{Regressor coefficients}} \\
			\cmidrule(lr){3-8}\cmidrule(lr){9-14}
			&  & \multicolumn{3}{c}{$\hat{\phi}_{1}$} & \multicolumn{3}{c}{$\hat{\theta}_{1}$} & \multicolumn{3}{c}{$\hat{\beta}_{1}$} & \multicolumn{3}{c}{$\hat{\beta}_{2}$} \\
			\cmidrule(lr){3-5}\cmidrule(lr){6-8}\cmidrule(lr){9-11}\cmidrule(lr){12-14}
			$T$ & $N$ & Bias & SD & CR & Bias & SD & CR & Bias & SD & CR & Bias & SD & CR \\
			\midrule
			$7$ & 125 & -0.003 & 0.027 & 92 & -0.036 & 0.126 & 95 & 0.001 & 0.043 & 94 & 0.001 & 0.045 & 93 \\
			& 250 & 0.001 & 0.018 & 94 & -0.025 & 0.100 & 96 & -0.002 & 0.031 & 95 & 0.002 & 0.031 & 94 \\
			& 500 & -0.001 & 0.013 & 94 & -0.017 & 0.082 & 97 & -0.000 & 0.021 & 96 & 0.001 & 0.021 & 95 \\
			& 1000 & 0.000 & 0.009 & 95 & -0.008 & 0.054 & 95 & 0.001 & 0.015 & 95 & 0.000 & 0.015 & 95 \\
			& 5000 & -0.000 & 0.004 & 95 & 0.000 & 0.025 & 95 & -0.000 & 0.007 & 96 & 0.000 & 0.007 & 96 \\
			\addlinespace
			$14$ & 125 & -0.000 & 0.013 & 92 & -0.011 & 0.049 & 93 & 0.001 & 0.023 & 94 & -0.000 & 0.024 & 94 \\
			& 250 & 0.000 & 0.009 & 94 & -0.003 & 0.032 & 94 & 0.000 & 0.017 & 94 & -0.000 & 0.017 & 94 \\
			& 500 & -0.000 & 0.006 & 96 & -0.002 & 0.021 & 96 & -0.000 & 0.012 & 95 & 0.000 & 0.012 & 95 \\
			& 1000 & -0.000 & 0.004 & 96 & -0.001 & 0.015 & 95 & -0.000 & 0.008 & 96 & 0.001 & 0.008 & 95 \\
			& 5000 & 0.000 & 0.002 & 94 & 0.000 & 0.007 & 94 & -0.000 & 0.004 & 94 & -0.000 & 0.004 & 95 \\
			\bottomrule
		\end{tabular*}
		\par\smallskip
		\parbox{\linewidth}{\raggedright\textit{Note.} $B=1000$. SD is the empirical standard deviation and CR is the 95\% coverage rate (percent). True values are $\phi_1=0.5$, $\theta_1=-0.75$, and $\beta_1=\beta_2=1$.}
	\end{singlespace}
\end{table}

The ARMA coefficients are estimated more precisely than in the baseline design without covariates. This improvement may reflect both the additional exogenous variation in $y_{it}$ introduced by the regressors, which is informative about the autoregressive dynamics, and the information provided by $x_{2it}$ about the unobserved interactive effects.

	\section{Conclusion}\label{sec7}
	
	This paper studies short-$T$, large-$N$ dynamic panel models in which the outcome follows an ARMA $(p_0,q_0)$ process with interactive effects. The central object is the implied $T\times T$ covariance structure, which combines dynamic dependence through the ARMA component, cross sectional dependence through interactive effects, and time-series heteroskedasticity in the innovations. By exploiting the covariance restrictions implied by the model, we develop Gaussian QMLE and second-moment GMM estimators that operate in levels (without differencing) and avoid incidental-parameter (Nickell) bias when $T$ is fixed. We establish consistency and asymptotic normality of both QMLE and second-moment GMM as $N\to\infty$ with fixed $T$, and we provide feasible variance estimation which permits conducting hypothesis testing and constructing confidence intervals for the structural parameters. 
	
	Additionally, we show that a BIC-type information criterion consistently estimates the unknown model order $(p_0,q_0,r_0)$. We show that alternative models with smaller or equal parameter dimension than the true model cannot generically reproduce the true covariance matrix and are therefore asymptotically discarded because of their worse population fit. Models with larger parameter dimension are also asymptotically discarded: those that cannot reproduce the true covariance matrix have worse population fit, while those that can receive a larger penalty that dominates any improvement in sample fit. Consequently, the true triple $(p_0,q_0,r_0)$ is generically selected with probability tending to one as $N\to\infty$ with $T$ fixed.
	
	These results provide a unified framework for estimation and model selection in dynamic panels with cross-sectional dependence. The approach offers a practical alternative to transformation-based methods and opens the door to richer dynamic specifications in short panels with interactive effects without relying on large-$T$ asymptotics.
	\newpage
	
	\bibliographystyle{apalike}
	\bibliography{bibl_filtered.bib}
	
	\newpage
	\appendix
	
	\begin{appendix}
		
		\numberwithin{equation}{section}
		\numberwithin{lemma}{section}
		\numberwithin{theorem}{section}
		\numberwithin{table}{section}
		
		\section{Proof of Main Results}

		\subsection*{Proof of Proposition \ref{prop:1}}\label{ap:prop1}
		
		\begin{proof}
			Recall that $
			d_0=d(p_0,q_0,r_0)$ and 
			$\dot T=\frac{T(T+1)}{2}$. For every admissible triple $(p,q,r)\in\mathcal G$, define $
			m_{(p,q,r)}(\vartheta)
			=
			\vech\!\left[
			\Sigma_{(p,q,r)}(\vartheta)
			\right]$ and for notational convenience, let $
			m_0(\vartheta)
			=
			m_{(p_0,q_0,r_0)}(\vartheta)$.
			
			The covariance formula in \eqref{eq5} defines each
			$m_{(p,q,r)}(\vartheta)$ as a real-analytic map on an open neighborhood of $\Theta_{(p,q,r)}$. From Lemma \ref{lemma:a1}, we
			have that $
			\operatorname{rank}
			\left[
			\frac{\partial m_0(\vartheta)}
			{\partial\vartheta'}
			\right]
			=d_0$ for Lebesgue-almost every
			$\vartheta\in\Theta_{(p_0,q_0,r_0)}^\circ$. By definition
			$\Sigma_{(p_0,q_0,r_0)}(\vartheta)\in\mathcal M_{(p_0,q_0,r_0)}$
			for every $\vartheta\in\Theta_{(p_0,q_0,r_0)}$. We need to show that
			a covariance matrix generated by the true-order model can be generated
			by a model with strictly smaller dimension only on a subset of the true order parameter space of Lebesgue measure zero.
			
			This argument has two steps. First, we show that at every point where the
			true order covariance Jacobian has full column rank, a suitably chosen
			collection of covariance entries can be used as local coordinates for
			the true order parameters. Second, we prove that the covariance entries generated by a lower-dimensional parameter vector cannot fill a set of positive
			$d_0$-dimensional volume in those local coordinates.
			
			We now formalize the first step. The map $m_0$ sends a
			$d_0$-dimensional parameter vector into the $\dot T$ distinct entries
			of its covariance matrix. Then, its Jacobian
			$Dm_0(\vartheta)$ is a $\dot T\times d_0$ matrix. Define
			\[
			\mathcal R_0
			=
			\left\{
			\vartheta\in\Theta_{(p_0,q_0,r_0)}^\circ:
			\operatorname{rank}Dm_0(\vartheta)=d_0
			\right\}
			\]
			to be the regular set of the true-order covariance map. At each point
			in this set, the covariance moments are locally informative about every
			direction in the true-order parameter vector. By Lemma
			\ref{lemma:a1}, the set $
			\Theta_{(p_0,q_0,r_0)}^\circ\setminus\mathcal R_0$ has Lebesgue measure zero.
			
			Fix an admissible candidate triple $(p,q,r)\in\mathcal G$ satisfying
			$d(p,q,r)<d_0$ and a point
			$\bar\vartheta\in\mathcal R_0$. At this point,
			$Dm_0(\bar\vartheta)$ is a $\dot T\times d_0$ matrix with rank
			$d_0$. Then, it contains a
			nonsingular $d_0\times d_0$ row minor. More explicitly, there are row
			indices $
			1\leq j_1<\cdots<j_{d_0}\leq\dot T$ such that the submatrix formed by rows
			$j_1,\dots,j_{d_0}$ of $Dm_0(\bar\vartheta)$ is nonsingular. 
			
			Let
			$P_{\bar\vartheta}\in\mathbb R^{d_0\times\dot T}$ be the corresponding
			coordinate-selection matrix. In particular, define the square map
			\[
			g_{\bar\vartheta}(\vartheta)
			=
			P_{\bar\vartheta}m_0(\vartheta):
			\Theta_{(p_0,q_0,r_0)}^\circ
			\longrightarrow\mathbb R^{d_0}.
			\]
			Both its input and its output therefore have dimension $d_0$. Since
			$P_{\bar\vartheta}$ is a fixed linear map, its Jacobian is $
			Dg_{\bar\vartheta}(\vartheta)
			=
			P_{\bar\vartheta}Dm_0(\vartheta)$, which is a $d_0\times d_0$ matrix. At $\bar\vartheta$, this matrix is exactly
			the nonsingular row minor selected above. Equivalently,
			\[
			\det\!\left[
			\frac{\partial
				\bigl[P_{\bar\vartheta}m_0(\vartheta)\bigr]}
			{\partial\vartheta'}
			\bigg|_{\vartheta=\bar\vartheta}
			\right]
			\neq 0.
			\]
			
			The inverse function theorem can now be applied to the square
			map $g_{\bar\vartheta}$. It implies that there exist an open
			neighborhood
			$U_{\bar\vartheta}\subset
			\Theta_{(p_0,q_0,r_0)}^\circ$ of $\bar\vartheta$ and an open
			neighborhood
			$V_{\bar\vartheta}\subset\mathbb R^{d_0}$ of
			$g_{\bar\vartheta}(\bar\vartheta)
			=P_{\bar\vartheta}m_0(\bar\vartheta)$ such that the restriction $
			g_{\bar\vartheta}:U_{\bar\vartheta}
			\longrightarrow V_{\bar\vartheta}$ is one-to-one and onto and has a real-analytic inverse $
			L_{\bar\vartheta}:V_{\bar\vartheta}
			\longrightarrow U_{\bar\vartheta}
			\subset\mathbb R^{d_0}$. Consequently, $
			L_{\bar\vartheta}\!\left(
			P_{\bar\vartheta}m_0(\vartheta)
			\right)=\vartheta$ for every $\vartheta\in U_{\bar\vartheta}$, and $
			P_{\bar\vartheta}m_0(U_{\bar\vartheta})
			=V_{\bar\vartheta}$.
			
			This implies that near the regular point
			$\bar\vartheta$, the selected $d_0$ covariance entries provide local
			coordinates for the true-order parameter vector. Given those selected
			entries, $L_{\bar\vartheta}$ recovers the unique parameter vector in
			$U_{\bar\vartheta}$ that generated them.
			
			We now consider what the same selected covariance entries can generate
			under the candidate model $(p,q,r)$. Let
			$O_{(p,q,r)}\subset\mathbb R^{d(p,q,r)}$ be an open neighborhood of
			$\Theta_{(p,q,r)}$ on which $
			m_{(p,q,r)}:O_{(p,q,r)}
			\longrightarrow\mathbb R^{\dot T}$ is real analytic. We use a generic vector $a\in O_{(p,q,r)}$ to denote
			a $d(p,q,r)$-dimensional candidate parameter vector. Define
			\[
			A_{(p,q,r),\bar\vartheta}
			=
			O_{(p,q,r)}
			\cap
			\bigl(P_{\bar\vartheta}m_{(p,q,r)}\bigr)^{-1}
			(V_{\bar\vartheta})
			=
			\left\{
			a\in O_{(p,q,r)}:
			P_{\bar\vartheta}m_{(p,q,r)}(a)
			\in V_{\bar\vartheta}
			\right\}.
			\]
			The map
			$P_{\bar\vartheta}m_{(p,q,r)}$\footnote{This differs from
				$P_{\bar\vartheta}m_0$ defined before.} sends
			$O_{(p,q,r)}\subset\mathbb R^{d(p,q,r)}$ into
			$\mathbb R^{d_0}$. Since it is continuous and
			$V_{\bar\vartheta}$ is open, its inverse image of
			$V_{\bar\vartheta}$ is open. Hence,
			$A_{(p,q,r),\bar\vartheta}$ is an open subset of
			$\mathbb R^{d(p,q,r)}$. We define the composite map
			\[
			H_{(p,q,r),\bar\vartheta}
			=
			L_{\bar\vartheta}
			\circ P_{\bar\vartheta}m_{(p,q,r)}:
			A_{(p,q,r),\bar\vartheta}
			\longrightarrow
			U_{\bar\vartheta}\subset\mathbb R^{d_0}.
			\]
			For $a\in A_{(p,q,r),\bar\vartheta}$, the three operations in this
			composition are
			\[
			\underbrace{a}_{\in\mathbb R^{d(p,q,r)}}
			\ \xrightarrow{\ m_{(p,q,r)}\ }\
			\underbrace{m_{(p,q,r)}(a)}_{\in\mathbb R^{\dot T}}
			\ \xrightarrow{\ P_{\bar\vartheta}\ }\
			\underbrace{P_{\bar\vartheta}m_{(p,q,r)}(a)}_{\in\mathbb R^{d_0}}
			\ \xrightarrow{\ L_{\bar\vartheta}\ }\
			\underbrace{H_{(p,q,r),\bar\vartheta}(a)}
			_{\in U_{\bar\vartheta}\subset\mathbb R^{d_0}}.
			\]
			Thus, $H_{(p,q,r),\bar\vartheta}$ first computes the covariance vector
			implied by the candidate parameter, then retains the same covariance
			entries used as local coordinates above, and finally asks which local
			true-order parameter vector generates those selected entries. Since it
			is a composition of real-analytic maps,
			$H_{(p,q,r),\bar\vartheta}$ is real analytic.
			
			We next determine the largest possible rank of its Jacobian. By the
			chain rule, for every $a\in A_{(p,q,r),\bar\vartheta}$,
			\[
			DH_{(p,q,r),\bar\vartheta}(a)
			=
			DL_{\bar\vartheta}\!\left(
				P_{\bar\vartheta}m_{(p,q,r)}(a)
				\right)
			P_{\bar\vartheta}
			Dm_{(p,q,r)}(a).
			\]
			The resulting Jacobian is a
			$d_0\times d(p,q,r)$ matrix. A matrix with $d(p,q,r)$ columns has rank
			at most $d(p,q,r)$, and by construction $d(p,q,r)<d_0$. Hence,
			\[
			\operatorname{rank}
			DH_{(p,q,r),\bar\vartheta}(a)
			\leq d(p,q,r)<d_0
			\qquad
			\text{for every }a\in A_{(p,q,r),\bar\vartheta}.
			\]
			
			We now use the following standard consequence of Sard's theorem (see
			\cite{sard1942measure}). If a sufficiently smooth map sends an open
			subset of $\mathbb R^k$ into $\mathbb R^d$ with $k<d$, its image has
			$d$-dimensional Lebesgue measure zero. To see why this result applies
			here, recall that a point in the domain is called a critical point when
			the Jacobian does not have full row rank $d$. For a map from
			$\mathbb R^k$ to $\mathbb R^d$ with $k<d$, the Jacobian is a
			$d\times k$ matrix and hence has rank at most $k<d$ at every point.
			Every point in the domain is therefore critical, so every point in the
			image is a critical value. Sard's theorem states that the set of
			critical values has $d$-dimensional Lebesgue measure zero.
			
			In the present case, the domain of
			$H_{(p,q,r),\bar\vartheta}$ is the open set
			$A_{(p,q,r),\bar\vartheta}\subset\mathbb R^{d(p,q,r)}$, its target is
			$\mathbb R^{d_0}$, and $d(p,q,r)<d_0$. Moreover,
			$H_{(p,q,r),\bar\vartheta}$ is real analytic and therefore satisfies
			the required smoothness condition. It follows that $
			H_{(p,q,r),\bar\vartheta}
			\bigl(A_{(p,q,r),\bar\vartheta}\bigr)
			\subset\mathbb R^{d_0}$ has $d_0$-dimensional Lebesgue measure zero. Thus, varying the
			$d(p,q,r)$ candidate parameters cannot generate a set with positive
			$d_0$-dimensional volume in the local true-order parameter space. It
			remains to link this dimension result to observational equivalence.
			Define
			\[
			\mathcal E_{(p,q,r)}
			=
			\left\{
			\vartheta\in\Theta_{(p_0,q_0,r_0)}^\circ:
			\Sigma_{(p_0,q_0,r_0)}(\vartheta)
			\in\mathcal M_{(p,q,r)}
			\right\}
			\subset\mathbb R^{d_0}.
			\]
			Thus, $\mathcal E_{(p,q,r)}$ consists of the true-order parameter
			vectors whose full covariance matrix can also be generated by the
			candidate model $(p,q,r)$. Let
			$\vartheta\in\mathcal E_{(p,q,r)}\cap U_{\bar\vartheta}$. By the
			definition of $\mathcal E_{(p,q,r)}$, there exists
			$\widetilde\vartheta_{(p,q,r)}\in
			\Theta_{(p,q,r)}\subset O_{(p,q,r)}$ such that $
			m_0(\vartheta)
			=
			m_{(p,q,r)}(\widetilde\vartheta_{(p,q,r)})$.
			
			Applying the $d_0\times\dot T$ selection matrix
			$P_{\bar\vartheta}$ to both sides gives
			\[
			P_{\bar\vartheta}m_0(\vartheta)
			=
			P_{\bar\vartheta}
			m_{(p,q,r)}(\widetilde\vartheta_{(p,q,r)})
			\]
			Because $\vartheta\in U_{\bar\vartheta}$, the left-hand side belongs to
			$V_{\bar\vartheta}$. The equality implies that the right-hand side also
			belongs to $V_{\bar\vartheta}$. Together with
			$\widetilde\vartheta_{(p,q,r)}\in O_{(p,q,r)}$, this shows that
			$\widetilde\vartheta_{(p,q,r)}
			\in A_{(p,q,r),\bar\vartheta}$.
			
			We can now apply the local inverse. Using first its defining property,
			then equality of the selected covariance entries, and finally the
			definition of $H_{(p,q,r),\bar\vartheta}$, we obtain
			\[
			\begin{aligned}
				\vartheta
				&=
				L_{\bar\vartheta}\!\left(
				P_{\bar\vartheta}m_0(\vartheta)
				\right)=
				L_{\bar\vartheta}\!\left(
				P_{\bar\vartheta}
				m_{(p,q,r)}(\widetilde\vartheta_{(p,q,r)})
				\right)=
				H_{(p,q,r),\bar\vartheta}
				(\widetilde\vartheta_{(p,q,r)}).
			\end{aligned}
			\]
			Therefore, every observationally equivalent true-order parameter in
			the neighborhood $U_{\bar\vartheta}$ belongs to the image of
			$H_{(p,q,r),\bar\vartheta}$: $
			\mathcal E_{(p,q,r)}\cap U_{\bar\vartheta}
			\subseteq
			H_{(p,q,r),\bar\vartheta}
			\bigl(A_{(p,q,r),\bar\vartheta}\bigr)$. Since the set on the right has Lebesgue measure zero in $\mathbb R^{d_0}$, the set on the left also has
			Lebesgue measure zero.
			
			The preceding argument shows that
			$\mathcal E_{(p,q,r)}\cap U_{\bar\vartheta}$ has Lebesgue measure zero
			for every $\bar\vartheta\in\mathcal R_0$. The neighborhoods
			$U_{\bar\vartheta}$ cover $\mathcal R_0$ and, since subsets of
			Euclidean space are second countable, this cover admits a countable
			subcover $\{U_k\}_{k\geq1}$. Consequently,
			$\mathcal E_{(p,q,r)}\cap\mathcal R_0$ is contained in a countable
			union of null sets and is therefore null. Since
			$\Theta_{(p_0,q_0,r_0)}^\circ\setminus\mathcal R_0$ is also null,
			$\mathcal E_{(p,q,r)}$ has Lebesgue measure zero. Finally, because
			$\mathcal G$ is finite,
			\[
			\mathcal E_{<d_0}
			=
			\bigcup_{\substack{(p,q,r)\in\mathcal G\\
					d(p,q,r)<d_0}}
			\mathcal E_{(p,q,r)}
			\]
			is a finite union of null sets and is therefore null.
		\end{proof}
		
		\subsection*{Proof of Proposition \ref{prop:2}}\label{ap:prop2}

		\begin{proof}
			The proof relies on Lemma~\ref{lemma:a2}, which establishes that we can generically
			recover the model profile $\chi(p,q,r)=(p+r,q+r)$ from the
			covariance matrix $\Sigma_{(p,q,r)}(\vartheta_{(p,q,r)})$. Let $\chi^\ast$ denote the map defined in Lemma \ref{lemma:a2} and,
			for each $(p,q,r)\in\mathcal G$, let
			$N_{(p,q,r)}\subset\mathbb R^{d(p,q,r)}$ denote the associated Lebesgue-null
			exceptional set. Thus, the covariance profile
			$\chi^\ast(\Sigma_{(p,q,r)}(\vartheta))$ equals $\chi(p,q,r)$
			whenever $\vartheta\in\Theta_{(p,q,r)}\setminus N_{(p,q,r)}$ (i.e. for Lebesgue almost every $\vartheta\in\Theta_{(p,q,r)}$).
			
		The proof proceeds in two steps. First, we show that distinct feasible
		orders with the same parameter dimension have different profiles.
		We then use this result combined with Lemma \ref{lemma:a2} to show that for Lebesgue-almost every
		$\vartheta^0\in\Theta_{(p_0,q_0,r_0)}^\circ$,
		$\Sigma(\vartheta^0)\notin\mathcal M_{(p,q,r)}$
		for every $(p,q,r)\in\mathcal G^{=}_{0}$.
			
		We first show that two different feasible orders with the same parameter
		dimension $d(p,q,r)=d(p',q',r')$ have different profiles. We prove the
		contrapositive by supposing that $\chi(p,q,r)=\chi(p',q',r')$ and
		showing that $d(p,q,r)\neq d(p',q',r')$ unless
		$(p,q,r)=(p',q',r')$. If $r=r'$, then $p=p'$ and $q=q'$ so the conclusion is immediate. Then, suppose $r\neq r'$. Relabel the two triples and write (because we are supposing $\chi(p,q,r)=\chi(p',q',r')$)
			\[
			r'=r-k,\qquad p'=p+k,\qquad q'=q+k
			\]
			for an integer $k\geq1$.  Since $q-p=q'-p'$, both pairs fall in the same
			branch of $K$ (see \eqref{eq16}) and direct calculation gives
			\[
			K(p+k,q+k)-K(p,q)=kq+\frac{k(k+1)}2.
			\]
			Writing $
			f_T(r)=Tr-\frac{r(r-1)}2,
			\
			h(p,q)=2q+\frac{p(p+1)}2+K(p,q)$, we have
			\[
			h(p',q')-h(p,q)=h(p+k,q+k)-h(p,q)=k(p+q+k+3)
			\]
			and
			\[
			f_T(r')-f_T(r)=f_T(r-k)-f_T(r)=-Tk+\frac{k(2r-k-1)}2.
			\]
			Let $S=p+q+r$, it follows that
			\begin{equation}
				d(p',q',r')-d(p,q,r)
				=k\left(S+3-T+\frac{k-1}{2}\right).
				\label{eq:dimension_shift_revised}
			\end{equation}
			The triple $(p',q',r')$ has order sum
			$S'=p'+q'+r'=S+k$ and satisfies
			$\min\{p',q'\}=\min\{p,q\}+k$. Because $(p',q',r')$ is feasible, it satisfies Assumption \ref{as:6}: $
			T
			\geq
			2(S+k+1)-\bigl(\min\{p,q\}+k\bigr)
			=
			2S+k+2-\min\{p,q\}$. Then, the expression in parentheses in
			\eqref{eq:dimension_shift_revised} is bounded by
			\[
			S+3-T+\frac{k-1}{2}
			\leq
			\min\{p,q\}-S-\frac{k-1}{2}
			\leq
			-k-\frac{k-1}{2}
			<0,
			\]
			where the second inequality follows because $r'=r-k\geq0$ implies
			$r\geq k$ and hence
			$S-\min\{p,q\}=\max\{p,q\}+r\geq k$.
			Thus, if $r\neq r'$, equal profiles imply different dimensions.
			Consequently:
			\begin{equation}
				(p,q,r)\in\mathcal G_0^=
				\quad\Longrightarrow\quad
				\chi(p,q,r)\neq\chi(p_0,q_0,r_0).
				\label{eq:tied_profile_separation}
			\end{equation}
			
			It remains to transfer this covariance-class separation back to the
			true parameter space. Fix $(p,q,r)\in\mathcal G_0^=$ and write
			\[
			m_0(\vartheta)
			=\operatorname{vech}\Sigma_{(p_0,q_0,r_0)}(\vartheta),
			\qquad
			m_{(p,q,r)}(\alpha)
			=\operatorname{vech}\Sigma_{(p,q,r)}(\alpha).
			\]
			Both parameter vectors have dimension $d_0$. If
			$\vartheta\in\Theta_{(p_0,q_0,r_0)}^\circ
			\setminus N_{(p_0,q_0,r_0)}$ and
			$m_0(\vartheta)=m_{(p,q,r)}(\alpha)$ for some
			$\alpha\in\Theta_{(p,q,r)}$, the common covariance has profile
			$\chi(p_0,q_0,r_0)$. Lemma~\ref{lemma:a2} and
			\eqref{eq:tied_profile_separation} therefore imply
			$\alpha\in N_{(p,q,r)}$. Defining
			$Z_{(p,q,r)}
			=m_{(p,q,r)}(N_{(p,q,r)}\cap\Theta_{(p,q,r)})$,
			we obtain
			\begin{equation}
				\left\{
				\vartheta\in\Theta_{(p_0,q_0,r_0)}^\circ:
				m_0(\vartheta)\in m_{(p,q,r)}(\Theta_{(p,q,r)})
				\right\}
				\subseteq
				N_{(p_0,q_0,r_0)}\cup m_0^{-1}(Z_{(p,q,r)}).
				\label{eq:exceptional_inclusion_revised}
			\end{equation}
			which means that every true-order parameter whose covariance can be
			reproduced by the competing model is either exceptional itself
			($N_{(p_0,q_0,r_0)}$) or generates a covariance that is also
			generated by an exceptional parameter of the competing model
			($m_0^{-1}(Z_{(p,q,r)})$).
			
			By Lemma~\ref{lemma:a1}, the set $N_{\rm reg}$ where $Dm_0$
			fails to have column rank $d_0$ in
			$\Theta_{(p_0,q_0,r_0)}^\circ$ is Lebesgue null.
			At each
			$\bar\vartheta\in\Theta_{(p_0,q_0,r_0)}^\circ\setminus N_{\rm reg}$,
			select $d_0$ covariance coordinates with nonsingular Jacobian,
			and denote the corresponding projection by $P_{\bar\vartheta}$.
			The inverse function theorem gives a continuously differentiable
			local inverse $L_{\bar\vartheta}$ of $P_{\bar\vartheta}m_0$.
			Choose an open ball $V_{\bar\vartheta}$ centered at
			$P_{\bar\vartheta}m_0(\bar\vartheta)$ whose closure lies inside
			the inverse's domain, and let
			$U_{\bar\vartheta}=L_{\bar\vartheta}(V_{\bar\vartheta})
			\subset\Theta_{(p_0,q_0,r_0)}^\circ$.
			Since its derivative is bounded on $\overline V_{\bar\vartheta}$,
			$L_{\bar\vartheta}$ is Lipschitz on $V_{\bar\vartheta}$.
			
			The polynomial extension of $P_{\bar\vartheta}m_{(p,q,r)}$
			maps $\mathbb R^{d_0}$ into $\mathbb R^{d_0}$ and is Lipschitz
			on a compact ball containing $\Theta_{(p,q,r)}$.
			Lipschitz maps between Euclidean spaces of the same dimension
			preserve Lebesgue-null sets. Hence
			$P_{\bar\vartheta}Z_{(p,q,r)}
			=(P_{\bar\vartheta}m_{(p,q,r)})
			(N_{(p,q,r)}\cap\Theta_{(p,q,r)})$
			is Lebesgue null. If $\vartheta\in U_{\bar\vartheta}$ and
			$m_0(\vartheta)\in Z_{(p,q,r)}$, then
			$\vartheta=L_{\bar\vartheta}(P_{\bar\vartheta}m_0(\vartheta))$
			belongs to
			$L_{\bar\vartheta}
			(P_{\bar\vartheta}Z_{(p,q,r)}\cap V_{\bar\vartheta})$,
			which is also null. Thus
			$m_0^{-1}(Z_{(p,q,r)})\cap U_{\bar\vartheta}$
			is Lebesgue null.
			
			A countable subcover of these neighborhoods covers
			$\Theta_{(p_0,q_0,r_0)}^\circ\setminus N_{\rm reg}$.
			Adding $N_{\rm reg}$ proves that
			$m_0^{-1}(Z_{(p,q,r)})
			\cap\Theta_{(p_0,q_0,r_0)}^\circ$ is null.
			Equation~\eqref{eq:exceptional_inclusion_revised} and nullity
			of $N_{(p_0,q_0,r_0)}$ therefore establish the claim for the
			fixed competing order. Finally, taking the finite union over
			$(p,q,r)\in\mathcal G_0^{=}$ yields
			$\operatorname{Leb}_{d_0}(\mathcal E_{=d_0})=0$.
		\end{proof}
		
		\subsection*{Proof of Theorem \ref{theo:3}}\label{ap:theo3}

		\begin{proof}
			For the purpose of the proof, we use a centered version of $L_{N}(\vartheta_{(p,q,r)})$ obtained by subtracting
			a term that is common to all candidate models. Define
			\begin{equation}\label{eqDN}
			D_N(\vartheta_{(p,q,r)})
			=L_N(\vartheta_{(p,q,r)})-\ln\lvert S_N\rvert-T,
			\qquad
			\widehat D_{N(p,q,r)}
			=D_N(\widehat\vartheta_{(p,q,r)}).
			\end{equation}
			Since $S_N\xrightarrow{p}\Sigma(\vartheta^0)\succ0$, the event $S_N\succ0$ occurs with probability approaching one.\footnote{All results are derived conditional on $S_N\succ0$.}
			
			For a fixed candidate order $(p,q,r)$, the subtracted term
			$\ln\lvert S_N\rvert+T$ does not depend on
			$\vartheta_{(p,q,r)}$. Thus, minimizing $D_N$ gives the same
			QMLE estimator as minimizing $L_N$.
			Moreover,
			\[
			\widehat D_{N(p,q,r)}
			+\kappa\,\frac{d(p,q,r)\log N}{N}
			=
			IC_N(p,q,r)-\ln\lvert S_N\rvert-T.
			\]
			The right-hand side differs from $IC_N(p,q,r)$ by the same
			quantity for every candidate order. Therefore, we can use the centered
			criterion to prove consistency of the selection rule in
			\eqref{eq33}.
			
			The population counterpart of $D_N$ is obtained by replacing
			$S_N$ with $\Sigma(\vartheta^0)$:
			\[
			\begin{aligned}
				D(\vartheta_{(p,q,r)})=
				\ln\lvert\Sigma_{(p,q,r)}(\vartheta_{(p,q,r)})\rvert
				-\ln\lvert\Sigma(\vartheta^0)\rvert+
				\tr\!\left[
				\Sigma(\vartheta^0)
				\Sigma_{(p,q,r)}(\vartheta_{(p,q,r)})^{-1}
				\right]-T.
			\end{aligned}
			\]
			For each candidate order $(p,q,r)\in\mathcal G$, denote its
			infimum over the candidate parameter space by $
			D_{(p,q,r)}^*
			=
			\inf_{\vartheta_{(p,q,r)}\in\Theta_{(p,q,r)}}
			D(\vartheta_{(p,q,r)})$. We aim to show that the selected model order
			\[
			(\widehat p, \widehat q, \widehat r) = \arg\min_{(p,q,r)\in\mathcal G} IC_N(p,q,r)
			\]
			satisfies $
			\lim_{N\to\infty}\mathbb P\left((\widehat p, \widehat q, \widehat r) = (p_0, q_0, r_0)\right) =1$. Recall the criterion:
			\[
			IC_N(p,q,r) = \widehat L_{N(p,q,r)} + \kappa\,\frac{d(p,q,r)\log N}{N},
			\]
			So that:
			\[
			IC_N(p,q,r) - IC_N(p_0,q_0,r_0) = \left(\widehat D_{N(p,q,r)}-\widehat D_{N(p_0,q_0,r_0)} \right) + \kappa\left(d(p,q,r)-d(p_0,q_0,r_0)\right)\,\frac{\log N}{N}
			\]
			Therefore, for every $(p,q,r) \in \mathcal G$ such that $(p,q,r) \ne (p_0,q_0,r_0)$, we must show
			\[
			\lim_{N\to\infty}\mathbb P\left(IC_N(p,q,r) - IC_N(p_0,q_0,r_0)>0\right) =1.
			\]
			Let $
			\mathcal E_0
			=
			\mathcal E_{<d_0}\cup\mathcal E_{=d_0}$. By Propositions~\ref{prop:1} and~\ref{prop:2},
			$\mathcal E_0$ has $d_0$-dimensional Lebesgue measure zero in $\mathbb R^{d_0}$.\footnote{Note that because $\mathcal E_{<d_0}$ and $\mathcal E_{=d_0}$ both have Lebesgue measure zero in $\mathbb R^{d_0}$ their union also has Lebesgue measure zero.} Fix $
			\vartheta^0
			\in
			\Theta_{(p_0,q_0,r_0)}^\circ\setminus\mathcal E_0$.
			There are three different cases based on the groups $\mathcal G_0^{-}$, $\mathcal G_0^{=}$ and $\mathcal G_0^{+}$:
			
			\textbf{Case 1:}
			Consider any triple $(p,q,r)\in\mathcal G_0^{-}$. By Proposition~\ref{prop:1},
			$\Sigma\left(\vartheta^{0}\right)\notin\mathcal M_{(p,q,r)}$ except for a subset of the parameter space of Lebesgue measure zero $\mathcal E_{<d_0}$. Therefore outside that Lebesgue-null set, by Lemma~\ref{lemma:a4}, $
			\widehat D_{N(p,q,r)}\xrightarrow{p}
			D^*_{(p,q,r)}>0$. Since $\widehat D_{N(p_0,q_0,r_0)}=O_p(N^{-1})$ and the penalty difference converges to zero, it follows that
			\[
			IC_N(p,q,r)-IC_N(p_0,q_0,r_0)
			\;\xrightarrow{p}
			D^*_{(p,q,r)}
			>
			0.
			\]
			This implies $
			\lim_{N\to\infty}\mathbb P\left(IC_N(p,q,r) - IC_N(p_0,q_0,r_0)>0\right) =1$ for every $(p,q,r)\in\mathcal G_0^{-}$.
			
			\textbf{Case 2:}
			Consider any triple $(p,q,r)\in\mathcal G_0^{=}$. The proof is analogous to Case 1 using the results from Proposition \ref{prop:2} instead of Proposition \ref{prop:1}.
			
			\textbf{Case 3:}
			Consider any triple $(p,q,r)\in\mathcal G_0^{+}$. Two situations are possible.
			
			\smallskip
			\noindent
			\emph{(i) $\Sigma\left(\vartheta^{0}\right)\in\mathcal M_{(p,q,r)}$.}
			In this case, the true covariance matrix admits a representation under the
			$(p,q,r)$ specification. By Lemma~\ref{lemma:a3} both $
			\widehat D_{N(p,q,r)}=O_p(N^{-1})$, and
			$\widehat D_{N(p_0,q_0,r_0)}=O_p(N^{-1})$ so their difference
			$\widehat D_{N(p,q,r)}-\widehat D_{N(p_0,q_0,r_0)}=O_p(N^{-1})$. Then
			\[
			IC_N(p,q,r)-IC_N(p_0,q_0,r_0)
			=
			\left(\widehat D_{N(p,q,r)}-\widehat D_{N(p_0,q_0,r_0)}\right)
			+
			\kappa\bigl(d(p,q,r)-d(p_0,q_0,r_0)\bigr)\frac{\log N}{N}.
			\]
			Since $d(p,q,r)>d(p_0,q_0,r_0)$ and $\kappa>0$, the penalty difference is strictly positive and
			of order $\log N/N$, which dominates $\widehat D_{N(p,q,r)}-\widehat D_{N(p_0,q_0,r_0)}=O_p(N^{-1})$. Therefore,
			\[
			\lim_{N\to\infty}
			\mathbb P\!\left(
			IC_N(p,q,r)-IC_N(p_0,q_0,r_0)>0
			\right)
			=1.
			\]
			
			\smallskip
			\noindent
			\emph{(ii) $\Sigma\left(\vartheta^{0}\right)\notin\mathcal M_{(p,q,r)}$.}
			In this case, the $(p,q,r)$ model is misspecified. By Lemma~\ref{lemma:a4}, $
			\widehat D_{N(p,q,r)}\xrightarrow{p}D^*_{(p,q,r)}>0$. Since $\widehat D_{N(p_0,q_0,r_0)}=O_p(N^{-1})$, it follows immediately that
			\[
			\lim_{N\to\infty}
			\mathbb P\!\left(
			IC_N(p,q,r)-IC_N(p_0,q_0,r_0)>0
			\right)
			=1.
			\]
			
			\smallskip
			\noindent
			Since $\mathcal G\setminus\{(p_0,q_0,r_0)\}=\mathcal G_0^{-}\cup\mathcal G_0^{=}\cup\mathcal G_0^{+}$, cases 1--3 exhaust all alternative models. Thus, we conclude that for every
			$(p,q,r)\in\mathcal G$ with $(p,q,r)\neq(p_0,q_0,r_0)$,
			\[
			\lim_{N\to\infty}
			\mathbb P\!\left(
			IC_N(p,q,r)-IC_N(p_0,q_0,r_0)>0
			\right)
			=1.
			\]
			except on a subset of $\Theta_{(p_0,q_0,r_0)}^{\circ}$ of Lebesgue measure zero. Because $T$ is fixed, the candidate set $\mathcal G$ is finite. Therefore,
			\[
			\mathbb P\!\left((\widehat p,\widehat q,\widehat r)\neq(p_0,q_0,r_0)\right)
			\leq
			\sum_{\substack{(p,q,r)\in\mathcal G\\(p,q,r)\neq(p_0,q_0,r_0)}}
			\mathbb P\!\left(IC_N(p,q,r)\leq IC_N(p_0,q_0,r_0)\right)
			\to 0.
			\]
			Hence, the information criterion selects the true model order with probability
			approaching one for Lebesgue-almost all parameter configurations:
			\[
			\lim_{N\to\infty}
			\mathbb P\bigl((\widehat p,\widehat q,\widehat r)=(p_0,q_0,r_0)\bigr)=1.
			\]
		\end{proof}
		
		\section{Additional Results}\label{Ap:B}
		
			This section collects some intermediate results that are instrumental in deriving the proofs of the main results. The proofs of these results are available in the Supplementary Appendix.
		
		\begin{lemma}\label{lemma:a1}
			Fix the model order $(p_0,q_0,r_0)$ and let
			$\Theta^\circ_{(p_0,q_0,r_0)}\subset\mathbb R^{d_0}$ denote the
			interior of the parameter space. Under Assumptions
			\ref{as:1}--\ref{as:7},
			\[
			\operatorname{rank}
			\left[
			\frac{\partial\vech\Sigma(\vartheta)}
			{\partial\vartheta'}
			\right]
			=d_0
			\]
			for Lebesgue-almost every
			$\vartheta\in\Theta^\circ_{(p_0,q_0,r_0)}$.
		\end{lemma}
	Define $\chi(p,q,r)=(p+r,q+r)$ and let
	$\mathcal{S}=\{S\in\mathbb R^{T\times T}:S=S',\,S\succ0\}$
	denote the set of symmetric positive definite $T\times T$ matrices.
		\begin{lemma}\label{lemma:a2}
			
			Under Assumptions~\ref{as:1}--\ref{as:8}, there exists a map
			$\chi^\ast:\mathcal{S}
			\to\mathbb N_0^2$
			such that, for every $(p,q,r)\in\mathcal G$, there exists a
			Lebesgue-null set
			$N_{(p,q,r)}\subset\mathbb R^{d(p,q,r)}$ satisfying
			$\chi^\ast(\Sigma_{(p,q,r)}(\vartheta))=\chi(p,q,r)$
			for all $\vartheta\in\Theta_{(p,q,r)}\setminus N_{(p,q,r)}$.
		\end{lemma}
		
	\begin{lemma}\label{lemma:a3}
		Let $(p,q,r)\in\mathcal G$ satisfy
		$\Sigma(\vartheta^0)\in\mathcal M_{(p,q,r)}$.
		Under Assumptions \ref{as:1}--\ref{as:8}, the minimized centered QMLE criterion
		satisfies $\widehat D_{N(p,q,r)}=O_p(N^{-1})$.
	\end{lemma}
	
	\begin{lemma}\label{lemma:a4}
		Let $(p,q,r)\in\mathcal G$ satisfy
		$\Sigma(\vartheta^0)\notin\mathcal M_{(p,q,r)}$.
		Under Assumptions \ref{as:1}--\ref{as:8}, the minimized centered QMLE criterion
		satisfies
		$\widehat D_{N(p,q,r)}\xrightarrow{p}D^*_{(p,q,r)}>0$.
	\end{lemma}
	
\newpage
	\end{appendix}
	
	\clearpage
	\onehalfspacing
	%%%%%%%%%%%%%%%%%%%%%%%%%%%%%%%%%%%%%%%%%%%%%%
	%% Supplementary Appendix
	%%%%%%%%%%%%%%%%%%%%%%%%%%%%%%%%%%%%%%%%%%%%%%
	\begin{center}
		\begin{LARGE}
			\textbf{Supplementary Appendix:  Technical Details}
		\end{LARGE}
	\end{center}
	\addcontentsline{toc}{section}{Supplementary Appendix}
	
	\section{Proof of main results}
	
	\subsection*{Proof of Theorem \ref{theo:1}}\label{ap:theo1}
	
	\begin{proof}
		
		To show that Theorem \ref{theo:1} holds generically we first established
		that the covariance Jacobian has full column rank for Lebesgue-almost
		every point in the interior of the parameter space in Lemma \ref{lemma:a1}.\footnote{Assumption \ref{as:5} restricts the true parameter $\vartheta^0$ to $\Theta^\circ_{(p_0,q_0,r_0)}$.} The null set on which the full-rank condition may fail might not coincide with the set on which identification fails. However, because both sets have Lebesgue measure zero within $\Theta^\circ_{(p_0,q_0,r_0)}$, their union also has Lebesgue measure zero. 
		
		Define $z_i=y_i-\boldsymbol\delta^{\dag0}$. Under Assumptions
		\ref{as:1}--\ref{as:5}, the vectors $\{z_i\}_{i=1}^N$
		are independent and identically distributed across $i$, with
		\[
		\E(z_i)=0,
		\qquad
		\E(z_i z_i')=\Sigma\left(\vartheta^{0}\right),
		\qquad
		\E\|z_i\|^{4+\epsilon}<\infty.
		\]
		First, we show consistency. The concentrated criterion and its population counterpart are respectively given by
		\[
		q_N(\vartheta)
		\equiv
		\frac{1}{N}\ell_N^{\mathrm{conc}}(\vartheta)
		=
		-\frac12\ln\lvert\Sigma(\vartheta)\rvert
		-\frac12\tr\left[S_N\Sigma(\vartheta)^{-1}\right],
		\quad
		q(\vartheta)
		=
		-\frac12\ln\lvert\Sigma(\vartheta)\rvert
		-\frac12\tr\left[
		\Sigma\left(\vartheta^{0}\right)\Sigma(\vartheta)^{-1}
		\right].
		\]
		The law of large numbers implies that
		$S_N\xrightarrow{p}\Sigma\left(\vartheta^{0}\right)$ as $N\to\infty$. Moreover, compactness of
		$\Theta_{(p_0,q_0,r_0)}$ and the uniform positive-definiteness condition
		in Assumption \ref{as:5} imply that $
		\sup_{\vartheta\in\Theta_{(p_0,q_0,r_0)}}
		\left\|\Sigma(\vartheta)^{-1}\right\|<\infty$. Consequently,
		\begin{equation*}
			\sup_{\vartheta\in\Theta_{(p_0,q_0,r_0)}}
			\left|q_N(\vartheta)-q(\vartheta)\right|
			\leq
			\frac12
			\|S_N-\Sigma\left(\vartheta^{0}\right)\|_F
			\sup_{\vartheta\in\Theta_{(p_0,q_0,r_0)}}
			\left\|\Sigma(\vartheta)^{-1}\right\|_F
			=o_p(1).
		\end{equation*}
		Since by Assumption \ref{as:7} $\vartheta^0$ is generically identified, it is the unique maximizer
		of $q(\vartheta)$ except on a subset of the parameter space of Lebesgue
		measure zero. Therefore, outside that zero-measure set, the argmax theorem
		gives $
		\widehat\vartheta_{\mathrm{QMLE}}
		\xrightarrow{p}
		\vartheta^0$.
		
		We next establish asymptotic normality. Define
		\[
		\widetilde S_N
		=
		\frac1N\sum_{i=1}^N z_i z_i',
		\qquad
		\bar z
		=
		\frac1N\sum_{i=1}^N z_i
		=
		\bar y-\boldsymbol\delta^{\dag0}.
		\]
		The sample covariance matrix satisfies the exact identity $
		S_N
		=
		\widetilde S_N-\bar z\bar z'$. Because $\bar z=O_p(N^{-1/2})$, $
		\|S_N-\widetilde S_N\|
		=
		O_p(N^{-1})$,
		and hence replacing the true mean $\boldsymbol\delta^{\dag0}$ by $\bar y$
		has no first-order effect on the concentrated score:
		\[
		\sqrt N\,
		\frac{\partial q_N(\vartheta^0)}{\partial\vartheta}
		=
		\frac{1}{\sqrt N}
		\sum_{i=1}^N
		s_i^0
		+o_p(1),
		\]
		where $
		s_i^0
		=
		\left.
		\frac{\partial
			\ell_i(\vartheta,\boldsymbol\delta^{\dag0})}
		{\partial\vartheta}
		\right|_{\vartheta=\vartheta^0}$. Correct specification of the covariance matrix, which follows from
		\eqref{eq1} and Assumptions \ref{as:1}--\ref{as:5}, implies
		$\E(s_i^0)=0$, while the moment conditions imply
		$\E\|s_i^0\|^2<\infty$. Therefore, the multivariate central limit theorem
		gives
		\[
		\frac{1}{\sqrt N}\sum_{i=1}^N s_i^0
		\xrightarrow{d}
		\mathcal N(0,J_{\mathrm{QMLE}}).
		\]
		
		Let
		\[
		\overline H_N
		=
		-\int_0^1
		\left.
		\frac{\partial^2q_N(\vartheta)}
		{\partial\vartheta\,\partial\vartheta'}
		\right|_{
			\vartheta=
			\vartheta^0+s(\widehat\vartheta_{\mathrm{QMLE}}-\vartheta^0)
		}
		\,ds.
		\]
		Consistency, smoothness of the covariance map, and the uniform
		eigenvalue bounds imply $
		\overline H_N
		\xrightarrow{p}
		H_{\mathrm{QMLE}}$. At the true parameter, writing $
		\Sigma_a^0
		=
		\left.
		\frac{\partial\Sigma(\vartheta)}
		{\partial\vartheta_a}
		\right|_{\vartheta=\vartheta^0}$, the expected negative Hessian satisfies $
		[H_{\mathrm{QMLE}}]_{ab}
		=
		\frac12
		\tr\left[
		(\Sigma\left(\vartheta^{0}\right))^{-1}
		\Sigma_a^0
		(\Sigma\left(\vartheta^{0}\right))^{-1}
		\Sigma_b^0
		\right]$.
		
		Thus, $H_{\mathrm{QMLE}}$ is the Fisher information matrix of the
		auxiliary Gaussian covariance model. By Lemma
		\ref{lemma:a1}, this matrix is nonsingular at the maintained
		regular parameter values. Since $\vartheta^0$ is an interior point, the
		first-order condition holds with probability approaching one. A
		mean-value expansion gives
		\[
		0
		=
		\sqrt N\,
		\frac{\partial q_N(\vartheta^0)}{\partial\vartheta}
		-
		\overline H_N
		\sqrt N
		\left(
		\widehat\vartheta_{\mathrm{QMLE}}-\vartheta^0
		\right).
		\]
		It follows that
		\[
		\sqrt N
		\left(
		\widehat\vartheta_{\mathrm{QMLE}}-\vartheta^0
		\right)
		\xrightarrow{d}
		\mathcal N
		\left(
		0,
		H_{\mathrm{QMLE}}^{-1}
		J_{\mathrm{QMLE}}
		H_{\mathrm{QMLE}}^{-1}
		\right).
		\]
		Finally, the law of large numbers, consistency of
		$\widehat\vartheta_{\mathrm{QMLE}}$, and
		$\bar y\xrightarrow{p}\boldsymbol\delta^{\dag0}$ imply
		\[
		\widehat H_{\mathrm{QMLE}}
		\xrightarrow{p}
		H_{\mathrm{QMLE}},
		\qquad
		\widehat J_{\mathrm{QMLE}}
		\xrightarrow{p}
		J_{\mathrm{QMLE}}.
		\]
		Therefore, $
		\widehat V_{\mathrm{QMLE}}
		\xrightarrow{p}
		V_{\mathrm{QMLE}}$.
	\end{proof}
	
	\subsection*{Proof of Theorem \ref{theo:2}}\label{ap:theo2}
	
	\begin{proof}
		Let $
		z_i
		=
		y_i-\boldsymbol\delta^{\dag0}$, and
		$	\bar z
		=
		\frac1N\sum_{i=1}^N z_i$. Because $
		S_N
		=
		\frac1N\sum_{i=1}^N z_i z_i'
		-
		\bar z\bar z'$,
		linearity of the $\vech$ operator gives $
		m_N
		=
		\frac1N\sum_{i=1}^N m_i^0
		-
		\vech(\bar z\bar z')$. Consequently, recalling that $c_N=(N-1)/N$, for every
		$\vartheta\in\Theta_{(p_0,q_0,r_0)}$,
		\[
		\bar g_N(\vartheta)
		=
		c_N^{-1}\frac1N\sum_{i=1}^N g_i^0(\vartheta)
		+
		(c_N^{-1}-1)m(\vartheta)
		-
		c_N^{-1}\vech(\bar z\bar z').
		\]
		Since $\bar z=O_p(N^{-1/2})$, we have that
		$\vech(\bar z\bar z')=O_p(N^{-1})$. Moreover,
		$c_N^{-1}=1+O(N^{-1})$. First we establish consistency. Observe that $
		\E[g_i^0(\vartheta)]
		=
		m(\vartheta^0)-m(\vartheta)$. The law of large numbers, compactness of the parameter space, and continuity of $m(\vartheta)$ imply
		\[
		\sup_{\vartheta\in\Theta_{(p_0,q_0,r_0)}}
		\left\|
		\bar g_N(\vartheta)
		-
		\bigl[m(\vartheta^0)-m(\vartheta)\bigr]
		\right\|
		=
		o_p(1).
		\]
		Since $W_N\xrightarrow{p}W\succ0$, compactness of the parameter
		space and continuity of $m(\vartheta)$ imply
		\[
		\sup_{\vartheta\in\Theta_{(p_0,q_0,r_0)}}
		\left|
		Q_N(\vartheta)-Q(\vartheta)
		\right|
		=
		o_p(1),
		\]
		where $
		Q(\vartheta)
		=
		\bigl[m(\vartheta^0)-m(\vartheta)\bigr]'
		W
		\bigl[m(\vartheta^0)-m(\vartheta)\bigr]$. Outside the Lebesgue-zero set on which identification fails,
		$\vartheta^0$ is the unique minimizer of $Q(\vartheta)$. Hence, the
		argmin theorem gives $
		\widehat\vartheta_{\mathrm{GMM}}
		\xrightarrow{p}
		\vartheta^0$.
		We next establish asymptotic normality. At the true parameter,
		\begin{equation*}
			\sqrt N\,\bar g_N(\vartheta^0)
			=
			c_N^{-1}\frac1{\sqrt N}\sum_{i=1}^N
			g_i^0(\vartheta^0)
			+
			\sqrt N(c_N^{-1}-1)m(\vartheta^0)-
			c_N^{-1}\sqrt N\,\vech(\bar z\bar z')=
			\frac1{\sqrt N}\sum_{i=1}^N
			g_i^0(\vartheta^0)
			+
			o_p(1).
		\end{equation*}
		The moment conditions imply
		$\E\|g_i^0(\vartheta^0)\|^2<\infty$. Therefore,
		\[
		\sqrt N\,\bar g_N(\vartheta^0)
		\xrightarrow{d}
		\mathcal N(0,\Upsilon).
		\]
		Define $
		\overline G_N
		=
		\int_0^1
		G\!\left(
		\vartheta^0
		+s(\widehat\vartheta_{\mathrm{GMM}}-\vartheta^0)
		\right)
		\,ds$. Since $\vartheta^0$ is an interior point, the first-order condition
		holds with probability approaching one. Using
		\[
		\bar g_N(\widehat\vartheta_{\mathrm{GMM}})
		=
		\bar g_N(\vartheta^0)
		-
		\overline G_N
		(\widehat\vartheta_{\mathrm{GMM}}-\vartheta^0),
		\]
		the first-order condition gives
		\[
		0
		=
		G(\widehat\vartheta_{\mathrm{GMM}})'W_N
		\left[
		\bar g_N(\vartheta^0)
		-
		\overline G_N
		(\widehat\vartheta_{\mathrm{GMM}}-\vartheta^0)
		\right].
		\]
		Consistency and continuity of $G(\vartheta)$ imply $
		G(\widehat\vartheta_{\mathrm{GMM}})
		\xrightarrow{p}G^0$, and
		$\overline G_N\xrightarrow{p}G^0$. Outside the exceptional set identified in Lemma
		\ref{lemma:a1}, $G^0$ has full column rank. Hence,
		$G^{0\prime}WG^0$ is nonsingular, and
		\[
		\sqrt N
		\left(
		\widehat\vartheta_{\mathrm{GMM}}-\vartheta^0
		\right)
		=
		\left(G^{0\prime}WG^0\right)^{-1}
		G^{0\prime}W
		\sqrt N\,\bar g_N(\vartheta^0)
		+
		o_p(1).
		\]
		It follows that
		\[
		\sqrt N
		\left(
		\widehat\vartheta_{\mathrm{GMM}}-\vartheta^0
		\right)
		\xrightarrow{d}
		\mathcal N(0,V_{\mathrm{GMM}}),
		\]
		where $V_{\mathrm{GMM}}$ is given in \eqref{eq26}.
	\end{proof}
	
	\section{Proof of additional results}\label{Ap:C}
	
	\subsection*{Proof of Lemma \ref{lemma:a1}}\label{Ap:lemma1}
	
	\begin{proof}
		Write the free normalized parameter vector as
		$\vartheta=(\vartheta_1,\dots,\vartheta_{d_0})'$ and define
		\[
		G(\vartheta)
		=
		\frac{\partial\vech\Sigma(\vartheta)}
		{\partial\vartheta'}.
		\]
		For an arbitrary direction
		$c=(c_1,\dots,c_{d_0})'\in\mathbb R^{d_0}$, define
		\[
		D\Sigma(\vartheta)[c]
		=
		\left.
		\frac{d}{dt}\Sigma(\vartheta+tc)
		\right|_{t=0}
		=
		\sum_{a=1}^{d_0}
		c_a
		\frac{\partial\Sigma(\vartheta)}
		{\partial\vartheta_a}.
		\]
		Then $
		G(\vartheta)c
		=
		\vech\!\left(D\Sigma(\vartheta)[c]\right)$. Because $D\Sigma(\vartheta)[c]$ is symmetric, $G(\vartheta)c=0$ if and only if
		$D\Sigma(\vartheta)[c]=0$. Consider the auxiliary zero-mean Gaussian family with covariance
		$\Sigma(\vartheta)$, and let $\mathcal I(\vartheta)$ denote its
		$d_0\times d_0$ Fisher information matrix. Its $(a,b)$ entry is
		\[
		\mathcal I_{ab}(\vartheta)
		=
		\frac12
		\tr\left[
		\Sigma(\vartheta)^{-1}
		\frac{\partial\Sigma(\vartheta)}
		{\partial\vartheta_a}
		\Sigma(\vartheta)^{-1}
		\frac{\partial\Sigma(\vartheta)}
		{\partial\vartheta_b}
		\right].
		\]
		For every $c\in\mathbb R^{d_0}$,
		\[
		c'\mathcal I(\vartheta)c
		=
		\frac12
		\left\|
		\Sigma(\vartheta)^{-1/2}
		D\Sigma(\vartheta)[c]
		\Sigma(\vartheta)^{-1/2}
		\right\|_F^2.
		\]
		Therefore,
		\[
		c'\mathcal I(\vartheta)c=0
		\quad\Longleftrightarrow\quad
		D\Sigma(\vartheta)[c]=0
		\quad\Longleftrightarrow\quad
		G(\vartheta)c=0.
		\]
		It follows that $
		\mathcal I(\vartheta)$ is nonsingular
		if and only if
		$\operatorname{rank}G(\vartheta)=d_0$.
		
		By \eqref{eq5}, $\Sigma(\vartheta)$ is real analytic and positive
		definite on $\Theta^\circ_{(p_0,q_0,r_0)}$. Consequently,
		$\Sigma(\vartheta)^{-1}$ and every entry of
		$\mathcal I(\vartheta)$ are real analytic. By  \cite{fisher1966identification}, we know that the set of irregular points (in the sense of \cite{rothenberg1971identification}, i.e. points at which
		the rank of $\mathcal I(\vartheta)$ is not locally constant) has Lebesgue measure zero.
		
		Now let $\vartheta\in\Theta^\circ_{(p_0,q_0,r_0)}$ lie outside both
		this Lebesgue-null irregular set and the Lebesgue-null set on which global
		identification fails. Then $\vartheta$ is a regular point of
		$\mathcal I$ and is globally, and hence locally, identified. The
		auxiliary Gaussian family has common support in $\mathbb{R}^{T}$ and, because $\Sigma(\vartheta)$ is
		real analytic and positive definite, is a regular parametric family on a neighborhood
		of $\vartheta$. Moreover, identification in this family is equivalent
		to identification of $\Sigma(\vartheta)$. Therefore, by Theorem 1 of
		\citet{rothenberg1971identification},
		$\mathcal I(\vartheta)$ is nonsingular. Hence $
		\operatorname{rank}G(\vartheta)=d_0$.
		
		Since the union of the irregular set and the set on which global
		identification fails has Lebesgue measure zero, the conclusion
		follows.
	\end{proof}
	
	\subsection*{Proof of Lemma \ref{lemma:a2}}\label{Ap:lemma2}
	
	\begin{proof}
	We construct $\chi^\ast$ from ranks of past--future blocks of a
	covariance matrix and its inverse. For each feasible order, we
	establish upper bounds and generic lower bounds that imply recovery
	of $(p+r,q+r)$ outside a Lebesgue-null set of parameters.
	Let $S\in \mathcal{S}$.	For
		$\ell\in\{0,\dots,T-2\}$ and
		$k\in\{1,\dots,T-\ell-1\}$, define the submatrix
		\[
		S_{k,\ell}^{\mathrm{pf}}
		=
		S_{\{k+\ell+1,\dots,T\},\{1,\dots,k\}}.
		\]
		The superscript
		$\mathrm{pf}$ stands for \emph{past--future}, because the block $S_{k,\ell}^{\mathrm{pf}}$ records the second moments between the past dates $\{1,\dots,k\}$ and the future dates $\{k+\ell+1,\dots,T\}$, separated by the $\ell$ omitted dates
		$\{k+1,\dots,k+\ell\}$. Let $
		c_\ell
		=
		\left\lfloor\frac{T-\ell}{2}\right\rfloor$ be the largest rank permitted by the dimensions of these submatrices as $k$ varies, and let
		\[
		\rho_\ell(S)
		=
		\max_{1\leq k\leq T-\ell-1}
		\operatorname{rank}S_{k,\ell}^{\mathrm{pf}}
		\]
		be their maximum rank over all admissible values of $k$. Whenever the
		relevant minimization sets are nonempty, define the covariance and
		precision rank indices of $S$, respectively, by
		\begin{equation}
			a(S)
			=
			\min_{\{\ell:\rho_\ell(S)<c_\ell\}}\rho_\ell(S),
			\qquad
			b(S)
			=
			a(S^{-1}).
			\label{eq:profile_def_revised}
		\end{equation}
		Define $\chi^\ast(S)=(a(S),b(S))$ whenever both indices are defined,
		and $\chi^\ast(S)=(0,0)$ otherwise. This defines a single map
		$\chi^\ast:\mathcal{S}\to\mathbb N_0^2$ independently of the model order.
		
	For a covariance $S$ generated by a feasible order $(p,q,r)$,
	we first establish the upper bounds
	$\rho_q(S)\le p+r$ and $\rho_p(S^{-1})\le q+r$.
	Feasibility gives $p+r<c_q$ and $q+r<c_p$, so we have that
	$a(S)\le p+r$ and $b(S)\le q+r$.
	We then establish, outside a Lebesgue-null set of parameters,
	the lower bounds $\rho_\ell(S)\ge\min\{c_\ell,p+r\}$ and
	$\rho_\ell(S^{-1})\ge\min\{c_\ell,q+r\}$ for every gap $\ell$.
	For the covariance index, if $c_\ell\le p+r$, the lower bound
	forces $\rho_\ell(S)=c_\ell$, which excludes this gap from the
	minimization (see definition of $a(S)$). Then, every included gap must satisfy
	$c_\ell>p+r$ and $\rho_\ell(S)\ge p+r$.
	Together with the upper bound at the included gap $q$, this gives
	$p+r\le a(S)\le\rho_q(S)\le p+r$, and hence $a(S)=p+r$.
	The same argument for $S^{-1}$, using gap $p$, gives $b(S)=q+r$.
	To establish the generic lower bounds, we construct parameter
	configurations at which selected minors are nonzero, proving
	that their numerators are nonzero polynomials.
	The finite union of their zero sets supplies the Lebesgue-null exceptional set outside which
	$\chi^\ast(S)=(p+r,q+r)=\chi(p,q,r)$.
		
	The block $S_{k,\ell}^{\mathrm{pf}}$ is separated by the $\ell$ dates
		$k+1,\dots,k+\ell$, and $\rho_\ell(S)\leq c_\ell$.  Fix
		$(p,q,r)\in\mathcal G$ and abbreviate $
		\Omega=\Sigma_\xi+F_{(r)}\Psi_{(r)} F_{(r)}',\
		\Gamma=\Gamma_p(\boldsymbol{\phi}),\ B=\Gamma^{-1},\
		S=\Gamma\Omega\Gamma',$
		and let $R=\Gamma\Sigma_\xi\Gamma'$ be the covariance of the
		idiosyncratic level vector $z=\Gamma\xi$.
		
		\emph{Covariance upper bound.}
		For a cut $k$, set $P=\{1,\dots,k\}$ and
		$v_t=\operatorname{Cov}(z_t,z_P)$. Since $Bz=\xi$, the $t$th row of this
		identity, for $t>p$, gives
		$\xi_t=z_t-\sum_{h=1}^p\phi_hz_{t-h}$. Because $\xi_t=u_t$ for $t>p$, it
		follows that $z_t=\sum_{h=1}^p\phi_hz_{t-h}+u_t$. Moreover, if $t>k+q$,
		every innovation entering
		$u_t=\sum_{j=0}^q\theta_j\varepsilon_{t-j}$, with $\theta_0=1$, satisfies
		$t-j>k$. Since each component $z_s$ of $z_P$, $s\leq k$, depends only on
		initial errors and innovations dated no later than $s$, the orthogonality
		restrictions in \eqref{eq5} imply that
		$\operatorname{Cov}(\varepsilon_{t-j},z_P)=0$ for $j=0,\dots,q$. Hence,
		\[
		\operatorname{Cov}(u_t,z_P)
		=
		\sum_{j=0}^q\theta_j
		\operatorname{Cov}(\varepsilon_{t-j},z_P)
		=0,\qquad t>k+q.
		\]
		Taking covariances of the autoregressive recursion with $z_P$ therefore
		gives, whenever $t>\max\{p,k+q\}$,
		\[
		\begin{aligned}
			v_t=\operatorname{Cov}(z_t,z_P)=\sum_{h=1}^p\phi_h\operatorname{Cov}(z_{t-h},z_P)
			+\operatorname{Cov}(u_t,z_P)=\sum_{h=1}^p\phi_hv_{t-h}.
		\end{aligned}
		\]
		For the block separated by $q$ dates, its future rows start at
		$t=k+q+1$. If $p=0$, the preceding argument gives $v_t=0$ for every
		future row, and hence $\operatorname{rank}R_{k,q}^{\mathrm{pf}}=0$.
		Suppose henceforth that $p\geq1$. If $k<p$, the rank of
		$R_{k,q}^{\mathrm{pf}}$ is at most its number of columns, namely $k<p$. If $k\geq p$, define $\mathcal V=\operatorname{span}\{v_{k+q-p+1},\dots,v_{k+q}\}$. The first
		future row satisfies $v_{k+q+1}=\sum_{j=1}^p\phi_jv_{k+q+1-j}$, and every vector on the right-hand side belongs to $\mathcal V$, which means that $v_{k+q+1}\in\mathcal V$. Now suppose that
		$v_{k+q+1},\dots,v_{t-1}$ have been shown to belong to $\mathcal V$.
		Each vector $v_{t-j}$ appearing in $v_t=\sum_{j=1}^p\phi_jv_{t-j}$ is either one of the original vectors
		$v_{k+q-p+1},\dots,v_{k+q}$ or one of the previously generated future rows $v_{k+q+1},\dots,v_{t-1}$. In either case it belongs to
		$\mathcal V$, and hence so does $v_t$. By induction, all the future rows $v_{k+q+1},\dots,v_T$ lie in $\mathcal V$, whose dimension is at most $p$.  Hence, in either case, $
		\operatorname{rank}R_{k,q}^{\mathrm{pf}}\leq p$. Writing $H=\Gamma F_r$, the common component is $H\Psi H'$ and has rank at most $r$. It follows that
		\begin{equation}
			\rho_q(S)\leq p+r.
			\label{eq:cov_upper_revised}
		\end{equation}
		
		\emph{Precision upper bound.}
		We first bound the rank of the cross-block of $\Omega$ connecting the
		future observations to the observations preceding them. This intermediate
		bound will subsequently be transferred to the relevant block of
		$S^{-1}=B'\Omega^{-1}B$. Fix a cut $k$ and leave the next $p$ dates,
		$\{k+1,\dots,k+p\}$, as a gap between the past and the future. Let
		$P=\{1,\dots,k\}$ denote the past index set, put $j=k+p$, and define
		\[
		L=P\cup\{k+1,\dots,k+p\}=\{1,\dots,j\},
		\qquad
		U=\{j+1,\dots,T\}.
		\]
		Thus, $L$ contains the past observations together with the $p$ omitted
		dates, whereas $U$ contains the future observations. Recall
		that $\xi_s=\eta_s$ for $s\leq p$, whereas $\xi_s=u_s$ for $s>p$.
		Since $k\geq1$, we have $j=k+p\geq p+1$, and hence every component of $\xi_U$ is an
		MA disturbance.
		
		Now fix $t\in U$ and $s\in L$ such that $s\leq j-q$. Since
		$t\geq j+1$ it follows that $\operatorname{Cov}(\xi_t,\xi_s)=0$. Consequently, only
		the columns of $(\Sigma_\xi)_{U,L}$ indexed by $s>j-q$ may be nonzero.
		There are $\min\{q,j\}\leq q$ such columns, so
		$\operatorname{rank}(\Sigma_\xi)_{U,L}\leq q$. Moreover,
		$(F_r\Psi F_r')_{U,L}=(F_r)_{U,\cdot}\Psi(F_r)_{L,\cdot}'$ has rank at
		most $r$. Therefore,
		$\operatorname{rank}\Omega_{U,L}\leq q+r$. 
		
		Moreover, since $\Gamma$ is
		nonsingular and $S=\Gamma\Omega\Gamma'$ is symmetric PD, we have
		$\Omega=BSB'\succ0$. To transfer this bound to
		the corresponding block of $\Omega^{-1}$, observe that the block-inverse
		formula expresses $(\Omega^{-1})_{U,L}$ as $\Omega_{U,L}$ premultiplied
		and postmultiplied by nonsingular matrices. Indeed, partitioning $\Omega$
		according to $(L,U)$ gives
		\[
		\Omega
		=
		\begin{pmatrix}
			\Omega_{L,L} & \Omega_{L,U}\\
			\Omega_{U,L} & \Omega_{U,U}
		\end{pmatrix}.
		\]
		Since $\Omega\succ0$, its principal block $\Omega_{L,L}$ is positive
		definite, and so is its Schur complement $
		\Omega_{U,U}
		-
		\Omega_{U,L}\Omega_{L,L}^{-1}\Omega_{L,U}$. Both matrices are therefore nonsingular. The block-inverse formula gives
		\[
		(\Omega^{-1})_{U,L}
		=
		-
		\left(
		\Omega_{U,U}
		-
		\Omega_{U,L}\Omega_{L,L}^{-1}\Omega_{L,U}
		\right)^{-1}
		\Omega_{U,L}\Omega_{L,L}^{-1}.
		\]
		Thus, $(\Omega^{-1})_{U,L}$ is obtained from $\Omega_{U,L}$ by
		premultiplication and postmultiplication by nonsingular matrices, neither
		of which changes rank. Consequently,
		\begin{equation}
			\operatorname{rank}(\Omega^{-1})_{U,L}
			=
			\operatorname{rank}\Omega_{U,L}
			\leq q+r.
			\label{eq:Omega_inverse_cross_rank}
		\end{equation}
		
		It remains to transfer this bound to the relevant block of
		$S^{-1}=B'\Omega^{-1}B$. By definition, column $s$ of $B$ can have
		nonzero entries only in rows $s,\dots,s+p$. Hence, if $s\leq k$,
		all such rows satisfy $t\leq k+p=j$ and therefore belong to $L$.
		If $s\geq k+p+1=j+1$, all nonzero entries satisfy $t\geq s\geq j+1$
		and therefore belong to $U$. Thus, a gap of $p$ dates ensures that
		the columns of $B$ associated with the past are supported in $L$,
		whereas those columns associated with the future are supported in $U$. Consequently, the $U\times P$ block of $S^{-1}$ satisfies
		\[
		(S^{-1})_{U,P}
		=
		B_{U,U}'(\Omega^{-1})_{U,L}B_{L,P}.
		\]
		The rank of this product cannot exceed the rank of
		$(\Omega^{-1})_{U,L}$. Therefore, by
		\eqref{eq:Omega_inverse_cross_rank}, $
		\operatorname{rank}(S^{-1})_{U,P}\leq q+r$. Since $(S^{-1})_{U,P}=(S^{-1})_{k,p}^{\mathrm{pf}}$ and the bound holds
		for every admissible cut $k$, we conclude that
		\begin{equation}
			\rho_p(S^{-1})\leq q+r.
			\label{eq:precision_upper_revised}
		\end{equation}
		
		\emph{Generic covariance lower bound.}
		Fix $\ell\in\{0,\dots,T-2\}$ and take the balanced cut
		$k=c_\ell=\lfloor(T-\ell)/2\rfloor$. The corresponding past--future
		block has $k=c_\ell$ columns and $
		T-k-\ell
		=
		\left\lceil\frac{T-\ell}{2}\right\rceil
		\geq c_\ell$ rows. Hence both block dimensions are at least $c_\ell$. Put
		$m=\min\{c_\ell,p+r\}$. If $m=0$, the desired lower bound follows. Then, suppose from now on that $m\geq1$. 
		
		We will construct an admissible parameter configuration $\vartheta_{(p,q,r)}$ at which the $m\times m$ submatrix
		formed by the past dates $s=1,\dots,m$ and the first $m$ future dates
		$t=k+\ell+1,\dots,k+\ell+m$ is nonsingular. This will show that the
		determinant of this minor is a nonzero polynomial in the free coordinates
		of the $(p,q,r)$ model.
		
		Choose distinct numbers and positive weights satisfying
		\[
		0<\mu_1<\dots<\mu_{p+r}<1,
		\qquad
		w_j>0,\quad j=1,\dots,p+r.
		\]
		For $p>0$, choose the autoregressive coefficients so that
		\[
		\Phi(L)
		=
		1-\sum_{h=1}^p\phi_hL^h
		=
		\prod_{j=1}^p(1-\mu_jL).
		\]
		The roots of $\Phi(L)$ are $\mu_1^{-1},\dots,\mu_p^{-1}$ and therefore
		lie outside the unit circle. Moreover,
		$\phi_p=(-1)^{p+1}\prod_{j=1}^p\mu_j\neq0$, so the autoregressive
		polynomial is stable and has exact order $p$. Equivalently, every
		$\mu_j$, $j=1,\dots,p$, satisfies the companion characteristic
		equation $
		\mu_j^p-\sum_{h=1}^p\phi_h\mu_j^{p-h}=0$.
		
		For the limiting construction, set the variances of all relevant
		innovations equal to zero, so that $u_t=0$ for every $t>p$. Introduce
		the auxiliary mean-zero vector $x=(x_1,\dots,x_p)'$, with
		$\operatorname{Cov}(x)=\operatorname{diag}(w_1,\dots,w_p)$, and define
		\[
		z_t=\sum_{j=1}^p x_j\mu_j^{t-1},
		\qquad t=1,\dots,T.
		\]
		where $z$ holds the same interpretation as before. By construction, each $\mu_j$ is a root of the companion characteristic
		polynomial $a^p-\sum_{h=1}^p\phi_ha^{p-h}$. Hence, for every $t>p$,
		\[
		z_t-\sum_{h=1}^p\phi_hz_{t-h}
		=
		\sum_{j=1}^p x_j\mu_j^{t-p-1}
		\left(
		\mu_j^p-\sum_{h=1}^p\phi_h\mu_j^{p-h}
		\right)
		=0.
		\]
		Thus, $z$ obeys the selected autoregressive recursion with $u_t=0$.
		Moreover, because the first $p$ rows of $B$ equal the corresponding
		rows of $I_T$, the initial disturbances can be chosen as
		\[
		\eta=(z_1,\dots,z_p)'=V_px,
		\qquad
		V_p=\left[\mu_j^{t-1}\right]_{t,j=1}^p.
		\]
		Equivalently, $\xi = Bz=(\eta',0_{T-p}')'$ at this limiting configuration. The matrix $V_p$ is a square Vandermonde matrix and is nonsingular
		because $\mu_1,\dots,\mu_p$ are distinct. Therefore,
		\[
		\operatorname{Cov}(\eta)
		=
		V_p\operatorname{diag}(w_1,\dots,w_p)V_p'
		\succ0.
		\]
		Hence the first $p$ values define an admissible positive-definite
		initial-error covariance. When $p=0$, the initial-error block is empty
		and we set the idiosyncratic level component equal to zero at the zero-innovation limit. We may also choose a stable moving-average polynomial of exact order
		$q$ without affecting this limiting covariance. If $q>0$, choose
		distinct numbers $\nu_1,\dots,\nu_q\in(0,1)$ in a way that
		$\nu_h\neq\mu_j$ for every $h=1,\dots,q$ and $j=1,\dots,p$, and set
		\[
		\Theta(L)
		=
		1+\sum_{h=1}^q\theta_hL^h
		=
		\prod_{h=1}^q(1-\nu_hL).
		\]
		The associated roots $\nu_1^{-1},\dots,\nu_q^{-1}$ lie outside the unit circle,
		its terminal coefficient
		$\theta_q=(-1)^q\prod_{h=1}^q\nu_h$ is nonzero, and it has no root in common with $\Phi(L)$. When $q=0$, take $\Theta(L)=1$. For $r>0$, define the $T\times r$ matrix
		\[
		\widetilde H_{t,j}
		=
		\mu_{p+j}^{t-1},
		\qquad
		t=1,\dots,T,\quad j=1,\dots,r,
		\]
		and additionally let
		\[
		D_{wf}
		=
		\operatorname{diag}(w_{p+1},\dots,w_{p+r}).
		\]
		The leading $r\times r$ block of $B\widetilde H$ satisfies $
		(B\widetilde H)_{1:r,\cdot}
		=
		B_{1:r,1:r}\widetilde H_{1:r,\cdot}$. The first matrix on the right-hand side is unit lower triangular, whereas
		the second is a Vandermonde matrix constructed from the numbers
		$\mu_{p+1},\dots,\mu_{p+r}$. Both matrices are nonsingular. Consequently, $
		A=(B\widetilde H)_{1:r,\cdot}$ is nonsingular. Define
		\[
		F_r=B\widetilde H A^{-1},
		\qquad
		\Psi=A	D_{wf}A'.
		\]
		Then $
		(F_r)_{1:r,\cdot}
		=
		AA^{-1}
		=
		I_r$, so the required factor normalization is satisfied. Moreover,
		$\Psi\succ0$ because $A$ is nonsingular and $D_{wf}\succ0$. Since
		$\Gamma B=I_T$,
		\[\Gamma F_r\Psi F_r'\Gamma'
			=
			\widetilde H A^{-1}
			(A	D_{wf}A')
			(A^{-1})'\widetilde H'=
			\widetilde H	D_{wf}\widetilde H'.
		\]
		Thus the normalized parameters $(F_r,\Psi)$ produce exactly the wanted level factor covariance.\footnote{When $r=0$, these matrices are empty and the
		factor component is absent.} At the zero-innovation limit, the idiosyncratic level covariance is $
		\operatorname{Cov}(z_t,z_s)
		=
		\sum_{j=1}^p w_j\mu_j^{t+s-2}$, while the factor covariance has $(t,s)$ element $
		(\widetilde H 	D_{wf}\widetilde H')_{ts}
		=
		\sum_{j=p+1}^{p+r}w_j\mu_j^{t+s-2}$.
		
		The resulting limiting covariance therefore satisfies $
		S_{ts}^*
		=
		\sum_{j=1}^{p+r}w_j\mu_j^{t+s-2}$. Consider a $m\times m$ submatrix defined by $
		M^*
		=
		\left[
		S^*_{k+\ell+a,b}
		\right]_{a,b=1}^m$. Its columns correspond to the past dates $1,\dots,m$ and its rows
		correspond to the first $m$ future dates
		$k+\ell+1,\dots,k+\ell+m$. Define
		\[
		(V_F)_{a,j}
		=
		\mu_j^{k+\ell+a-1},
		\qquad
		(V_P)_{b,j}
		=
		\mu_j^{b-1},
		\qquad
		D_{w}=\operatorname{diag}(w_1,\dots,w_{p+r}).
		\]
		Then we have that $
		M^*=V_F	D_{w}V_P'$. The Cauchy--Binet formula yields
		\[
		\det M^*
		=
		\sum_{\substack{
				J=\{j_1<\cdots<j_m\}\\
				J\subseteq\{1,\dots,p+r\}
		}}
		\left(
		\prod_{a=1}^m
		w_{j_a}\mu_{j_a}^{k+\ell}
		\right)
		\left[
		\prod_{1\leq a<b\leq m}
		(\mu_{j_b}-\mu_{j_a})
		\right]^2.
		\]
		Note that every term in this sum is strictly positive since $w_{j}$ and $\mu_{j}$ are positive satisfying $\mu_{j}\neq \mu_{k}$ for $j\neq k$. Hence $
		\det M^*>0$. This implies that the arbitrarily selected minor has rank $m$ at the zero-innovation limit. We are left to show that this limiting construction can be replaced by
		a fully admissible parameter configuration that keeps the minor nonzero. For every innovation date entering the candidate model,
		pick a constant $a_t>0$ and, for $\delta>0$, set $
		\sigma_t^2(\delta)=\delta a_t$.
		
		Retain the initial-error covariance constructed above, set all
		covariances between the initial errors and the innovations equal to
		zero, and impose the innovations to be mutually orthogonal. For every $\delta>0$, the joint covariance matrix of the primitive
		disturbances $(\eta',\varepsilon')'$ is positive definite. Moreover, the linear map transforming $(\eta',\varepsilon')'$ into $
		\xi=(\eta_1,\dots,\eta_p,u_{p+1},\dots,u_T)'$
		has full row rank.\footnote{Its first $p$ rows reproduce the initial
		errors, and, for each $t>p$, the disturbance $u_t$ contains the
		contemporaneous innovation $\varepsilon_t$ with a coefficient
		$\theta_0=1$. It follows that $
		\Sigma_\xi(\delta)\succ0$.} Consequently,
		\[
		\Omega(\delta)
		=
		\Sigma_\xi(\delta)+F_r\Psi F_r'
		\succ0,
		\qquad
		S(\delta)
		=
		\Gamma\Omega(\delta)\Gamma'
		\succ0.
		\]
		Then, the resulting configuration has strictly positive innovation variances, feasible PD covariances, AR and MA
		polynomials with roots outside the unit circle and exact orders $(p,q)$, and an $r$ factor representation
		satisfying the normalization in \ref{as:4}. As $\delta\downarrow0$, all innovation covariance contributions vanish,
		which implies that $
		S(\delta)\longrightarrow S^*$. Let $M(\delta)$ be the same $m\times m$ minor of $S(\delta)$ used
		above. Because determinants are continuous and $\det M^*>0$, there exists a
		$\bar\delta>0$ such that
		\[
		\det M(\delta)>0
		\qquad
		\forall 0<\delta<\bar\delta.
		\]
		This means that there exists a fully admissible parameter configuration of exact
		order $(p,q,r)$ at which the selected covariance minor is nonzero. Finally, the determinant of the selected minor is a polynomial in the
		free coordinates of the $(p,q,r)$ model. As the selected determinant is nonzero at the admissible
		configuration constructed, it is a non-zero polynomial. Its
		zero set is therefore Lebesgue null in
		$\mathbb R^{d(p,q,r)}$ \citep{caron2005zero}. Outside this zero set, the selected
		$m\times m$ minor is nonsingular, so $
		\operatorname{rank}S_{k,\ell}^{\mathrm{pf}}
		\geq m$.
		
		Since $\rho_\ell(S)$ is the maximum over all cuts and
		$m=\min\{c_\ell,p+r\}$, we conclude that, outside the zero set of a nonzero polynomial,
		\begin{equation}
			\rho_\ell(S)
			\geq
			\min\{c_\ell,p+r\}.
			\label{eq:cov_lower_revised}
		\end{equation}
		
		\emph{Generic precision lower bound.} Fix $\ell$ and use the balanced cut $k=c_\ell$. Let $
		P=\{1,\dots,k\}$, and $F=\{k+\ell+1,\dots,T\}$
		denote the corresponding past and future index sets. Since
		$k=c_\ell=\lfloor(T-\ell)/2\rfloor$, we have
		$|P|=c_\ell$ and $|F|\geq c_\ell$. Our objective is to construct one
		admissible parameter configuration for which the $F\times P$ block of
		$S^{-1}$ has rank $
		m_1=\min\{c_\ell,q+r\}$.
		
		We first construct an idiosyncratic covariance whose inverse contributes
		$d=\min\{c_\ell,q\}$ independent directions, and then use the factor
		component to supply the remaining $m_1-d$ directions. Let $J$ be the $T\times T$ lower-shift matrix, so that
		$J_{t,s}=1$ when $t=s+1$ and $J_{t,s}=0$ otherwise. Thus, for any
		$T$-vector $e$, $(J^de)_t=e_{t-d}$ when $t>d$ and
		$(J^de)_t=0$ when $t\leq d$. Initially set $B=I_T$, and hence
		$\Gamma=I_T$. When $d>0$, choose
		\[
		L=I_T+aJ^d,
		\qquad
		\Sigma_\xi=LL',
		\qquad
		0<|a|<1.
		\]
		Because $L$ is unit lower triangular, it is nonsingular and therefore
		$\Sigma_\xi\succ0$.
		
		This covariance is compatible with the restrictions of the
		$(p,q)$ model at a boundary specialization. To see this, take
		mutually orthogonal, mean-zero innovations
		$\varepsilon_1,\dots,\varepsilon_T$ with unit variances and set $
		\theta_d=a$, and
		$ \theta_h=0 \ \text{for }h\neq d$. Assign zero variance to any nonpositive date innovation entering the construction. For
		$s=1,\dots,p$, choose the initial disturbances as
		$\eta_s=\varepsilon_s+a\varepsilon_{s-d}$, with the convention that
		$\varepsilon_{s-d}=0$ when its variance has been set equal to zero. For
		$t>p$, the selected MA coefficients give
		$u_t=\varepsilon_t+a\varepsilon_{t-d}$. Consequently, every component
		of $
		\xi=(\eta_1,\dots,\eta_p,u_{p+1},\dots,u_T)'$ has the form $\xi_t=\varepsilon_t+a\varepsilon_{t-d}$, which implies that
		$\xi=L\varepsilon$ and $\operatorname{Cov}(\xi)=LL'$. The zero presample variances and, when $d<q$, the zero terminal coefficient
		$\theta_q$ will be addressed using a small perturbation below.
		
		When $d=0$, necessarily $q=0$, because $c_\ell\geq1$. In this case,
		take $L=I_T$ and $\Sigma_\xi=I_T$. Then
		$Q=\Sigma_\xi^{-1}=I_T$, so $Q_{F,P}=0$ and the required
		idiosyncratic rank is $d=0$. Suppose henceforth that $d>0$. Let
		\[
		Q=\Sigma_\xi^{-1}=L^{-\prime}L^{-1}.
		\]
		Since $J$ is nilpotent, the geometric expansion of $L^{-1}$ simplifies to $
		L^{-1}
		=
		\sum_{\substack{h\geq0\\dh<T}}
		(-a)^hJ^{dh}$. It follows that
		\[
		(L^{-1})_{t,s}
		=
		\begin{cases}
			(-a)^h,
			& t-s=dh\ \text{for some integer }h\geq0,\\
			0,
			& \text{otherwise}.
		\end{cases}
		\]
		In particular, $(L^{-1})_{t,s}$ can be nonzero only when $t$ and $s$
		belong to the same residue class modulo $d$. Because
		\[
		Q_{t,s}
		=\Sigma_{\xi,(t,s)}^{-1}=
		\sum_{v=1}^T
		(L^{-1})_{v,t}(L^{-1})_{v,s},
		\]
		we also have $Q_{t,s}=0$ whenever $t$ and $s$ belong to different
		residue classes modulo $d$.\footnote{$t$ and $s$ belong to the same residue class modulo $d$ if $t-s$ is divisible by $d$}
		
		Now suppose that $t>s$ and that $t$ and $s$ belong to the same residue
		class. Write $n=(t-s)/d$. A term in the preceding sum can then be
		nonzero only when $v=t+hd$ for some $h\geq0$. For such an index $
		(L^{-1})_{v,t}=(-a)^h$, and $(L^{-1})_{v,s}=(-a)^{h+n}$. Therefore,
		\begin{equation}
			Q_{t,s}
			=
			(-a)^n
			\sum_{h=0}^{\lfloor(T-t)/d\rfloor}a^{2h}
			\neq0.
			\label{eq:chain_precision_entry}
		\end{equation}
		The final inequality follows because $a\neq0$ and the sum of powers of
		$a^2$ is strictly positive.
		
		We now use this structure to obtain a lower bound for
		$\operatorname{rank}Q_{F,P}$. Both $P$ and $F$ contain at least
		$c_\ell\geq d$ consecutive dates, and every collection of $d$
		consecutive integers contains one representative of each residue class
		modulo $d$. For each residue class, select one date from $P$ and one
		date from $F$ belonging to that same class. Order the selected past and
		future dates by their residue classes. The resulting $d\times d$ submatrix of $Q_{F,P}$ is diagonal. Note that its off-diagonal entries are zero
		because they are connecting different residue classes, while every diagonal
		entry is nonzero by \eqref{eq:chain_precision_entry}. Hence this submatrix is nonsingular, which implies that $
		\operatorname{rank}Q_{F,P}\geq d$.
		
		For the reverse inequality (i.e. showing that $\operatorname{rank}Q_{F,P}\leq d$), observe that because $L=I_T+aJ^d$
		\[
		\Sigma_\xi
		=
		I_T+aJ^d+a(J^d)'+a^2J^d(J^d)'.
		\]
		The last term is diagonal, while $J^d$ and $(J^d)'$ have nonzero
		entries only on the $d$th lower and upper diagonals. Thus
		$\Sigma_\xi$ is $d$-banded:
		$(\Sigma_\xi)_{t,s}=0$ whenever $|t-s|>d$. Let $R=\{k+1,\dots,T\}$. Across the chronological partition $(P,R)$,
		only the last $d$ columns of $(\Sigma_\xi)_{R,P}$ can be nonzero, and
		therefore $
		\operatorname{rank}(\Sigma_\xi)_{R,P}\leq d$.
		
		Because $\Sigma_\xi\succ0$, its principal block
		$(\Sigma_\xi)_{P,P}$ and the corresponding Schur complement are
		nonsingular. The block-inverse formula consequently gives
		\[
		Q_{R,P}
		=
		-
		\left[
		(\Sigma_\xi)_{R,R}
		-
		(\Sigma_\xi)_{R,P}
		(\Sigma_\xi)_{P,P}^{-1}
		(\Sigma_\xi)_{P,R}
		\right]^{-1}
		(\Sigma_\xi)_{R,P}
		(\Sigma_\xi)_{P,P}^{-1}.
		\]
		The matrices premultiplying and postmultiplying
		$(\Sigma_\xi)_{R,P}$ are nonsingular, so
		\[
		\operatorname{rank}Q_{R,P}
		=
		\operatorname{rank}(\Sigma_\xi)_{R,P}
		\leq d.
		\]
		Since $F\subseteq R$, the block $Q_{F,P}$ is obtained by deleting rows
		from $Q_{R,P}$, which cannot increase rank. Hence
		$\operatorname{rank}Q_{F,P}\leq d$. Combining the two inequalities,
		\begin{equation}
			\operatorname{rank}Q_{k,\ell}^{\mathrm{pf}}
			=
			\operatorname{rank}Q_{F,P}
			=
			d.
			\label{eq:idiosyncratic_precision_witness}
		\end{equation}
		We next use the factor component to raise this rank from $d$ to
		$m_1=\min\{c_\ell,q+r\}$. Put $
		s_1=m_1-d=\min\{r,c_\ell-d\}$. Because $Q_{F,P}$ has rank $d$, using the rank normal form we know that there exist nonsingular row and column
		transformation matrices $R_0$ and $C_0$ such that
		\[
		R_0Q_{F,P}C_0
		=
		\begin{pmatrix}
			I_d&0\\
			0&0
		\end{pmatrix},
		\]
		with the natural rectangular interpretation. In these transformed coordinates, let $e_j^{(n)}$ denote the $j$th
		standard basis vector of $\mathbb R^n$. Define
		$\widetilde X\in\mathbb R^{|F|\times r}$ and
		$\widetilde Y\in\mathbb R^{c_\ell\times r}$ by
		\[
		\widetilde X_{\cdot,h}=e_{d+h}^{(|F|)},
		\qquad
		\widetilde Y_{\cdot,h}=e_{d+h}^{(c_\ell)},
		\qquad h=1,\dots,s_1,
		\]
		and set their remaining columns equal to zero. Thus,
		$\widetilde X\widetilde Y'$ places $s_1$ ones in the previously unused
		diagonal positions $d+1,\dots,d+s_1$. Consequently,
		\[
		\begin{pmatrix}
			I_d&0\\
			0&0
		\end{pmatrix}
		-
		\widetilde X\widetilde Y'
		=
		\begin{pmatrix}
			I_d&0&0\\
			0&-I_{s_1}&0\\
			0&0&0
		\end{pmatrix},
		\]
		with the natural rectangular interpretation, and hence its rank is
		$d+s_1=m_1$.
		Defining
		\[
		X=R_0^{-1}\widetilde X,
		\qquad
		Y=C_0^{-\prime}\widetilde Y
		\]
		therefore gives $
		\operatorname{rank}(Q_{F,P}-XY')=m_1$. Given that $F$ and $P$ are disjoint, the matrices $X$ and $Y$ can be assigned independently to the future and past row blocks of a single
		$T\times r$ matrix $U$. Write $U_F=X$ and $U_P=Y$, and initially set the remaining rows arbitrarily. Then
		\[
		(UU')_{F,P}=U_FU_P'=XY',
		\]
		so the construction above proves that a correction of the form $-UU'$ can increase the rank of the $F\times P$ block from $ d$ to $m_1$. If $r=0$, then $m_1=d$, and
		\eqref{eq:idiosyncratic_precision_witness} already gives the desired
		rank. Suppose now that $r>0$. We
		must also ensure that the factor component can accommodate the normalization imposed by \ref{as:4}. For the construction below,
		this requires $
		(\Sigma_\xi U)_{1:r,\cdot}$ to be nonsingular.
		
		The rank completion discussed above provides a matrix $U^0$ for which
		$Q_{F,P}-U_F^0U_P^{0\prime}$ has rank $m_1$. Fix a
		$m_1\times m_1$ minor that is nonzero at this choice, and let
		$\mathcal I$ and $\mathcal K$ be its row and column index sets.
		For a scalar $\tau$ and an arbitrary $T\times r$ matrix $U$, define
		\[
		\Delta(\tau,U)
		=
		\det\left(
		\left[
		Q_{F,P}-\tau^2U_FU_P'
		\right]_{\mathcal I,\mathcal K}
		\right).
		\]
		This is a polynomial in $\tau$ and in the entries of $U$. Because we have that
		$\Delta(1,U^0)\neq0$, it is not the zero polynomial. Writing
		\[
		\Delta(\tau,U)=\sum_{h=0}^H\tau^h\Delta_h(U),
		\]
		at least one coefficient $\Delta_h(U)$ is a nonzero polynomial in the entries of $U$. The normalization determinant $
		g(U)
		=
		\det\left((\Sigma_\xi U)_{1:r,\cdot}\right)$ is also a nonzero polynomial. Indeed, let $
		E_r
		=
		\begin{pmatrix}
			I_r\\
			0_{(T-r)\times r}
		\end{pmatrix}$ 
		and take $U=\Sigma_\xi^{-1}E_r$. Then
		$\Sigma_\xi U=E_r$, so $g(U)=1$. Now, choose a coefficient $\Delta_h(U)$ which is not identically zero. Since we know that the product of two
		nonzero polynomials is nonzero,
		$\Delta_h(U)g(U)$ cannot vanish for every
		$U\in\mathbb R^{T\times r}$. Therefore, there exists a matrix
		$\bar U$ such that $
		\Delta_h(\bar U)\neq0, \ \
		g(\bar U)\neq0$. The first condition implies that
		$\tau\mapsto\Delta(\tau,\bar U)$ is a nonzero univariate polynomial. Thus, it will be nonzero for every sufficiently small $\tau\neq0$. It can be written as
		$\Delta(\tau,\bar U)=\tau^\nu h(\tau)$ for some $\nu\geq0$ and some
		polynomial $h$ satisfying $h(0)\neq0$. Continuity then gives
		$h(\tau)\neq0$ for all sufficiently small $\tau$. Set $U=\tau\bar U$, with $\tau>0$ small enough. Then the
		selected minor of $Q_{F,P}-U_FU_P'$ equals $\Delta(\tau,\bar U)$ and is
		nonzero. Moreover,
		\[
		\det\left((\Sigma_\xi U)_{1:r,\cdot}\right)
		=
		\tau^r g(\bar U)
		\neq0.
		\]
		Because we can set $\tau$ to be smaller if necessary, we may also ensure that $
		I_r-U'\Sigma_\xi U\succ0$. Indeed, $U'\Sigma_\xi U=\tau^2\bar U'\Sigma_\xi\bar U$, whose largest eigenvalue converges to zero as $\tau\downarrow0$. Now define
		\[
		H=\Sigma_\xi U,
		\qquad
		\Psi_0=(I_r-U'\Sigma_\xi U)^{-1}.
		\]
		Then $\Psi_0\succ0$. Woodbury's identity gives
		\[
		(\Sigma_\xi+H\Psi_0H')^{-1}
		=
		Q-
		QH
		\left(
		\Psi_0^{-1}+H'QH
		\right)^{-1}
		H'Q.
		\]
		Because $Q=\Sigma_\xi^{-1}$ and $H=\Sigma_\xi U$,
		\[
		QH=U,
		\qquad
		H'Q=U',
		\qquad
		H'QH=U'\Sigma_\xi U.
		\]
		Furthermore, $
		\Psi_0^{-1}+H'QH
		=
		I_r-U'\Sigma_\xi U+U'\Sigma_\xi U
		=
		I_r$. It follows that
		\begin{equation}
			(\Sigma_\xi+H\Psi_0H')^{-1}
			=
			Q-UU'.
			\label{eq:precision_factor_completion}
		\end{equation}
		The $F\times P$ block on the right-hand side is
		$Q_{F,P}-U_FU_P'$, whose selected $m_1\times m_1$ minor is nonzero.
		Therefore,
		\[
		\operatorname{rank}
		\left[
		(\Sigma_\xi+H\Psi_0H')^{-1}
		\right]_{F,P}
		\geq m_1.
		\]
		The reverse inequality also holds because
		\[
		\operatorname{rank}(Q_{F,P}-U_FU_P')
		\leq
		\operatorname{rank}Q_{F,P}+\operatorname{rank}(U_FU_P')
		\leq d+r,
		\]
		while its block dimensions bound its rank by $c_\ell$. Hence its rank
		is exactly $m_1$. It remains to impose the factor normalization. Let $
		A=H_{1:r,\cdot}$. The construction above ensures that $A$ is nonsingular. Define $
		F_r=HA^{-1}$, and $\Psi=A\Psi_0A'$. Then $(F_r)_{1:r,\cdot}=I_r$, $\Psi\succ0$, and
		\[
		F_r\Psi F_r'
		=
		HA^{-1}(A\Psi_0A')A^{-\prime}H'
		=
		H\Psi_0H'.
		\]
		Thus, the normalization leaves the common-component covariance, and
		therefore the precision matrix in
		\eqref{eq:precision_factor_completion}, unchanged. Recall that
		$B=I_T$ and $\Gamma=I_T$ at this specialization.
		
		The preceding construction may have AR or MA order below $p$ or $q$,
		respectively, and may assign zero variance to some presample innovations.
		We now perturb it so that the AR and MA polynomials have exact orders
		$p$ and $q$ and all required innovation variances are strictly positive,
		while preserving the nonzero precision minor. If $p>0$, choose distinct, nonzero numbers
		$\alpha_1,\dots,\alpha_p$ with sufficiently small modulus and set
		\[
		\Phi_\epsilon(\zeta)
		=
		\prod_{j=1}^p(1-\alpha_j\zeta).
		\]
		The resulting AR coefficients converge to zero as the $\alpha_j$'s
		converge to zero, but the AR coefficient associated with the last lag is nonzero. Therefore the
		matrix $B$ associated with this parameterization can be made arbitrarily close to $I_T$ while still having exact order $p$.
		
		If $d=q$, the MA polynomial $1+a\zeta^q$ has exact order $q$ and has roots outside the unit circle. If $d<q$, we can replace it by
		\[
		\Theta_\epsilon(\zeta)
		=
		1+a\zeta^d+b_\epsilon\zeta^q,
		\]
		where $b_\epsilon\neq0$ is arbitrarily small and
		$|a|+|b_\epsilon|<1$. Then
		$\Theta_\epsilon(\zeta)\neq0$ for $|\zeta|\leq1$, so that the perturbed MA
		polynomial is stable and has exact order $q$. Choose the distinct nonzero numbers $\alpha_1,\dots,\alpha_p$
		sufficiently close to zero so that
		$\Theta_\epsilon(1/\alpha_j)\neq0$ for every $j$.
		Given that only finitely many values are excluded, this is doable. The resulting AR and MA polynomials are coprime (Assumption \ref{as:1}). 
		
		Finally, replace each presample innovation variance previously set to zero for an arbitrarily small positive value. If necessary, also add independent mean-zero noise of arbitrarily small variance to each initial disturbance. These
		changes will preserve the required covariance-zero restrictions and can be
		done so that the resulting covariance parameters converge to the constructed specialization (analogous argument as before).
		
		The model covariance and the inverse vary continuously under these
		perturbations. Positive definiteness of $\Sigma_\xi$, $\Psi$, $S$,
		and nonvanishing of the selected precision minor, are open conditions. Therefore, all the perturbations can be chosen sufficiently small so that the selected $m_1\times m_1$ minor remains different from zero. 
		
		To complete the genericity argument, let $\mathcal D(\vartheta)$ be
		the selected $m_1\times m_1$ minor of
		$(S^{-1})_{F,P}$. Given that
		\[
		S^{-1}
		=
		\frac{\operatorname{adj}(S)}{\det S},
		\]
		there is a polynomial $P_\ell(\vartheta)$ such that
		\[
		\mathcal D(\vartheta)
		=
		\frac{P_\ell(\vartheta)}
		{[\det S(\vartheta)]^{m_1}}.
		\]
		At the admissible point constructed above,
		$\det S>0$ and $\mathcal D(\vartheta)\neq0$. Then
		$P_\ell(\vartheta)\neq0$ at that point, proving that $P_\ell$ is not
		the zero polynomial. Then, its zero set is Lebesgue null. Outside
		that zero set, the selected minor is nonsingular, so
		\[
		\operatorname{rank}(S^{-1})_{k,\ell}^{\mathrm{pf}}
		\geq
		m_1.
		\]
		Since $\rho_\ell(S^{-1})$ is the maximum over all admissible cuts and
		the balanced cut is one of them, we conclude that, outside a proper
		polynomial zero set,
		\begin{equation}
			\rho_\ell(S^{-1})
			\geq
			\min\{c_\ell,q+r\}.
			\label{eq:precision_lower_revised}
		\end{equation}
		
		\emph{Polynomial exceptional set and rank profile.}
		There are only finitely many $\ell$.  Since $\Gamma_p(\phi)$ is the
		inverse of a unit lower-triangular finite matrix, its entries, and hence
		those of $S$, are polynomials in the free parameters.  The entries of
		$S^{-1}$ are rational functions whose only denominator is a power of
		$\det S$.  These formulas extend algebraically to the ambient
		free-coordinate space, irrespective of the particular compact set
		$\Theta_{(p,q,r)}$. The constructions above therefore show that, for
		every order $(p,q,r)$, there is a Lebesgue-null finite union
		$N_{(p,q,r)}\subset\mathbb R^{d(p,q,r)}$ of proper polynomial zero sets
		such that, for every $\vartheta\notin N_{(p,q,r)}$ at which
		$\Sigma_{(p,q,r)}(\vartheta)$ is symmetric PD and every $\ell$,
		\begin{equation}
			\rho_\ell(\Sigma_{(p,q,r)}(\vartheta))
			\geq\min\{c_\ell,p+r\},
			\qquad
			\rho_\ell(\Sigma_{(p,q,r)}(\vartheta)^{-1})
			\geq\min\{c_\ell,q+r\}.
			\label{eq:both_generic_lower}
		\end{equation}
		Feasibility gives
		\[
		c_q=\left\lfloor\frac{T-q}{2}\right\rfloor\geq p+r+1,
		\qquad
		c_p=\left\lfloor\frac{T-p}{2}\right\rfloor\geq q+r+1.
		\]
		Combining \eqref{eq:cov_upper_revised},
		\eqref{eq:precision_upper_revised}, and
		\eqref{eq:both_generic_lower} shows that, outside $N_{(p,q,r)}$, the sets in
		\eqref{eq:profile_def_revised} are nonempty and
		\begin{equation}
			a(\Sigma_{(p,q,r)}(\vartheta))=p+r,
			\qquad
			b(\Sigma_{(p,q,r)}(\vartheta))=q+r.
			\label{eq:generic_profile_revised}
		\end{equation}
		For example, $\ell=q$ attains $p+r<c_q$, at any other $\ell$ for which
		$\rho_\ell(S)<c_\ell$, the first inequality in
		\eqref{eq:both_generic_lower} forces $c_\ell>p+r$ and
		$\rho_\ell(S)\geq p+r$. The precision argument is identical with
		$p$ and $q$ interchanged. 
		
		For every $(p,q,r)\in\mathcal G$ and
		$\vartheta\in\Theta_{(p,q,r)}\setminus N_{(p,q,r)}$,
		both indices are defined, and \eqref{eq:generic_profile_revised}
		therefore gives
		$\chi^\ast(\Sigma_{(p,q,r)}(\vartheta))
		=(p+r,q+r)=\chi(p,q,r)$.
		Since each $N_{(p,q,r)}$ is Lebesgue null, this proves the lemma.
	\end{proof}
	
	\subsection*{Proof of Lemma \ref{lemma:a3}}\label{Ap:lemma3}
	
\begin{proof}
	Fix a triple $(p,q,r)$ satisfying
	$\Sigma(\vartheta^0)\in\mathcal M_{(p,q,r)}$.
	Under Assumptions \ref{as:1}--\ref{as:8},
	$\|S_N-\Sigma(\vartheta^0)\|_F=O_p(N^{-1/2})$.
	We work on the event $S_N\succ0$, which occurs with probability approaching one. By definition,
	\[
	D_N(\vartheta_{(p,q,r)})=\tr\!\left[S_N\Sigma_{(p,q,r)}(\vartheta_{(p,q,r)})^{-1}\right]-\ln\!\left(\frac{\lvert S_N\rvert}{\lvert\Sigma_{(p,q,r)}(\vartheta_{(p,q,r)})\rvert}\right)-T.
	\]
	For any candidate parameter, let $\lambda_1,\dots,\lambda_T>0$ denote the eigenvalues of the matrix $
	\Sigma_{(p,q,r)}(\vartheta_{(p,q,r)})^{-1/2}
	S_N
	\Sigma_{(p,q,r)}(\vartheta_{(p,q,r)})^{-1/2}$. The trace and determinant appearing in $D_{N}(\vartheta_{(p,q,r)})$ can be respectively written as\footnote{For the trace we use cyclic
		invariance to combine the two inverse square-root factors, and the
		fact that the trace equals the sum of the eigenvalues. For the
		determinant we use multiplicativity, so the two inverse square-root
		factors contribute
		$\lvert\Sigma_{(p,q,r)}(\vartheta_{(p,q,r)})\rvert^{-1}$,
		and the fact that the determinant equals the product of the eigenvalues.}:
	\[
	\tr\!\left[S_N\Sigma_{(p,q,r)}(\vartheta_{(p,q,r)})^{-1}\right]=\sum_{t=1}^{T}\lambda_t, \qquad \frac{\lvert S_N\rvert}{\lvert\Sigma_{(p,q,r)}(\vartheta_{(p,q,r)})\rvert}=\prod_{t=1}^{T}\lambda_t.
	\]
	Substituting these identities gives
	\[
	D_N(\vartheta_{(p,q,r)})=\sum_{t=1}^{T}\lambda_t-\ln\!\left(\prod_{t=1}^{T}\lambda_t\right)-T=\sum_{t=1}^{T}(\lambda_t-\ln\lambda_t-1)\geq0,
	\]
	where the inequality follows from $x-\ln x-1\geq0$ for every $x>0$.
	Since $\Sigma(\vartheta^0)\in\mathcal M_{(p,q,r)}$,
	there exists $\bar\vartheta_{(p,q,r)}\in\Theta_{(p,q,r)}$
	such that
	$\Sigma_{(p,q,r)}(\bar\vartheta_{(p,q,r)})
	=\Sigma(\vartheta^0)$. At this parameter,
	\[
	D_N(\bar\vartheta_{(p,q,r)})
	=
	\tr\!\left[S_N\Sigma(\vartheta^0)^{-1}\right]
	+\ln\!\left(\frac{|\Sigma(\vartheta^0)|}{|S_N|}\right)-T.
	\]
	Applying the preceding nonnegativity argument with $S_N$ and
	$\Sigma(\vartheta^0)$ interchanged gives
	\[
	\ln\!\left(\frac{|\Sigma(\vartheta^0)|}{|S_N|}\right)
	\leq\tr\!\left[\Sigma(\vartheta^0)S_N^{-1}\right]-T.
	\]
	Substituting this bound yields
	\[
	0\leq D_N(\bar\vartheta_{(p,q,r)})
	\leq\tr\!\left[
	S_N\Sigma(\vartheta^0)^{-1}
	+\Sigma(\vartheta^0)S_N^{-1}-2I_T
	\right]=\tr\!\left[
	\bigl(S_N-\Sigma(\vartheta^0)\bigr)
	\bigl(\Sigma(\vartheta^0)^{-1}-S_N^{-1}\bigr)
	\right].
	\]
	The first factor is $O_p(N^{-1/2})$. The second has the same rate,
	because $S_N^{-1}\xrightarrow{p}\Sigma(\vartheta^0)^{-1}$ and $
	\Sigma(\vartheta^0)^{-1}-S_N^{-1}
	=
	\Sigma(\vartheta^0)^{-1}
	\bigl(S_N-\Sigma(\vartheta^0)\bigr)S_N^{-1}$. Thus, with fixed $T$, the trace of their product is $O_p(N^{-1})$. Then, we have,
	\[
	\widehat D_{N(p,q,r)}
	=D_N(\widehat\vartheta_{(p,q,r)})
	=\min_{\vartheta_{(p,q,r)}\in\Theta_{(p,q,r)}}D_N(\vartheta_{(p,q,r)})
	\leq D_N(\bar\vartheta_{(p,q,r)})
	=O_p(N^{-1}).
	\]
\end{proof}
	
	\subsection*{Proof of Lemma \ref{lemma:a4}}\label{Ap:lemma4}
	
\begin{proof}
	Fix $(p,q,r)\in\mathcal G$ such that
	$\Sigma(\vartheta^0)\notin\mathcal M_{(p,q,r)}$.
	Since $S_N\xrightarrow{p}\Sigma(\vartheta^0)\succ0$, the event
	$S_N\succ0$ occurs with probability tending to one. On this event,
	$\ln|S_N|\xrightarrow{p}\ln|\Sigma(\vartheta^0)|$.
	Together with the uniform bound on the candidate inverse covariance
	matrices in Assumption \ref{as:8}, the definitions of $D_N$ and $D$
	therefore imply
	\[
	\sup_{\vartheta_{(p,q,r)}\in\Theta_{(p,q,r)}}
	\left|D_N(\vartheta_{(p,q,r)})-D(\vartheta_{(p,q,r)})\right|
	=o_p(1).
	\]
	Using an analogous argument as in the proof of Lemma \ref{lemma:a3}, for each candidate parameter, let $\lambda_1^{*},\dots,\lambda_T^{*}>0$ be the eigenvalues of $
	\Sigma_{(p,q,r)}(\vartheta_{(p,q,r)})^{-1/2}
	\Sigma(\vartheta^0)
	\Sigma_{(p,q,r)}(\vartheta_{(p,q,r)})^{-1/2}$. The trace and determinant identities give
	\[
	D(\vartheta_{(p,q,r)})
	=\sum_{t=1}^{T}(\lambda_t^{*}-\ln\lambda_t^{*}-1)\geq0.
	\]
	Equality holds if and only if every $\lambda_t^{*}=1$.
	Since the matrix above is symmetric, this is equivalent to it being
	$I_T$, hence requiring
	$\Sigma_{(p,q,r)}(\vartheta_{(p,q,r)})=\Sigma(\vartheta^0)$.
	Because we are under the condition $\Sigma(\vartheta^0)\notin\mathcal M_{(p,q,r)}$ then
	$D(\vartheta_{(p,q,r)})>0$ for every $\vartheta_{(p,q,r)}\in\Theta_{(p,q,r)}$.
	By continuity and compactness, its infimum is attained, so
	$D^*_{(p,q,r)}>0$. Finally, uniform convergence gives
	\[
	\left|\widehat D_{N(p,q,r)}-D^*_{(p,q,r)}\right|
	\leq
	\sup_{\vartheta_{(p,q,r)}\in\Theta_{(p,q,r)}}
	\left|D_N(\vartheta_{(p,q,r)})-D(\vartheta_{(p,q,r)})\right|
	=o_p(1),
	\]
	which proves the claim.
\end{proof}
	
\section{Details on QMLE model selection simulations}\label{Ap:D}

\begin{table}[H]
\centering
\caption{QMLE model selection. Correct selection rates by penalty (percent).}
\label{tab:04_modelselection_qmle_rates}
\begin{singlespace}
\footnotesize
\setlength{\tabcolsep}{3pt}
\renewcommand{\arraystretch}{0.95}
\begin{tabular*}{\linewidth}{@{\extracolsep{\fill}}lrrrrr@{\hspace{1.8em}}rrrrr@{}}
\toprule
 & \multicolumn{5}{c}{\textbf{$T=10$}} & \multicolumn{5}{c}{\textbf{$T=20$}} \\
\cmidrule(lr){2-6}\cmidrule(lr){7-11}
$N$ & $\kappa=0.5$ & $0.75$ & $1$ & $1.25$ & $1.5$ & $\kappa=0.5$ & $0.75$ & $1$ & $1.25$ & $1.5$ \\
\midrule
125 & 48.9 & 44.0 & 32.9 & 20.4 & 13.3 & 84.9 & 92.9 & 94.5 & 94.4 & 94.2 \\
250 & 68.8 & 67.6 & 60.4 & 48.7 & 37.1 & 92.0 & 97.1 & 98.2 & 98.7 & 99.0 \\
500 & 86.5 & 88.1 & 86.0 & 80.7 & 75.2 & 95.6 & 99.1 & 99.6 & 100.0 & 100.0 \\
1000 & 94.6 & 96.7 & 96.8 & 96.6 & 96.4 & 97.3 & 99.7 & 99.9 & 100.0 & 100.0 \\
5000 & 99.0 & 99.8 & 100.0 & 100.0 & 100.0 & 98.6 & 99.8 & 100.0 & 100.0 & 100.0 \\
\bottomrule
\end{tabular*}
\par\smallskip
\parbox{\linewidth}{\raggedright\textit{Note.} $B=1000$ replications per design.}
\end{singlespace}
\end{table}

\begin{table}[H]
	\centering
	\caption{QMLE model selection. Selected-model counts at $\kappa=1$.}
	\label{tab:04_modelselection_qmle_counts}
	\begin{singlespace}
		\footnotesize
		\setlength{\tabcolsep}{3pt}
		\renewcommand{\arraystretch}{0.95}
		\begin{tabular*}{\linewidth}{@{\extracolsep{\fill}}lrrrrrr@{}}
			\toprule
			\multicolumn{7}{@{}l}{\textit{Panel A. $T=10$}} \\
			$(p,q,r)$ & $d$ & $N=125$ & $250$ & $500$ & $1000$ & $5000$ \\
			\cmidrule(lr){3-7}
			$(0,0,1)$ & 20 & 3 & 0 & 0 & 0 & 0 \\
			$(0,1,1)$ & 22 & 106 & 94 & 26 & 1 & 0 \\
			$(0,2,1)$ & 24 & 21 & 31 & 35 & 21 & 0 \\
			$(0,3,1)$ & 26 & 3 & 1 & 0 & 0 & 0 \\
			$(1,0,1)$ & 21 & 349 & 96 & 5 & 0 & 0 \\
			$\mathbf{(1,1,1)}$ & \textbf{24} & \textbf{329} & \textbf{604} & \textbf{860} & \textbf{968} & \textbf{1000} \\
			$(2,0,1)$ & 23 & 179 & 170 & 73 & 8 & 0 \\
			$(2,1,1)$ & 26 & 3 & 1 & 0 & 2 & 0 \\
			$(3,0,1)$ & 26 & 7 & 3 & 1 & 0 & 0 \\
			Total &  & 1000 & 1000 & 1000 & 1000 & 1000 \\
			\midrule
			\multicolumn{7}{@{}l}{\textit{Panel B. $T=20$}} \\
			$(p,q,r)$ & $d$ & $N=125$ & $250$ & $500$ & $1000$ & $5000$ \\
			\cmidrule(lr){3-7}
			$(0,1,1)$ & 42 & 3 & 0 & 0 & 0 & 0 \\
			$(0,2,1)$ & 44 & 38 & 9 & 0 & 0 & 0 \\
			$\mathbf{(1,1,1)}$ & \textbf{44} & \textbf{945} & \textbf{982} & \textbf{996} & \textbf{999} & \textbf{1000} \\
			$(2,0,1)$ & 43 & 7 & 0 & 0 & 0 & 0 \\
			$(2,1,1)$ & 46 & 7 & 9 & 4 & 1 & 0 \\
			Total &  & 1000 & 1000 & 1000 & 1000 & 1000 \\
			\bottomrule
		\end{tabular*}
		\par\smallskip
		\parbox{\linewidth}{\raggedright\textit{Note.} $B=1000$ replications per design. Omitted candidates were never selected at the corresponding $T$ across the reported values of $N$.}
	\end{singlespace}
\end{table}

	\section{Alternative Model Representations}\label{Ap:E}
	
\subsection{Equivalent representation with ARMA disturbances}\label{Ap:E1}

The model in \eqref{eq1} admits an equivalent representation in which
the outcome equation contains no lagged outcomes and the idiosyncratic
disturbance follows an ARMA$(p_0,q_0)$ process. To see this, consider
\[
	y_{it} = \widetilde\delta_t+\lambda_i'\widetilde f_t+\widetilde u_{it},\qquad
	\widetilde u_{it}= \sum_{s=1}^{p_0}\phi_s^0\widetilde u_{i,t-s}
	+\varepsilon_{it}
	+\sum_{j=1}^{q_0}\theta_j^0\varepsilon_{i,t-j}.
\]
Substituting $\widetilde u_{it}=y_{it}-\widetilde\delta_t
-\lambda_i'\widetilde f_t$ into the ARMA recursion yields
\eqref{eq1} with
\[
\delta_t^0
=\widetilde\delta_t
-\sum_{s=1}^{p_0}\phi_s^0\widetilde\delta_{t-s},\qquad
f_t^0
=\widetilde f_t
-\sum_{s=1}^{p_0}\phi_s^0\widetilde f_{t-s}.
\]
Conversely, given $\delta_t^0$ and $f_t^0$, these equations can be
solved recursively for $\widetilde\delta_t$ and $\widetilde f_t$
once their presample values are specified. Hence, the two
representations are algebraically equivalent.
The two representations give the same outcomes for the same innovations and corresponding presample histories.

With the projected initial observations in \eqref{eq:initial_projection},
set $\widetilde\delta_s=\delta_s^{*0}$ and
$\widetilde f_s=f_s^{*0}$ for $s=1,\dots,p_0$, and solve the two
equations forward from $t=p_0+1$. The initial disturbances are then
$\widetilde u_{is}=\eta_{is}$ for $s=1,\dots,p_0$, and the ARMA recursion
holds for $t>p_0$. In the notation of \eqref{eq:stacked_representation},
writing $\Gamma=\Gamma_{(p_0)}(\boldsymbol\phi_0)$, this gives
\[
y_i=\widetilde{\boldsymbol\delta}+\widetilde F\lambda_i+\widetilde u_i,
\qquad
\widetilde{\boldsymbol\delta}=\Gamma\boldsymbol\delta_{(p_0)}^0,
\quad
\widetilde F=\Gamma F_{(r_0)}^0,
\quad
\widetilde u_i=\Gamma\xi_i^0.
\]

	\subsection{Equivalent projection}\label{ap:C2}
	
	We illustrate this point with an ARMA$(2,q)$ for simplicity, but it is immediate to see how the same logic applies to ARMA$(p,q)$ models. Consider the model:
	\[
	y_{it} = \phi_1 y_{it-1} + \phi_2 y_{it-2}
	+ \delta_t + \lambda_i'f_t + u_{it}.
	\]
	As the model follows an ARMA$(2,q)$ process, we need to project the first two observations. Consider the linear projection of $y_{i1}$ on $(1,\lambda_i)$
	and the linear projection of $y_{i2}$ on
	$(1,y_{i1},\lambda_i)$:
	\[
	y_{i1} = \delta_1^* + \lambda_i' f_1^* + \eta_{i1},
	\qquad \E[\eta_{i1}]=0, \; \E[\eta_{i1} \lambda_i]=0
	\]
	\[
	y_{i2} = \phi_1^* y_{i1} + \delta_2^* + \lambda_i' f_2^* + \eta_{i2},\qquad \E[\eta_{i2}]=0, \; \E[\eta_{i2} \lambda_i]=0, \; \E[\eta_{i2} y_{i1}]=0
	\]
	Substitute the projection of the initial observation
	\begin{align*}
		y_{i2} &= \phi_1^* \left(\delta_1^* + \lambda_i' f_1^* + \eta_{i1}\right) + \delta_2^* + \lambda_i' f_2^* + \eta_{i2}=\phi_1^*\delta_1^* + \phi_1^*\lambda_i' f_1^* + \phi_1^* \eta_{i1} + \delta_2^* + \lambda_i' f_2^* + \eta_{i2}\\
		&=(\phi_1^*\delta_1^* + \delta_2^*) + \lambda_{i}'(\phi_1^* f_1^* + f_2^*) + (\phi_1^* \eta_{i1} + \eta_{i2} )=\delta_{2}^{**}+\lambda_{i}'f_{2}^{**} + u_{i2}^{**}
	\end{align*}
	where $\delta_{2}^{**} = \phi_1^*\delta_1^* + \delta_2^*$, $f_{2}^{**} = \phi_1^* f_1^* + f_2^*$, and $u_{i2}^{**} = \phi_1^* \eta_{i1} + \eta_{i2}$. Finally, note that $u_{i2}^{**}$ satisfies the required orthogonality conditions:
	\[
	\E[ u_{i2}^{**}] = \phi_1^* \E[\eta_{i1}] + \E[\eta_{i2}] = 0,\qquad
	\E[u_{i2}^{**} \lambda_{i}] = \phi_1^* \E[\eta_{i1} \lambda_{i}] + \E[\eta_{i2} \lambda_{i}] =0
	\]
	Because the main-text specification leaves the intercepts, factor paths,
	and covariance matrix of the initial-observation disturbances unrestricted,
	the composite quantities
	$\delta_2^{**}$, $f_2^{**}$, and $u_{i2}^{**}$ can be relabeled as
	$\delta_2^*$, $f_2^*$, and $\eta_{i2}$, respectively, without restricting
	the model.\qed
	
	\subsection{Regressors with ARMA disturbances}\label{ap:regressors_arma}
	
	Consider a static outcome equation with strictly exogenous covariates
	and ARMA disturbances,
	\[
	y_{it}
	=\widetilde\delta_t^0+\lambda_i'\widetilde f_t^0
	+x_{it}'\beta^0+\widetilde u_{it},\qquad
	\widetilde u_{it}=\sum_{s=1}^{p_0}\phi_s^0\widetilde u_{i,t-s}
	+\varepsilon_{it}
	+\sum_{s=1}^{q_0}\theta_s^0\varepsilon_{i,t-s}.
	\]
	Let $X_i$ be the $T\times k$ matrix with rows $x_{it}'$, let
	$w_i=(x_{i1}',\dots,x_{iT}')'$, and define
	$r_i(\beta)=y_i-X_i\beta$. We assume
	$\E(\varepsilon_{it}\mid w_i,\lambda_i)=0$ for every
	$t\in\mathcal J_{p_0,q_0}$ and assume analogous moment and orthogonality
	conditions on the innovations and projected initial residuals.
	For $s=1,\dots,p_0$, project the residualized initial observations onto
	$(1,w_i',\lambda_i')'$,
	\[
	r_{is}(\beta^0)
	=\delta_s^{*0}+c_s^{0\prime}w_i
	+\lambda_i'f_s^{*0}+\eta_{is}.
	\]
	As in Section~\ref{sec5}, we account for dependence between the loadings
	and covariates through the projection
	$\lambda_i=a^0+A^0w_i+v_i$, where $\E[v_iw_i']=0$.
	The initial projection also gives
	$\E[\eta_{is}w_i']=0$ and $\E[\eta_{is}v_i']=0$. For $t>p_0$ we have:
	\[
	r_{it}(\beta^0) = \widetilde\delta_t^0
	+\lambda_i'\widetilde f_t^0
	+\widetilde u_{it}
	\]
	Applying $\Phi_0(L)$ to both sides of the outcome equation for
	$r_{it}(\beta^0)$ when $t>p_0$ gives:
	\[
		\Phi_0(L)r_{it}(\beta^0)=\Phi_0(L)\widetilde\delta_t^0
		+\lambda_i'\Phi_0(L)\widetilde f_t^0
		+\Theta_0(L)\varepsilon_{it},
	\]
	where we used the ARMA equation for
	$\widetilde u_{it}$. Define $u_{it}=\Theta_0(L)\varepsilon_{it}$, $\delta_t^0=\Phi_0(L)\widetilde\delta_t^0$ and
	$f_t^0=\Phi_0(L)\widetilde f_t^0$.
	Construct $\boldsymbol\delta_{(p_0)}^0$ and $F_{(r_0)}^0$ using the
	projected coefficients for the first $p_0$ rows and these filtered
	coefficients for the remaining rows. Let
	$\xi_i^0=(\eta_{i1},\dots,\eta_{ip_0},
	u_{i,p_0+1},\dots,u_{iT})'$.
	After absorbing $F_{(r_0)}^0a^0$ into the time effects, relabeling,
	and imposing the factor normalization, the stacked equation becomes
	\begin{gather*}
		B_{(p_0)}(\boldsymbol\phi_0)(y_i-X_i\beta^0)
		=\boldsymbol\delta_{(p_0)}^0+C^0w_i
		+F_{(r_0)}^0v_i+\xi_i^0,\\
		y_i-X_i\beta^0=\Gamma_{(p_0)}(\boldsymbol\phi_0)
		\left[\boldsymbol\delta_{(p_0)}^0+C^0w_i
		+F_{(r_0)}^0v_i+\xi_i^0\right]
	\end{gather*}
	where $
	C^0=
	\begin{pmatrix}
		(c_1^0,\dots,c_{p_0}^0)'\\
		0_{(T-p_0)\times kT}
	\end{pmatrix}
	+F_{(r_0)}^0A^0$. For estimation, collect the additional parameters in
	$\varXi=(\beta',c_1',\dots,c_{p_0}',\operatorname{vec}(A)')'$
	and define $C=C(\vartheta,\varXi)$ by the same formula. Define by $\varXi^0$ the corresponding true parameter vector. The residual vector is
	\[
	z_i(\vartheta,\varXi,\boldsymbol\delta_{(p_0)})
	=y_i-X_i\beta-\Gamma_{(p_0)}(\boldsymbol\phi)
	\left[\boldsymbol\delta_{(p_0)}
	+C(\vartheta,\varXi)w_i\right].
	\]
	Using the stacked equation, at the true parameters we have
	\[
	\begin{aligned}
		z_i(\vartheta^0,\varXi^0,\boldsymbol\delta_{(p_0)}^0)
		&=\Gamma_{(p_0)}(\boldsymbol\phi_0)
		\left[\boldsymbol\delta_{(p_0)}^0+C^0w_i
		+F_{(r_0)}^0v_i+\xi_i^0\right]-\Gamma_{(p_0)}(\boldsymbol\phi_0)
		\left[\boldsymbol\delta_{(p_0)}^0+C^0w_i\right]\\
		&=\Gamma_{(p_0)}(\boldsymbol\phi_0)
		\left[F_{(r_0)}^0v_i+\xi_i^0\right].
	\end{aligned}
	\]
	Its model-implied covariance $\Sigma(\vartheta)$ therefore retains
	the form \eqref{eq5}, with
	$\Psi_{(r_0)}^{0}=\E[v_iv_i']\succ0$ and the initial covariance parameters
	defined using the projected residuals above. Writing $z_i=z_i(\vartheta,\varXi,\boldsymbol\delta_{(p_0)})$,
	the Gaussian quasi-log-likelihood is
	\[
	\ell_N(\vartheta,\varXi,\boldsymbol\delta_{(p_0)})
	=-\frac N2\log|\Sigma(\vartheta)|
	-\frac12\sum_{i=1}^N
	z_i'\Sigma(\vartheta)^{-1}z_i.
	\]
	QMLE maximizes this objective jointly over $\vartheta$, $\varXi$,
	and $\boldsymbol\delta_{(p_0)}$.
	
	Model selection proceeds as in Section~\ref{sec5}. Since the dimensions
	of $\vartheta$ and $\varXi$ are unchanged, the number of parameters
	remains $d(p,q,r,k)=d(p,q,r)+k[1+T(p+r)]$. Hence, we define
	\[
	IC_N(p,q,r)
	=-\frac{2}{N}\widehat{\ell}_{N(p,q,r)}
	+\kappa\frac{d(p,q,r,k)\log N}{N},
	\]
	where $\widehat{\ell}_{N(p,q,r)}$ denotes the maximized
	quasi-log-likelihood under the ARMA disturbance specification.
	The selected model order is then
	\[
	(\widehat p,\widehat q,\widehat r)
	=\arg\min_{(p,q,r)\in\mathcal G}IC_N(p,q,r).
	\]
	\begin{remark}
		When the AR component enter the outcome equation, the effects of exogenous variation in the regressors propagate over time, providing additional information about the autoregressive parameters and potentially facilitating inference and model selection. In contrast, when the autoregressive dynamics enter the idiosyncratic disturbance, this additional source of information is absent.
	\end{remark}
\section{Generic identification of an ARMA(1,q) panel}\label{Ap:G}

\begin{theorem}\label{thm:arma1q_identification}
Under Assumptions~\ref{as:1}--\ref{as:6}, with $p_0=1$, $q_0\geq1$, and $r_0\geq0$, for Lebesgue-almost every parameter configuration $\vartheta^0\in\Theta_{(p_0,q_0,r_0)}$, and every $\widetilde\vartheta\in\Theta_{(p_0,q_0,r_0)}$,
\[
\Sigma(\widetilde\vartheta)=\Sigma(\vartheta^0)
\quad\Longrightarrow\quad
\widetilde\vartheta=\vartheta^0.
\]
Hence Assumption~\ref{as:7} holds for ARMA$(1,q)$ panels.
\end{theorem}

\begin{proof}
\providecommand{\Var}{\operatorname{Var}}
\providecommand{\Cov}{\operatorname{Cov}}
\providecommand{\vct}{\operatorname{vec}}
\providecommand{\diag}{\operatorname{diag}}
\providecommand{\cE}{\mathcal E}
Write $q=q_0$ and $r=r_0$, and suppress the superscripts indicating true parameters to make notation lighter. When $r=0$, the factor parameters are absent and $F\Psi F'$ is interpreted as zero. For an ARMA$(1,q)$ Assumption~\ref{as:6} becomes $
T\geq2r+2q+3.$
Let
\[
a_j=\Cov(\eta_{i1},\varepsilon_{ij}),\quad j=2-q,\ldots,1,\qquad
a=(a_{2-q},\ldots,a_1)',\qquad v_\eta=\Var(\eta_{i1}).
\]
These are the initial-observation parameters in $\Pi_{(1,q)}$. Their joint feasibility requires
\begin{equation}\label{eq:arma1q:feasibility}
\begin{pmatrix}v_\eta&a'\\a&\diag(\sigma_{2-q}^2,\ldots,\sigma_1^2)\end{pmatrix}\succeq0.
\end{equation}
Write $D=\Sigma_\xi=\Var(\xi_i)$, where $\xi_i=(\eta_{i1},u_{i2},\ldots,u_{iT})'$. Then $D_{11}=v_\eta$,
\begin{equation}\label{eq:arma1q:bridge}
D_{1t}=
\begin{cases}
\displaystyle\sum_{j=t-1}^q\theta_j a_{t-j},&2\leq t\leq q+1,\\
0,&t>q+1,
\end{cases}
\end{equation}
and, for $t,t+h\in\{2,\ldots,T\}$,
\begin{equation}\label{eq:arma1q:tail}
D_{t,t+h}=\sum_{j=0}^{q-h}\theta_j\theta_{j+h}\sigma_{t-j}^2
\quad(0\leq h\leq q),\qquad D_{t,t+h}=0\quad(h>q).
\end{equation}
The covariance matrix therefore takes the form
\begin{equation}\label{eq:arma1q:covariance}
\Sigma(\vartheta)=\Gamma(\phi)\bigl(F\Psi F'+D\bigr)\Gamma(\phi)'.
\end{equation}
The free parameters are $
\vartheta=\bigl(\phi,\theta_1,\ldots,\theta_q,\sigma_{2-q}^2,\ldots,\sigma_T^2,
\vech(\Psi)',\vct(F_2)',v_\eta,a'\bigr)'$, a vector of dimension $d=T(r+1)-r(r-1)/2+3q+1$.

As in \cite{bai2025global}, we first show that $\phi$ is generically identified. Fix an admissible alternative satisfying $\Sigma(\widetilde\vartheta)=\Sigma(\vartheta)$. Define $Q(\widetilde\phi)=B(\widetilde\phi)\Gamma(\phi)$:
\begin{equation}\label{eq:arma1q:Q}
	Q_{ij}(\widetilde\phi)=
	\begin{cases}
		1,&i=j,\\
		(\phi-\widetilde\phi)\phi^{i-j-1},&i>j,\\
		0,&i<j.
	\end{cases}
\end{equation}
Writing $Q=Q(\widetilde\phi)$, write
\begin{equation}\label{eq:arma1q:transformed}
	B(\widetilde\phi)\Sigma B(\widetilde\phi)'=Q(F\Psi F'+D)Q'=
	\widetilde F\widetilde\Psi\widetilde F'+\widetilde D.
\end{equation}
When $r=0$, this equality simplifies to
\begin{equation}\label{eq:arma1q:transformedr0}
	B(\widetilde\phi)\Sigma B(\widetilde\phi)'=QDQ'=
	\widetilde D.
\end{equation}
At the true coefficient, $B(\phi)\Sigma B(\phi)'=D$. Since the first row of $B(\phi)$ is $(1,0,\ldots,0)$, its $(1,q+2)$ covariance entry and the $q$-band restriction give
\[
0=D_{1,q+2}=\Sigma_{1,q+2}-\phi\Sigma_{1,q+1}.
\]
Thus $\Sigma_{1,q+2}=\phi\Sigma_{1,q+1}$. Applying the same calculation to \eqref{eq:arma1q:transformedr0}, with $\widetilde D_{1,q+2}=0$ and subtracting both expressions yields
\[
0=\Sigma_{1,q+2}-\widetilde\phi\Sigma_{1,q+1}
\Rightarrow (\phi-\widetilde\phi)\Sigma_{1,q+1}=0.
\]
Thus, either $\widetilde\phi=\phi$ or $\Sigma_{1,q+1}=0$. We show that the latter condition holds only on a subset of the parameter space with Lebesgue measure zero. To see this, note that the first row of $\Gamma(\phi)$ is $(1,0,\ldots,0)$, while $\Gamma(\phi)_{q+1,\ell}=\phi^{q+1-\ell}$ for $\ell\leq q+1$ and is zero otherwise. Using $\Sigma=\Gamma(\phi)D\Gamma(\phi)'$, define
\[
\mathcal R_{\rm AR}(\vartheta)
=\Sigma_{1,q+1}(\vartheta)
=\sum_{\ell=1}^{q+1}D_{1\ell}\phi^{q+1-\ell}.
\]
This is a polynomial in the model parameters. Moreover, it is not identically zero: taking $a=0$ makes $D_{1\ell}=0$ for $\ell\geq2$, so $\mathcal R_{\rm AR}=v_\eta\phi^q$. Choosing $v_\eta=1$ and $\phi=1/2$ gives $\mathcal R_{\rm AR}=2^{-q}>0$, a parameterization for which the polynomial is not equal to zero. Thus, $\widetilde\phi=\phi$ whenever $\mathcal R_{\rm AR}\ne0$. Since the zero set of this polynomial has Lebesgue measure zero, for Lebesgue-almost every true parameter configuration, covariance equality implies $\widetilde\phi=\phi$ for any admissible alternative.

Now suppose $r\geq1$. The matrix $\widetilde D$ disappears from any submatrix whose entries lie outside the $q$-band. Such a submatrix contains only entries of $\widetilde F\widetilde\Psi\widetilde F'$, which has rank at most $r$. Therefore, its determinant must vanish if it has $r+1$ rows and columns. 

Following the identification argument for the AR(1) panel in \citet{bai2025global}, we use two $q$-diagonal exclusion submatrices.\footnote{A $q$-diagonal exclusion submatrix contains only entries with $|i-j|>q$, where $i$ and $j$ refer to the original matrix.} We show that the determinants of each submatrix factor as $(\phi-\widetilde\phi)P_\nu(\widetilde\phi)$, $\nu=0,1$. A candidate where identification of $\phi$ fails ($\tilde\phi\neq\phi$) must then be a common root of $P_0$ and $P_1$. The remaining argument rules out such common roots for Lebesgue-almost every true parameter configuration. Choose the following sets of rows and columns:
\[
R_0=\{1,\ldots,r+1\},\qquad
C_\nu=\{r+q+2+\nu,\ldots,2r+q+2+\nu\},\quad \nu=0,1.
\]
The largest date used is $2r+q+3$, which is feasible given Assumption~\ref{as:6}. Since $(r+q+2)-(r+1)=q+1>q$, every entry of each selected submatrix lies outside the band of $\widetilde D$. Hence
\begin{equation}\label{eq:arma1q:ARminors}
\det\bigl([Q(F\Psi F'+D)Q']_{R_0,C_\nu}\bigr)=0,
\qquad \nu=0,1.
\end{equation}
We next factor these determinants to isolate the known root $\widetilde\phi=\phi$. Because $R_0$ contains the first $r+1$ rows and $Q$ is lower triangular, these rows of $Q$ use only columns in $R_0$. Premultiplying by $Q_{R_0,R_0}^{-1}$ therefore cancels the left factor $Q$ on this block. This preserves its determinant because $\det Q_{R_0,R_0}=1$. For $C=C_0,C_1$, we obtain
\[
Q_{R_0,R_0}^{-1}[Q(F\Psi F'+D)Q']_{R_0,C}
=F_{R_0}\Psi(QF)_C'+(DQ')_{R_0,C}.
\]
We simplify the contribution $(DQ')_{R_0,C}$. The geometric form of the AR(1) coefficients allows us to separate its dependence on the row and column indices. To do so, define
\[
w_i=\sum_{\ell=1}^{r+q+1}D_{i\ell}\phi^{r+q+1-\ell},\quad i\in R_0,
\qquad b_c=\phi^{c-r-q-2},\quad c\geq r+q+2.
\]
For $i\in R_0$, the fact that $D$ is banded gives $D_{i\ell}=0$ whenever $\ell\geq r+q+2$. For the remaining indices, $\ell<r+q+2\leq c$, so $Q_{c\ell}=(\phi-\widetilde\phi)\phi^{c-\ell-1}$. Hence
\[
(DQ')_{ic}
=\sum_{\ell=1}^{r+q+1}D_{i\ell}(\phi-\widetilde\phi)\phi^{c-\ell-1}
=(\phi-\widetilde\phi)w_i b_c.
\]
Thus the error contribution equals $(\phi-\widetilde\phi)wb_C'$ and has rank at most one. Combining it with the factor contribution gives a product that isolates $\phi-\widetilde\phi$:
\begin{equation}\label{eq:arma1q:ARfactorization}
	Q_{R_0,R_0}^{-1}[Q(F\Psi F'+D)Q']_{R_0,C}
	=[F_{R_0},w]
	\begin{pmatrix}\Psi&0\\0&\phi-\widetilde\phi\end{pmatrix}
	[(QF)_C,b_C]'.
\end{equation}
Here $F_{R_0}$ and $(QF)_C$ have $r+1$ rows and $r$ columns, while $w$ and $b_C$ have $r+1$ entries. All three factors on the right are therefore square matrices of order $r+1$. Taking their determinants and using \eqref{eq:arma1q:ARminors} gives
\begin{equation}\label{eq:arma1q:ARpolynomial}
	\begin{aligned}
		(\phi-\widetilde\phi)P_\nu(\widetilde\phi)&=0,\\
		P_\nu(\widetilde\phi)&=
		\det[F_{R_0},w]\det(\Psi)
		\det[(Q(\widetilde\phi)F)_{C_\nu},b_{C_\nu}].
	\end{aligned}
\end{equation}
By \eqref{eq:arma1q:Q}, each of the $r$ columns of $(Q(\widetilde\phi)F)_{C_\nu}$ is affine in $\widetilde\phi$, whereas $b_{C_\nu}$ is independent of it. Thus each $P_\nu$ has degree at most $r$ in $\widetilde\phi$, with coefficients that are polynomial in $\vartheta$. We have reduced identification of $\phi$ to ruling out a common root of these two polynomials: every solution with $\widetilde\phi\ne\phi$ must satisfy $P_0(\widetilde\phi)=P_1(\widetilde\phi)=0$.

The resultant converts this requirement on the candidate value into a polynomial condition on the true parameters. Let $\mathcal R_{\rm AR}(\vartheta)$ be the determinant of the fixed $2r\times2r$ Sylvester matrix formed from the $r$ shifted coefficient rows of $P_0$, followed by those of $P_1$. We list coefficients in descending powers of $\widetilde\phi$, retaining zero leading coefficients whenever a degree is below $r$. Its entries are polynomial in $\vartheta$, so $\mathcal R_{\rm AR}$ is also a polynomial in $\vartheta$. A common root implies $\mathcal R_{\rm AR}(\vartheta)=0$. 

It is sufficient to show one configuration at which the Sylvester determinant is nonzero. We choose two identity blocks for $F$, which will make $P_0$ a nonzero constant and $P_1$ a nonzero multiple of $\widetilde\phi^r$. Set
\[
\phi=\theta_q=\tfrac12,\qquad
\theta_1=\cdots=\theta_{q-1}=0,\qquad
\sigma_t^2=v_\eta=1,\qquad a=0,\qquad\Psi=I_r,
\]
and
\[
F=
\begin{pmatrix}
I_r\\
0_{(q+2)\times r}\\
I_r\\
0_{(T-2r-q-2)\times r}
\end{pmatrix}.
\]
Write $f_t'$ for row $t$ of $F$. The first identity block gives the normalization in Assumption~\ref{as:4}. The resulting $D$ has nonnegative entries and $D_{r+1,r+q+1}=1/2$, so $w_{r+1}\geq1/2>0$. It follows that
\[
\det[F_{R_0},w]\det(\Psi)=w_{r+1}>0.
\]

We are left to evaluate $
\det[(QF)_{C_0},b_{C_0}]$
and
$\det[(QF)_{C_1},b_{C_1}]$. To do so, we use row subtractions that make every entry of the last column except the first equal to zero. We can then evaluate each determinant by expanding along that column. From \eqref{eq:arma1q:Q} and $b_t=\phi^{t-r-q-2}$,
\begin{equation}\label{eq:arma1q:row}
	(QF)_t-\phi(QF)_{t-1}=(f_t-\widetilde\phi f_{t-1})',
	\qquad b_t-\phi b_{t-1}=0.
\end{equation}
In each matrix $[(QF)_{C_\nu},b_{C_\nu}]$, subtract $\phi$ times the preceding row from each row except the first, working from bottom to top so that each subtraction uses the preceding original row. These operations preserve the determinant and leave the last column equal to $(\phi^\nu,0,\ldots,0)'$.

Expanding along this column contributes a factor $(-1)^r\phi^\nu$. The corresponding minor is obtained by deleting the first row and last column of the transformed matrix. It has $r$ rows and $r$ columns, with row $j$ equal to
\[
(f_{r+q+2+\nu+j}-\widetilde\phi f_{r+q+1+\nu+j})',
\qquad j=1,\ldots,r.
\]
Recall that $f_{r+q+2}=f_{2r+q+3}=0$ (see $F$ in this construction above) and the rows of $F$ at dates $r+q+3,\ldots,2r+q+2$ form $I_r$. Thus, for $C_0$, the cofactor expansion gives
\begin{equation}\label{eq:arma1q:ARdetzero}
	\det[(QF)_{C_0},b_{C_0}]
	=(-1)^r
	\det\begin{pmatrix}
		1&&&0\\
		-\widetilde\phi&1&&\\
		&\ddots&\ddots&\\
		0&&-\widetilde\phi&1
	\end{pmatrix}
	=(-1)^r.
\end{equation}
For $C_1$, it gives
\begin{equation}\label{eq:arma1q:ARdetone}
	\det[(QF)_{C_1},b_{C_1}]
	=(-1)^r\phi
	\det\begin{pmatrix}
		-\widetilde\phi&1&&0\\
		&-\widetilde\phi&\ddots&\\
		&&\ddots&1\\
		0&&&-\widetilde\phi
	\end{pmatrix}
	=\phi\widetilde\phi^r.
\end{equation}
Substituting into \eqref{eq:arma1q:ARpolynomial} gives
\[
P_0(\widetilde\phi)=(-1)^r w_{r+1},
\qquad
P_1(\widetilde\phi)=\phi w_{r+1}\widetilde\phi^r.
\]
Using the same fixed $2r\times2r$ Sylvester matrix, with zero leading coefficients for the constant polynomial $P_0$, we obtain
\[
\mathcal R_{\rm AR}(\vartheta)
=\det\begin{pmatrix}
0&(-1)^r w_{r+1}I_r\\
\phi w_{r+1}I_r&0
\end{pmatrix}
=\phi^r w_{r+1}^{2r}>0.
\]
Thus $\mathcal R_{\rm AR}$ is not identically zero, and its zero set has Lebesgue measure zero. Consequently, for Lebesgue-almost every true parameter configuration, $P_0$ and $P_1$ have no common root.

Thus, in either case, $\mathcal R_{\rm AR}(\vartheta)\ne0$ implies $\widetilde\phi=\phi$. We next separate the factor and error covariances. With $\phi$ identified, covariance equality reduces to
\[
S=B(\phi)\Sigma B(\phi)'=F\Psi F'+D
=\widetilde F\widetilde\Psi\widetilde F'+\widetilde D.
\]
If $r=0$, this gives $D=\widetilde D=S$, so set $P_F=1$. 

For $r\geq1$, we use Theorem~B.1 in the online supplement to \citet{williams2020identification}, which applies Theorem~2.1 of that paper to errors with a banded covariance matrix. In Williams's notation, $\Sigma=S$, $A=F$, $\Phi=\Psi$, $\Delta=D$, $k=r$, $m=T$, and $m^*=q$. The theorem requires $m^*>0$, $m\geq2(k+m^*)+1$, $\Phi\succ0$, and nonsingularity of a list of $r\times r$ submatrices of $F$, each formed from $r$ distinct rows. Therefore it is sufficient that every $r$-row submatrix of $F$ be nonsingular. Writing $F_I$ for the submatrix formed from the rows indexed by $I$, we express this condition as
\begin{equation}\label{eq:arma1q:PF}
	P_F(F_2)=\prod_{\substack{I\subset\{1,\ldots,T\}\\|I|=r}}\det(F_I)\neq0.
\end{equation}
The factor for $I=\{1,\ldots,r\}$ equals one by Assumption~\ref{as:4}. Each other factor $\det(F_I)$ is a polynomial in the entries of $F_2$, and none is identically zero. Thus $P_F$ is a nonzero polynomial. Since $D$ is $q$-banded with $q\geq1$, $\Psi\succ0$ by Assumption~\ref{as:4}, and Assumption~\ref{as:6} implies $T\geq2r+2q+1$, Theorem~B.1 identifies $F\Psi F'$ and $D$ whenever $P_F\neq0$.\footnote{Theorem~B.1 is stated for errors with $\delta_{j\ell}=0$ if and only if $|j-\ell|>m^*$, but its proof uses only the zeros outside the band, so additional zeros inside the band are allowed.} Writing $C=F\Psi F'$, the normalization $F=(I_r,F_2')'$ in Assumption~\ref{as:4} gives
\begin{equation}\label{eq:arma1q:factorrecovery}
	\Psi=C_{1:r,1:r},\qquad F=C_{:,1:r}\Psi^{-1}.
\end{equation}
Every alternative satisfies the same normalization and $\widetilde F\widetilde\Psi\widetilde F'=C$, so $\widetilde\Psi=C_{1:r,1:r}=\Psi$. Because $\Psi$ is nonsingular, $\widetilde F=C_{:,1:r}\Psi^{-1}=F$.

With $D$ identified in either case, it remains to recover the MA coefficients, the innovation variances, and the initial-observation covariances. Recall that $\theta_0=1$ and $\theta_q\neq 0$. The outermost band of $D$ satisfies
\begin{equation}\label{eq:arma1q:g}
D_{t,t+q}=\theta_q\sigma_t^2\ne0,\qquad 2\leq t\leq T-q.
\end{equation}
Consequently, any alternative parameterization must also have $\widetilde\theta_q\ne0$. We identify the MA coefficients by moving from the outermost band $(t,t+q)$ of $D$ toward the diagonal. Setting $h=q-1$ in \eqref{eq:arma1q:tail} leaves only the terms $j=0,1$, giving
\[
D_{t,t+q-1}=\theta_{q-1}\sigma_t^2+\theta_1\theta_q\sigma_{t-1}^2.
\]
For $3\leq t\leq T-q$, \eqref{eq:arma1q:g} gives
\[
\sigma_t^2=\frac{D_{t,t+q}}{\theta_q},
\qquad
\sigma_{t-1}^2=\frac{D_{t-1,t-1+q}}{\theta_q}.
\]
Substituting these expressions and canceling $\theta_q$ in the second term yields
\[
D_{t,t+q-1}=\frac{\theta_{q-1}}{\theta_q}D_{t,t+q}+\theta_1D_{t-1,t-1+q}.
\]
Evaluating this equation at $t=3,4$ gives two linear equations for $\theta_1$ and $\theta_{q-1}/\theta_q$. The next step, when needed, subtracts the known term $\theta_1(\theta_{q-1}/\theta_q)D_{t-1,t-1+q}$ from the following band and identifies $\theta_2$ and $\theta_{q-2}/\theta_q$. We continue in this way, subtracting the terms already identified before solving for the next coefficient and ratio. At step $k=1,\ldots,\lceil q/2\rceil$, \eqref{eq:arma1q:tail} gives
\begin{equation}\label{eq:arma1q:MAidentity}
D_{t,t+q-k}
-\sum_{j=1}^{k-1}\theta_j\frac{\theta_{q-k+j}}{\theta_q}D_{t-j,t-j+q}
=\frac{\theta_{q-k}}{\theta_q}D_{t,t+q}+\theta_kD_{t-k,t-k+q}.
\end{equation}
The sum on the left contains only quantities identified in earlier steps. Evaluating the equation at $t=2+k$ and $t=3+k$ therefore gives a linear system in $\theta_{q-k}/\theta_q$ and $\theta_k$, with determinant
\begin{equation}\label{eq:arma1q:Delta}
\Delta_k=
\det\begin{pmatrix}
D_{2+k,2+k+q}&D_{2,2+q}\\
D_{3+k,3+k+q}&D_{3,3+q}
\end{pmatrix}
=\theta_q^2(\sigma_{2+k}^2\sigma_3^2-\sigma_{3+k}^2\sigma_2^2).
\end{equation}
If $\Delta_k\ne0$ at each step, each system gives a numerical value for one MA coefficient and one ratio to $\theta_q$. For $q\geq2$, we continue until the same coefficient is known both directly and as a ratio. This happens after $\lceil q/2\rceil$ steps: both $\theta_{\lfloor q/2\rfloor}$ and $\theta_{\lfloor q/2\rfloor}/\theta_q$ are then known. Provided $\theta_{\lfloor q/2\rfloor}\ne0$\footnote{For $q\geq2$, the restriction $\theta_{\lfloor q/2\rfloor}=0$ defines a subset of the parameter space with Lebesgue measure zero, so excluding it does not affect the generic identification result.}, we recover
\[
\theta_q=\frac{\theta_{\lfloor q/2\rfloor}}{\theta_{\lfloor q/2\rfloor}/\theta_q}.
\]
Both the numerator and denominator on the right are already known numbers. Each coefficient still known only through its ratio is then obtained by multiplying that ratio by $\theta_q$. For $q=1$, the first system already identifies $\theta_1$. The required restriction is therefore
\begin{equation}\label{eq:arma1q:PMA}
P_{\rm MA}(\vartheta)
=\theta_{\lfloor q/2\rfloor}\prod_{k=1}^{\lceil q/2\rceil}\Delta_k\ne0.
\end{equation}
This is a polynomial in the model parameters and is not identically zero. For example, pick $\theta_j=d^j$, $0<d<1$, and $\sigma_t^2=c+\epsilon t$, where $\epsilon>0$ and $c$ makes every variance positive. The roots of $1+dz+\cdots+(dz)^q$ have modulus $1/d>1$, and $\Delta_k=\theta_q^2k\epsilon^2\ne0$, so $P_{\rm MA}$ is nonzero at this parameterization. Its zero set therefore has Lebesgue measure zero. All covariance entries used above are available if $
T\geq q+\lceil q/2\rceil+3$,
which follows from Assumption~\ref{as:6}. Having identified the MA coefficients, equation \eqref{eq:arma1q:g} identifies the variances at dates $2,\ldots,T-q$:
\[
\sigma_t^2=\frac{D_{t,t+q}}{\theta_q},\qquad 2\leq t\leq T-q.
\]
We recover the earlier variances starting with $\sigma_1^2$. The equation for $D_{q+1,q+1}$ involves only $\sigma_1^2$ and $\sigma_2^2,\ldots,\sigma_{q+1}^2$. The latter are already known because Assumption~\ref{as:6} implies $T-q\geq q+1$. Solving for $\sigma_1^2$ and then proceeding backward gives
\begin{equation}\label{eq:arma1q:earlyvariance}
\sigma_t^2=
\frac{D_{t+q,t+q}-\sum_{j=1}^{q}\theta_{q-j}^2\sigma_{t+j}^2}{\theta_q^2},
\qquad 2-q\leq t\leq1.
\end{equation}
We evaluate this expression in decreasing order of $t$, from $1$ to $2-q$. Each step uses only the already identified variances at dates $t+1,\ldots,t+q$. For the terminal variances, we move forward from $t=T-q+1$ to $t=T$. Each new variance is obtained by subtracting the contribution of the $q$ preceding variances, which are already known:
\begin{equation}\label{eq:arma1q:latevariance}
\sigma_t^2=D_{tt}-\sum_{j=1}^q\theta_j^2\sigma_{t-j}^2,
\qquad T-q+1\leq t\leq T.
\end{equation}
Finally, $v_\eta=D_{11}$ and \eqref{eq:arma1q:bridge} gives
\begin{equation}\label{eq:arma1q:initialrecovery}
a_{t-q}=
\frac{D_{1t}-\sum_{j=t-1}^{q-1}\theta_j a_{t-j}}{\theta_q},
\qquad t=q+1,q,\ldots,2,
\end{equation}
which identifies $a_1,a_0,\ldots,a_{2-q}$ successively. Every alternative must solve the same nonsingular systems and recursions, so all covariance parameters are identified.

To complete the proof, define
\begin{equation}\label{eq:arma1q:exception}
\cE=\{\vartheta:\mathcal R_{\rm AR}(\vartheta)P_F(F_2)P_{\rm MA}(\vartheta)=0\}.
\end{equation}
Each factor is a nonzero polynomial in the free coordinates, so their product is nonzero and $\cE$ has Lebesgue measure zero. The preceding arguments therefore establish the implication in Theorem \ref{thm:arma1q_identification} for Lebesgue-almost every $\vartheta^0\in\Theta_{(p_0,q_0,r_0)}$ and every $\widetilde\vartheta\in\Theta_{(p_0,q_0,r_0)}$.
\end{proof}
	
\end{document}